\newif\ifarxiv
\arxivtrue
\documentclass[sigconf, authorversion]{acmart}
\AtBeginDocument{%
  }

\usepackage{microtype}
\usepackage{graphicx}
\usepackage{subcaption}
\usepackage{booktabs} %
\usepackage{balance}

\usepackage{xcolor}
\definecolor{myblue}{HTML}{4278f5}
\definecolor{colorcite}{HTML}{3b4670}
\usepackage{hyperref}
\usepackage[thinc]{esdiff}
\hypersetup{
	colorlinks=true,
	linkcolor=myblue,
	citecolor=colorcite,
	urlcolor=colorcite
}
\usepackage{url}
\usepackage{mathtools}
\usepackage{graphicx}
\usepackage{paralist}
\usepackage{xspace}
\usepackage{caption}
\usepackage{setspace}
\usepackage{booktabs}
\usepackage{tabularx}
\usepackage{bm}

\usepackage{tikz}
\usetikzlibrary{arrows,decorations.pathmorphing,decorations.pathreplacing,backgrounds,positioning,fit,petri,calc,positioning,shapes.geometric}
\usetikzlibrary{shapes.geometric}
\usetikzlibrary{shapes}
\usepackage{comment}
\usetikzlibrary{positioning,chains,fit,shapes,calc}
\usepackage{tkz-berge}
\definecolor{myblue}{RGB}{80,80,160}
\definecolor{mygreen}{RGB}{80,160,80}
\definecolor{mygrey}{HTML}{706968}
\definecolor{mydarkgrey}{HTML}{43110a}
\definecolor{mydarkred}{HTML}{e12800}
\newcommand{\appref}[1]{\ifarxiv\Cref{#1}\else the extended version~\cite{gionis2027escape}\fi}

\def\eqref#1{equation~\ref{#1}}

\def\1{\bm{1}}

\def\va{{\bm{a}}}

\def\vc{{\bm{c}}}

\def\vu{{\bm{u}}}
\def\vv{{\bm{v}}}

\def\vx{{\bm{x}}}
\def\vy{{\bm{y}}}
\def\vz{{\bm{z}}}

\DeclareMathAlphabet{\mathsfit}{\encodingdefault}{\sfdefault}{m}{sl}
\SetMathAlphabet{\mathsfit}{bold}{\encodingdefault}{\sfdefault}{bx}{n}

\newcommand{\E}{\mathbb{E}}

\newcommand{\R}{\mathbb{R}}

\newcommand{\METISalg}{\ensuremath{\mathsf{METIS}}\xspace}

\newcommand{\optAvg}{\ensuremath{\bm{x}^*_{\mathrm{avg}}}\xspace}

\DeclareMathOperator*{\argmin}{arg\,min}

\newcommand{\rhoZeroGuns}{7.6}
\newcommand{\rhoZeroMath}{663}
\newcommand{\rhoZeroTech}{2.2}
\newcommand{\rhoZeroAbortion}{32.4}
\newcommand{\rhoZeroPolBlog}{15.5}
\newcommand{\rhoZeroSociology}{13.0}
\newcommand{\rhoZeroSbrRnd}{25.8}
\newcommand{\rhoZeroSbrMet}{210}
\newcommand{\rhoZeroTwitterRnd}{6.8}
\newcommand{\rhoZeroGplusRnd}{6.7}
\newcommand{\seedNumRuns}{10}

\usepackage{mathtools}

\usepackage{dsfont}

\newtheorem{problem}{Problem}

\newcommand{\bigO}{\ensuremath{\mathcal{O}}\xspace}

\newcommand{\NP}{\ensuremath{\mathbf{NP}}\xspace}
\newcommand{\neigh}[1]{\ensuremath{\delta_{G}(#1)}\xspace}
\newcommand{\outneigh}[1]{\ensuremath{\delta_{G}^+(#1)}\xspace}
\newcommand{\inneigh}[1]{\ensuremath{\delta_{G}^-(#1)}\xspace}

\newcommand{\budg}{\ensuremath{b}\xspace}
\newcommand{\codeURL}{\url{https://github.com/iliesarpe/parity}\xspace}

\newcommand{\ourAlg}{\ensuremath{\mathsf{PARITY}}\xspace}

\newcommand{\impDist}{\ensuremath{\mathbf{q}}\xspace}
\newcommand{\impDisti}{\ensuremath{q}\xspace}

\newcommand{\indic}{\ensuremath{\mathds{1}}\xspace}

\newcommand{\gunsData}{\texttt{Guns}\xspace}
\newcommand{\techData}{\texttt{Tech}\xspace}
\newcommand{\abortionData}{\texttt{Abortion}\xspace}
\newcommand{\mathData}{\texttt{Math}\xspace}
\newcommand{\polBloData}{\texttt{PolBlog}\xspace}
\newcommand{\socioData}{\texttt{Sociology}\xspace}
\newcommand{\decoyData}{\texttt{Decoy}\xspace}
\newcommand{\repubB}{\ensuremath{\mathsf{RepBubLik}}\xspace}
\newcommand{\greedyB}{\ensuremath{\mathsf{Greedy+}}\xspace}
\newcommand{\randbl}{\ensuremath{\mathsf{Random}}\xspace}
\newcommand{\socBRDataRND}{\texttt{S-br}\texttt{-\textsc{rnd}}\xspace}
\newcommand{\socBRDataMET}{\texttt{S-br}\texttt{-\textsc{met}}\xspace}

\newcommand{\probMinHit}{{{OSEP}}\xspace}

\usepackage[ruled, vlined, linesnumbered, algo2e]{algorithm2e}

\newcommand{\spara}[1]{\smallskip\noindent\textbf{#1}}
\newcommand{\para}[1]{\noindent\textbf{#1}}

\newcommand{\SW}{\ensuremath{\text{SW}}}
\newcommand{\PR}{\ensuremath{\text{PR}}}

\newcommand{\fAvg}{\ensuremath{f_{\text{avg}}}\xspace}
\newcommand{\fMax}{\ensuremath{f_{\max}}\xspace}

\newcommand{\degMat}{\ensuremath{\bm{D}(\bm{x})}\xspace}
\newcommand{\PMat}{\ensuremath{\bm{P}}\xspace}

\newcommand{\PMatPR}{\ensuremath{\bm{P}^{\PR}}\xspace}
\newcommand{\PMatSW}{\ensuremath{\bm{P}^{\SW}}\xspace}

\newcommand{\avgProb}{AHTM\xspace}
\newcommand{\oneT}{\ensuremath{h}\xspace}
\newcommand{\foneT}{\ensuremath{\Psi_{\impDist}}\xspace}    %
\newcommand{\escProb}{\ensuremath{\Phi}\xspace}               %
\newcommand{\escNode}{\ensuremath{\beta}\xspace}              %
\newcommand{\uR}{\ensuremath{\bm{u}_R}\xspace}                %
\newcommand{\Talpha}{\ensuremath{t_{\impDist}}\xspace}        %
\newcommand{\Tphi}{\ensuremath{t_{\theta}}\xspace}              %
\newcommand{\Salpha}{\ensuremath{S_{\impDist}}\xspace}        %
\newcommand{\Sphi}{\ensuremath{S_{\phi}}\xspace}              %
\newcommand{\escCond}{\ensuremath{\kappa}}                    %
\newcommand{\instFac}{\ensuremath{\varrho}}                   %
\newcommand{\hor}{\ensuremath{\ell}}                          %
\newcommand{\walkMat}{\ensuremath{\bm{W}}}                    %
\newcommand{\gapEsc}{\ensuremath{\psi}}                     %
\newcommand{\escComp}{\ensuremath{\rho}}                      %
\newcommand{\persR}{\ensuremath{\bm{a}_R}\xspace}             %
\newcommand{\persRmass}{\ensuremath{||\persR||_1}\xspace}              %

\newcommand{\gap}{\ensuremath{\theta}\xspace}
\newcommand{\impEst}{\ensuremath{\widehat{\impDist}}\xspace}

\newcommand{\invEscpeObj}{\ensuremath{\escProb_{\impDist}(\bm{x})^{-1}}\xspace}

\newcommand{\fImp}{\ensuremath{f_{\impDist}}\xspace}

\newcommand{\famG}{\ensuremath{\mathcal{G}}\xspace}

\DeclareMathOperator{\diag}{diag}
\usepackage[capitalize,nameinlink]{cleveref}
\crefname{section}{Sec.}{Secs.}
\Crefname{section}{Sec.}{Secs.}
\crefname{appendix}{App.}{App.}
\Crefname{appendix}{App.}{App.}
\crefname{figure}{Fig.}{Figs.}
\Crefname{figure}{Fig.}{Figs.}
\crefname{equation}{Eq.}{Eqs.}
\Crefname{equation}{Eq.}{Eqs.}
\crefname{problem}{problem}{problems}
\Crefname{problem}{Problem}{Problems}

\newtheorem{observation}{Observation}

\theoremstyle{plain}
\newtheorem{theorem}{Theorem}[section]
\newtheorem{proposition}[theorem]{Proposition}
\newtheorem{lemma}[theorem]{Lemma}
\newtheorem{corollary}[theorem]{Corollary}
\newtheorem{fact}[theorem]{Fact}
\theoremstyle{definition}
\newtheorem{definition}[theorem]{Definition}

\theoremstyle{remark}
\newtheorem{remark}[theorem]{Remark}

\copyrightyear{2027}
\acmYear{2027}
\setcopyright{cc}
\setcctype{by}
\acmConference[KDD '27]{Proceedings of the 33rd ACM SIGKDD Conference on Knowledge Discovery and Data Mining V.1}{August 01--05, 2027}{San Jose, CA, USA}
\acmBooktitle{Proceedings of the 33rd ACM SIGKDD Conference on Knowledge Discovery and Data Mining V.1 (KDD '27), August 01--05, 2027, San Jose, CA, USA}
\acmDOI{10.1145/3862868.3871297}
\acmISBN{979-8-4007-3134-1/2027/08}

\begin{document}

\title%
[Optimizing Expected Random-Walk Escape    via Link Insertions]
{Optimizing Expected Random-Walk Escape \\ via Link Insertions}

\author{Aristides Gionis}
\affiliation{%
  \institution{KTH Royal Institute of Technology}
  \institution{Digital Futures}
  \city{Stockholm}
  \country{Sweden}}
\orcid{0000-0002-5211-112X}

\author{Alessio Mazzetto}
\affiliation{%
  \institution{Brown University}
  \city{Providence}
  \state{RI}
  \country{USA}}
\orcid{0009-0006-5893-0915}

\author{Ilie Sarpe}
\affiliation{%
  \institution{KTH Royal Institute of Technology}
	\city{Stockholm}
  \country{Sweden}}
\orcid{0009-0007-5894-0774}

\renewcommand{\shortauthors}{Gionis et al.}

\begin{abstract}
We study the problem of strategically 
adding links to a graph to reduce the separation between two groups of nodes, which we denote by $R$ and $B$.
This problem has several applications, 
including 
in bridging polarized groups with opposite views and
in the design of graph neural networks.  
While the general class of such problems is $\mathbf{NP}$-hard,
we show that under a novel objective capturing the expected one-step probability of 
reaching the opposite group,
the problem \emph{can be solved in polynomial-time}.
We present a simple and efficient \emph{optimal} greedy strategy.
Remarkably, our method applies to both directed and undirected graphs and to
a broad class of random-walk models, including simple random walks and personalized PageRank.
We also show, both in theory and in practice, 
that our new objective is an effective proxy for established formulations based on hitting-time metrics.
Our experiments demonstrate that our new algorithm 
matches or exceeds the solution quality of state-of-the-art methods, 
even though those methods target a different objective.
At the same time, our method is up to four orders of magnitude faster than current methods and 
scales to networks with millions of edges beyond the reach of these methods.
\end{abstract}




\maketitle

\section{Introduction}
Strategically identifying new link insertions for a graph to minimize the separation 
between two groups of nodes is a fundamental and challenging optimization problem. 
This problem underpins several applications including, 
option discovery for Markov decision processes~\citep{jinnai2019discovering,jinnai2020exploration}, 
graph neural network design~\citep{arnaiz2022diffwire,black2023understanding},
polarization reduction~\citep{musco2018minimizing}, 
improving navigability in web graphs~\citep{haddadan2021repbublik,menghini2019wikipedia}, 
and minimizing exposure to harmful content~\citep{coupette2023reducing,fabbri2022rewiring}.

Formally, separation is usually captured by the notion of \emph{hitting time}, that is, 
the expected number of steps for a \emph{random walk} starting from a source group $R$ 
to reach a target group $B$.
Existing work focuses on the problem of identifying link insertions to
minimize the hitting time from group $R$ to group $B$, or a function of it~\citep{Adriaens2023,haddadan2021repbublik,coupette2023reducing,fabbri2022rewiring}.
Modeling separation between $R$ and $B$ with an objective function using hitting times has two drawbacks:
\begin{inparaenum}[($i$)]
	\item evaluating the objective requires expensive matrix inversions or estimation techniques~\cite{haddadan2021repbublik}, making it not scalable on large real-world graphs;
	\item the resulting optimization problem of reducing separation is \NP-hard in general, and often hard to approximate 
  \citep{Adriaens2023,fabbri2022rewiring}\ifarxiv. In fact, we resolve an open problem in this line of work proving the \NP-hardness of the (average) objective of~\citet{Adriaens2023} (\Cref{app:nphard})\fi.
\end{inparaenum}
These hardness results motivate a tractable formulation of separation reduction.

In this work we study a new objective capturing the \emph{expected escape probability} to $B$. 
In particular, suppose that a node $r\in R$ is drawn from a probability distribution $\impDist$, 
i.e., $r\sim \impDist$. We consider the probability that $r$ escapes $R$  and reaches $B$ in \emph{one step}.
We target one-step probabilities since they are the first observable effect of a link insertion for any random walk. 
This is especially natural in settings where a random walk is very short, e.g., web navigation, content exposure, option discovery~\cite{Kleinberg2000SW}.
As an example, consider a browsing session on a search engine. The first page $r\in R$ is selected according to the PageRank distribution ($\impDist$), and our objective models the probability that the second page reaches~$B$ after $r\in R$.
Furthermore, our formulation relates to the behavior of existing hitting-time formulations:
when hitting time is close to~1, the expected one-step escape to $B$ is close to~1; 
on the other hand, a small expected one-step escape implies larger hitting time to~$B$.

Concretely, we consider the \emph{expected one-step escape maximization from~$R$} (\probMinHit), or equivalently, the 
\emph{expected stay minimization in~$R$}.
\probMinHit asks for inserting $\budg$ new links of the type $R\times B$ to optimize the expected one-step escape to $B$.
We show that under mild conditions for the random walks (satisfied by popular models such as the simple random walk, and PageRank):
\begin{inparaenum}[($i$)]
	\item our new objective is easily interpretable, and efficiently computable in almost linear time;
	\item our new optimization problem can be solved \emph{optimally} in polynomial time, and almost linear time in most cases;
	\item our new objective provides also a faithful proxy for minimizing the (weighted) average hitting time of the nodes from $R$ to $B$.
\end{inparaenum} 

We design~\ourAlg, an optimal greedy algorithm to optimize the \probMinHit problem, which works on both undirected and directed graphs, differently from prior work~\cite{Adriaens2023}.
Our analysis shows that with respect to the \NP-hard objective by \citet{Adriaens2023} (AHTM for short\ifarxiv, see \Cref{app:nphard}\fi),
\begin{inparaenum}[($i$)]
	\item we can use the solution of \ourAlg to approximate AHTM within a computable approximation factor that can be evaluated in practice; and
	\item to complement our analysis, we provide conditional bounds on the approximation factor. 
	Our bounds are constant when the maximum shortest path distance from $R$ to $B$ is a constant, and no node of $R$ acts as a bottleneck to~$B$ upon new link insertions, as in some real-world networks~\cite{Kleinberg2000SW}.
\end{inparaenum}

Our experiments confirm our theoretical insights,
\begin{inparaenum}[($i$)]
	\item \ourAlg reports highly effective solutions for minimizing the separation of $R$ and $B$: both on our new objective (on which our algorithm is optimal), and on existing metrics based on hitting times;
	\item our algorithm is extremely efficient and can scale its computation to massive graphs that cannot be processed with current methods.
\end{inparaenum}
 
To summarize, our contributions are as follows.

\noindent(1) We revisit the problem
of adding~$b$ links to a graph 
to minimize the separation between two disjoint groups of nodes, $R$ and $B$.
We introduce a new objective based on the expected one-step escape probability to $B$.
Our problem can be \emph{solved in polynomial time} and
our framework can be used with \emph{any} random-walk process satisfying mild conditions. 

\noindent(2) We develop \ourAlg, an \emph{optimal} polynomial-time algorithm for our novel problem on both directed and undirected graphs. 
Our algorithm runs in almost linear time on typical random-walk models.
We draw a connection between the objectives of our new problem and AHTM.
When all nodes of $R$ can reach $B$, we prove instance-dependent and conditional approximation factors of the solution of \ourAlg for AHTM. 
These are the first guarantees for AHTM using exactly $\budg$ link insertions as previous work offers bicriteria~\citep{Adriaens2023}.
Our instance-dependent factor~\cite{roughgarden2021beyond} can be computed efficiently.

\noindent(3) We conduct an extensive empirical evaluation of~\ourAlg. 
Our approach significantly outperforms previous methods in terms of runtime, \emph{achieving up to four orders of magnitude of speedup}, 
while reporting competitive or superior results on various established metrics. 
Furthermore, our algorithm scales to \emph{large directed} and \emph{undirected graphs}. 
For example, \ourAlg handles large datasets in less than 20 minutes where current state-of-the-art methods would require more than one year of computation (see~\Cref{sec:Exps}).
Finally, we validate the instance-dependent approximation factor for AHTM on each dataset, showing that the factor is small in practice, i.e., \ourAlg is often an effective proxy for AHTM.

Our code is available at \codeURL.%

\section{Preliminaries}
\label{section:preliminaries}

For $n \in \mathbb{N}$, let $[n] = \{1,\ldots,n\}$.  
Let $G = (V,E)$ be a graph with $V = [n]$ and $E \subseteq V \times V$.  
Let $m = |E|$ be the number of links or \emph{edges} of $G$. 
Each edge $e = (u,v) \in E$ represents a \emph{directed} edge from node $u$ to $v$. 
The graph is \emph{undirected} if $(u,v) \in E$ implies $(v,u) \in E$.
Let $w = \langle u_1\ldots u_k \rangle$ be a \emph{walk} from $u_1$ to $u_k$, 
i.e., a sequence such that $(u_{i-1},u_i) \in E$, for any $2 \leq i \leq k$.

For a directed graph $G$, we use 
$\outneigh{u} = \{ v \in V : (u,v) \in E \}$ to denote the \emph{out}-neighborhood of $u\in V$, 
and $\inneigh{u} = \{ v \in V : (v,u) \in E \}$ to denote the \emph{in}-neighborhood.
For an undirected graph we define $\neigh{u} = \inneigh{u} = \outneigh{u}$.
We assume that the set of nodes~$V$ is partitioned into two disjoint groups ($V=R\cup B$), 
which we refer to as \emph{red} nodes $R$ and \emph{blue} nodes $B$. 
Without loss of generality, we let $R = [n_R]$. 
Given $A\subseteq V$, we let $G_A\subseteq G$ be the \emph{induced subgraph} by $A$ such that 
$G_A=(A, E \cap (A \times A))$, i.e., the subgraph containing only nodes and edges of $A$ from $G$.

We quantify the separation between $R$ and $B$ using \emph{random walks}. 
A random walk is a stochastic process $(X_t)_{t \in \mathbb{N}}$ over the vertices of the graph.
We will focus on random walks defined as a \emph{Markov chain}, and thus are associated with a 
\emph{transition matrix} $\bm{P}\in \mathbb{R}^{n \times n}$ 
specifying the conditional transition probabilities of $(X_t)_{t\ge 0}$, i.e., $\bm{P}_{ij} = \Pr[X_{t+1}=j\mid X_t=i]$ for $i,j\in[n]$.
We call $\PMat$ the \emph{walk model}.

We consider transition matrices $\PMat$ that \emph{depend on the topology of $G$},\footnote{More precisely, a walk model $\PMat$ induces transitions over a graph $H$, which may not coincide with $G$. See~\appref{rem:supportH}.} 
as special cases we will consider
\emph{simple} random walks, and
(personalized) PageRank walks, 
however our model is much more general.
Our goal is to reduce the separation from $R$ to $B$.
Unlike prior work~\cite{haddadan2021repbublik,Adriaens2023} that rely on hitting-times, we quantify separation using \emph{one-step transition probabilities} from $R$ to $B$. We connect our definition with previous work in \Cref{sec:guarantees}.

\para{Transitions.} For $i \in R$, let $T_i(\bm{P})$ 
be the expected number of steps for a random walk $(X_t)_{t \geq 0}$ with transition matrix $\PMat$ and starting at node $X_0=i$ to reach a node in $B$ for the first time. 
That is, $T_i(\PMat) = \E[ \min\{ j : X_j \in B\}]$, 
with $\min \{\emptyset\}=\infty$.
The value $T_i$ is the \emph{hitting time} to the set $B$ starting from node $i\in R$.
Similarly, for any $i\in R$ we denote by $\oneT_i(\bm{P}) \doteq \Pr[X_{t+1} \in R \mid X_t=i]$ the \emph{one-step (stay) probability} that the random walk does not escape $R$ at ${t+1}$ from $X_t=i\in R$.
We let $\escNode_i(\PMat) \doteq 1-\oneT_i(\PMat)$ be the \emph{escape} probability, for any $i\in R$.
We use $T_i$, $\oneT_i$ and $\escNode_i$ when $\PMat$ is clear from the context. 
By the Markov property  
$\oneT_i$ does not depend on $t\ge0$.
We denote by $\bm{P}_R$ the $n_R \times n_R$ top-left block of the transition matrix $\bm{P}$ on $G$. We use $\bm{e}_i, \bm{1}\in \{0,1\}^{n_R}$ to denote, respectively, the $i$-th standard basis vector and the all-ones vector.
From the definition of $\oneT_i$ and $\bm{P}_R$, considering a modified random walk over $G$ where each node in $B$ becomes an absorbing node~\citep{kemeny1969finite}, it follows that 
\begin{equation}\label{eq:oneHit}
	\oneT_i(\bm{P}) = \Pr[X_{t+1} \in R \mid X_t=i] =  \bm{e}_i^\top \bm{P}_R \bm{1}\enspace.
\end{equation}

For the walks of our interest, the value $\oneT_i(\bm{P})$ is \emph{independent of} which blue nodes are reachable from $i$: $\oneT_i$ depends only on the one-step transition probability from $i$ to $R$ (equivalently, to $B$).
That is, the probability of the walk using an edge of the form $(i,k)$ is determined by a function of the \emph{source} node $i$, e.g., of $i$'s degree, and does not depend on the \emph{target} $k$.
For ease of presentation, we consider the following observation, holding for unweighted walks.\footnote{Our formulation in \Cref{def:admissible} also extends to walks with an arbitrary fixed non-negative weight matrix.}

\begin{observation}
	\label{obs:blue-does-not-matter}
	Let $\PMat$ be a walk model such that, for every $i\in R$, the probability of moving from $i$ to $R$ depends on the edges $(i,k)$ with $k\in B$ only through $|\outneigh{i}\cap B|$.
	Consider $G=(V,E)$ and an edge $e = (j, \ell) \in (R\times B) \setminus E$, let $G' = (V, E\cup \{e\})$,
	and let $\oneT_i(e)$ $\doteq \oneT_i(\PMat')$ be the one-step probability of remaining in $R$ in $G'$ from $i\in R$, where $\PMat'$ is the transition matrix induced by $\PMat$ on $G'$.
	Then adding $e$ to $G$ affects only $\oneT_j$ (leaving $\oneT_i$ unaltered for $i\neq j$), furthermore the new value of $\oneT_j$ depends \emph{only} on the node $j\in R$ of $e$ and \emph{not} on $\ell \in B$.
\end{observation}

Using Observation~\ref{obs:blue-does-not-matter}, we denote link insertions of the form $(i,j)$ for $i\in R$ and $j\in B$ 
by a non-negative \emph{link-insertion vector} of integers
$\bm{x} \in \mathbb{Z}_{\geq0}^{n_R}$, where the $i$-th coordinate, 
${x}_i$, denotes the number of links added to $G$ that connect $i \in R$ to an arbitrary blue node. 
Note that $\bm{x}$ must satisfy the structural properties of $G$, for example, if $i \in R$ is already connected to \emph{all} blue nodes, no new links can be added to $i\in R$, and thus ${x}_i = 0$. 
Formally, let $\bm{c} \in \mathbb{Z}_{\geq0}^{n_R}$, where the $i$-th entry $\bm{c}_i$ expresses an upper bound on how many edges can be added to the graph from a node~$i\in R$ to a node $j\in B$. 
We set $\bm{c}_i = |B| - | E \cap (\{i\} \times B)|$, for each~$i\in R$. 
Finally, for any $i \in R$ and link-insertions $\bm{x}$, let $\oneT_i(\bm{P}(\bm{x}))$ (or simply $\oneT_i(\vx)$) be the one-step probability of staying in $R$ on the random walk with transitions $\bm{P}(\bm{x})$ obtained from $G'$ \emph{after} adding edges to $G$ according to $\bm{x}$.

\section{Problem formulation}
\label{sec:problemSetup}

We now introduce our optimization problem, which focuses on the expected \emph{one-step} stay (or escape) probabilities from $R$. 
As we show in~\Cref{sec:guarantees}, our new objective is \emph{tractable} providing a proxy for existing \NP-hard objectives, e.g., \citet{Adriaens2023}.

\begin{problem}
	\label{probl:ournewProbl}
	Given a graph $G$, an integer \emph{edge budget} $\budg \geq 1$, a fixed \emph{importance distribution} (or weighting) $\impDist$ of $R$ in the $(n_R-1)$-dimensional simplex,\footnote{Denoted with $\impDist \in \Delta^{n_R-1}$.} and a random-walk model $\PMat$ over $G$ we define the \emph{$(G,\PMat,\impDist,\budg)$-\emph{expected one-step escape problem} (\probMinHit)} as 
	\begin{align*}
		\label{opt_star} \min_{\bm{x} \in \mathbb{Z}_{\geq0}^{n_R}} \foneT(\vx) &\doteq \min_{\bm{x}} \sum_{i \in R} {\impDisti}_i \oneT_i(\bm{P}(\bm{x})) \quad \mbox{ such that }\\
		&\tag{$\ast$} \bm{0} \leq \bm{x} \leq \bm{c} \quad\text{ and }\quad
		\lVert \bm{x} \rVert_{1} \leq b   \enspace  .
	\end{align*}  
\end{problem}

Note that by definition, minimizing the expected one-step \emph{stay} probability $\foneT$ is equivalent to \emph{maximizing} the expected one-step \emph{escape} probability (from which we name our problem formulation),
\begin{align}\label{eq:escapePhi}
	\escProb_{\impDist}(\vx) \doteq \E_{i\sim\impDist}[\escNode_i(\vx)] = 1 - \foneT(\vx)\enspace\enspace.
\end{align}
The goal in~\Cref{probl:ournewProbl} is to compute a link-insertion vector $\bm{x}$, containing at most $b$ link insertions (i.e., $||\bm{x}||_1 \le b$), 
to \emph{minimize} the objective $\foneT(\vx)$, 
which corresponds to the \emph{expected} one-step probability of remaining in $R$ under a walk model encoded by $\PMat$ upon adding the edges in $\vx$ to $G$. 
That is, $\foneT(\vx) = \E_{i\sim \impDist}[\oneT_i(\PMat(\vx))]$ weights the \emph{one-step stay probability} of the random walk under the link-insertion vector $\bm x$ by the values in $\impDist$.
The intuition is as follows: 
\begin{inparaenum}[($i$)]
	\item $\impDist$ is a tunable distribution encoding node importance over $R$, varying with the domain of application. 
	For example, during a browsing session pages with larger PageRank (i.e., ${\impDisti}_i$) are ranked higher by search engines and more likely to start a session; %
	\item over a single step, a high value of $\oneT_i( \bm P(\vx))$ keeps a random walk in $R$ when the starting node $i\sim \impDist$. 
\end{inparaenum}
The above makes $\oneT_i$ a natural proxy for quantifying separation between $R$ and $B$.
In addition, we have the following result.
\begin{lemma}\label[lemma]{lemma:objHitGeneral}
	Let $\PMat$ be a transition matrix of an input graph $G$.
	Then, the objective of the \probMinHit on the graph $G'$ augmented with
	the link insertions from $\bm{x}$
	can be expressed as
	$  \foneT(\bm{x}) = \impDist^\top \PMat_R(\bm{x})\bm{1}$.
\end{lemma}

The above property is the key insight enabling the next theorem, 
which states that in contrast to the general \avgProb (see~\appref{probl:probPrev}\ifarxiv~in Appendix\fi) our new problem \probMinHit (\Cref{probl:ournewProbl}) is tractable.

\begin{theorem}\label[theorem]{thm:mainRes}
	There exists an optimal polynomial-time algorithm for~\probMinHit \emph{(}\Cref{opt_star}\emph{)} for
	\emph{any} distribution $\impDist\in\Delta^{n_R-1}$.
	\footnote{We discuss the exact conditions required by the walk model $\PMat$ in~\Cref{def:admissible}, and the conditions on the computation of $\impDist$ in the time complexity section.}
\end{theorem}

The tractability of~\Cref{probl:ournewProbl} 
comes from 
\begin{inparaenum}[($i$)]
	\item our use of the one-step probabilities
	$\oneT_i$; and
	\item specific conditions on the random-walk models, which hold for a general class of walks, including simple random walks and PageRank (see~\Cref{def:admissible}).
\end{inparaenum}

We also stress that the distribution $\impDist$ can be chosen \emph{arbitrarily} according to the application of interest, see our discussion in~\appref{appsec:distrib}.

\section{Methods}
\label{sec:methods}

In this section, we prove \Cref{thm:mainRes} by presenting an optimal polynomial-time algorithm. 
Missing proofs are deferred to~\appref{app:proofs}. %

\spara{Walk models.} 
Before introducing our algorithm~\ourAlg we discuss the conditions required by a random-walk model such that it can be optimized through our method.

Let $\bm{A}_R$ be the $n_R \times n_R$ adjacency matrix associated to the induced subgraph $G_R \subseteq G$.
We define the diagonal matrix 
$\degMat \doteq \diag((|\outneigh{1}|+{x}_1)^{-1}, \dots, (|\outneigh{n_R}|+{x}_{n_R})^{-1})$ encoding the inverse of the node degrees in $R$ \emph{after} the additions from $\vx$.\footnote{For $\bm{y}\in\mathbb{R}^z$, $\diag(\bm{y})$ is $\bm{D}\in\mathbb{R}^{z\times z}$ with $\bm{D}_{ii} = \bm{y}_i, i\in[z]$ and $\bm{D}_{ij} = 0$ otherwise.} By using the definition of $\bm{D}(\bm{x})$ we can express a \emph{simple random walk} model (\SW) over $G_R$ as $\PMatSW_R(\vx)\doteq\bm{D}(\bm{x})\bm{A}_R$, that is
$
\PMatSW_{ij}(\vx)=\indic[j\in\delta_{G_R}^+(i)]/(|\outneigh{i}|+x_i),
$
for any $i,j \in [n_R]$.
Similarly we can express a \emph{(personalized) PageRank walk} model (\PR) as
\begin{equation}\label{eq:PRmat}
	\PMatPR_R(\bm{x}) \doteq \gamma \bm{P}_R^{\SW}(\bm{x}) + (1-\gamma) \bm{1}\persR^\top \,  ,
\end{equation}
where $\gamma\in (0,1)$ is the \emph{damping factor} and $\bm{a}\in\Delta^{n-1}$ is the \emph{personalization vector} over $G$ (see \appref{appsec:distrib}), and $(\persR)_i = \bm{a}_i, i\in R$, i.e., $\persR$ is the vector $\bm a$ restricted to $R$.\footnote{We do \emph{not} fix the \emph{dangling nodes} of $G_R$ to restore stochasticity over the matrix $\PMatPR_R$, i.e., a dangling node has no out-neighbor inside $R$.
A dangling node thus retains only its teleport mass $(1-\gamma)\persRmass$ to stay in $R$ and escapes with the complementary probability to $B$.}

By \Cref{lemma:objHitGeneral}, our objective corresponds to the following sum
$
	\foneT(\bm{x}) = \impDist^\top \bm{P}_R(\bm{x})\bm{1} = \sum_{i\in R} {\impDisti}_i\,\oneT_i(\bm{P}(\bm{x})),
$
where, by Observation~\ref{obs:blue-does-not-matter}, each term depends only on its own coordinate ${x}_i$. 
This decomposition holds for \emph{any} transition of $\bm P_R$ by definition, and it can be expressed in a closed form by fixing a walk model $\PMat$. 
We now show the closed form of simple walks and personalized PageRank walks,

\begin{proposition}\label[proposition]{prop:specialCases}
	$(i)$ Under a simple random walk
	it holds $\foneT(\bm{x}) = \sum_{i\in R} {M}_{ii}\allowbreak/(|\delta_G^+(i)|+{x}_i)$ for ${M}_{ii} = {\impDisti}_i |\delta_{G_R}^+(i)|$. 
	$(ii)$ Under the personalized PageRank walk from~\Cref{eq:PRmat}
	it holds that $\foneT(\bm{x}) = \gamma \sum_{i\in R} {M}_{ii}/(\allowbreak|\delta_G^+(i)|+{x}_i) + (1-\gamma)\,\persRmass$, where $\persRmass=\sum_{i\in R}a_i$.
\end{proposition}

Note that $\foneT^{\PR}(\bm{x})=\gamma\,\foneT^{\SW}(\bm{x})+(1-\gamma)\persRmass$ is an affine function of $\foneT^{\SW}$ scaled with $\gamma>0$. 
Hence both \SW\ and \PR\ will share the same minimizer.
We now formally characterize the properties of walk models, for which we can solve~\Cref{probl:ournewProbl} in polynomial time.

\begin{definition}\label[definition]{def:admissible}
	A link-insertion model is \emph{admissible} if, for every $i\in R$, the one-step probability $\oneT_i(\bm{P}(\bm{x}))$
	\begin{inparaenum}[$(i)$]
		\item is a function of the coordinate ${x}_i$ \emph{alone}, i.e., there exists $\phi_i:\mathbb{Z}_{\ge0}\to\mathbb{R}$ with
		$\oneT_i(\bm{P}(\bm{x}))=\phi_i({x}_i)$ for every feasible $\bm{x}$
		(equivalently, $\oneT_i(\bm{P}(\bm{x}+{e}_j))=\oneT_i(\bm{P}(\bm{x}))$ for all $j\neq i$);
		\item $\phi_i(x_i)$ is \emph{convex} and \emph{non-increasing}.
	\end{inparaenum}
\end{definition}

Property~($i$) is guaranteed for any walk whose transitions from $i\in R$ are a function $\phi_i(x_i)$ only by the number of links ${x}_i$ added to $i$ (see Observation~\ref{obs:blue-does-not-matter}). 
While property~($ii$) encodes \emph{diminishing returns} of adding links to the same node $i\in R$.
We note that there are important classes of Markov chains, for example, those produced by Metropolis-Hastings (MH) approaches to which our model does \emph{not} apply~\cite{mitzenmacher2017probability}, see~\appref{rem:MH}.

Admissibility, however, holds for a large class of walk models, in particular it holds both for simple walks, and for PageRank walks, as shown in the next statement.

\begin{proposition}\label[proposition]{prop:admissSimpPR}
	The simple random-walk model $\PMatSW_R(\vx)$ and the personalized PageRank model $\PMatPR_R(\bm{x}) $ are both admissible models.
\end{proposition}

\noindent \textbf{Algorithm.}
We are now ready to introduce our method~\ourAlg, the pseudocode is in~\appref{appsec:pseudocode}. \ourAlg proceeds as follows. 
It sets ${x}_i = 0$ for every node $i \in R$.
In its first loop, it builds a priority queue of the values (i.e., gains)
\begin{align}
	\label{eq:gain}
	\gap_i \doteq {\impDisti}_i\big(\oneT_i(\bm{P}(\bm{x})) - \oneT_i(\bm{P}(\bm{x}+\bm{e}_i))\big) \enspace  ,
\end{align}
corresponding to the decrement in the objective $\foneT$ upon adding a new edge $(i,j)$ for any node $i\in R$ and $j\in B$ as long as $c_i>0$ (i.e., $i$ is not already connected to all nodes in $B$).
After building the priority queue, it inserts at most $b$ edges, one at a time, stopping if all capacities are exhausted.
Each insertion $x_i$ adds a link of the type $(i,j)$ for the node $i$ with the largest decrease $\gap_i$ for $\foneT(\bm{x})$,
and the new decrease $\gap_i$ of allocating a new edge to $i$ is recomputed, updating the priority queue. The following result holds.

\begin{lemma}
	\label[lemma]{lemma:greedy}
	The greedy algorithm~\ourAlg returns an optimal solution
	\(\bm{x}^*\)
	to the \probMinHit problem with budget $\budg$ under \emph{any} weighting $\impDist\in\Delta^{n_R-1}$ and \emph{any} admissible link-insertion model.
\end{lemma}

We note that under the admissibility property, $\foneT$ is a sum of univariate convex functions, i.e., $\foneT(\bm{x})=\sum_{i\in R}{\impDisti}_i\phi_i(x_i)$, thus \Cref{lemma:greedy} is an instance of the classical greedy (marginal allocation) procedure~\citep{federgruen1986greedy}, recovering the correctness of our result.

\para{Time and space complexity.}
We analyze the running time of \ourAlg, which is obtained by summing the cost of the following three distinct phases:
\begin{inparaenum}[(1)]
	\item computing the distribution $\impDist$, in time $\Talpha$;
	\item computing the values of $\oneT_i(\PMat(\bm{0}))$ and the initial gains $\gap_i$ (\Cref{eq:gain}), for each $i\in R$; and
	\item greedily inserting the $\budg$ links.
\end{inparaenum}
The choice of weighting $\impDist$ affects uniquely~(1), while the choice of model $\PMat$ affects both (2) and~(3) through the cost of evaluating the values of $\phi_i, i\in R$, by the admissibility of $\PMat$.
We let $\Tphi$ denote the time to evaluate $\phi_i$ and the gain $\gap_i = \phi_i(t)-\phi_i(t+1)$ at a node $i\in R$, that is
evaluating $\phi_i$ and $\gap_i$ is $\bigO(\Tphi)$ for any $i\in R$.
Analogously, we let $\bigO(\Salpha)$ and $\bigO(\Sphi)$ denote the memory complexity required to compute $\impDist$ and to evaluate a single value of $\phi_i$, respectively.
Importantly, admissibility (see \Cref{def:admissible}) does not bound $\Tphi$ (nor $\Sphi$).
	In fact, there exist admissible models for which $\phi_i$ can be extremely expensive to compute.
That is, we say that $\impDist\in\Delta^{n_R-1}$ is \emph{efficiently computable} if $\Talpha=\bigO(\mathrm{poly}(n,m))$, and an admissible model $\PMat$ is \emph{efficiently evaluable} if $\Tphi=\bigO(\mathrm{poly}(n,m))$.

Many distributions $\impDist$ are efficiently computable, including the uniform weighting $\uR$, any personalization vector $\bm{a}$ provided in input, and the stationary distribution $\bm{\pi}_R$ related to a simple walk over $G_R$.
Furthermore, both $\PMatSW$ and $\PMatPR$ are efficiently evaluable with $\Tphi=\bigO(1)$, and have $\Sphi=\bigO(1)$.
With these definitions, we can now bound the time complexity of~\ourAlg.

\begin{lemma}\label[lemma]{lemma:complexity}
	Under the setting of~\Cref{lemma:greedy}~\ourAlg has time complexity
	$\bigO\left(\Talpha + m + (n_R+\budg) \Tphi + \budg\log n_R\right)$
	and memory complexity $\bigO(n_R + m + \Salpha + \Sphi)$.
\end{lemma}

Note that when $\impDist$ is efficiently computable and $\PMat$ efficiently evaluable, \ourAlg runs in polynomial time. 
In particular, when $\Tphi=\bigO(1)$ and $T_{\impDist} = \bigO(n+m)$, the time complexity becomes $\bigO(n_R + m + \budg\log n_R)$, i.e., almost linear, which holds for both $\PMatPR$ and $\PMatSW$ and any  pre-computed $\impDist$.

We now consider~\Cref{lemma:complexity} for models $\PMatSW$ and $\PMatPR$.
First note that both such models have a closed-form $\phi_i$ (see~\Cref{prop:specialCases}),
hence they are efficiently evaluable with $\Tphi=\bigO(1)$.
We now bound $\Talpha$,
when $\impDist=\uR$, or $\impDist=\bm{a}$ is any fixed importance vector provided as input. 
We have $\Talpha=\bigO(n_R)$, so \ourAlg has time complexity $\bigO(n_R + m + \budg\log n_R)$ and memory complexity $\bigO(n_R+m)$. 
We further discuss some special cases in~\appref{appsec:PRmodel}.
\Cref{thm:mainRes} follows as corollary: \Cref{lemma:greedy} proves the optimality of~\ourAlg, while \Cref{lemma:complexity} shows that~\ourAlg is a polynomial time algorithm for any $\impDist$ which is efficiently computable and any walk model that is efficiently evaluable. 
We empirically show that~\ourAlg is extremely efficient under simple walks, and PageRank walks in~\Cref{subsec:expsEff}, scaling on instances that cannot be processed with current methods.

\section{Connection with hitting times}
\label{sec:guarantees}

In~\Cref{lemma:greedy} we showed that~\ourAlg optimizes the one-step escape objective $\escProb_{\impDist}$ for any weighting $\impDist$.
\citet{Adriaens2023} studied an analogous problem defined on \emph{hitting-times} (see~\appref{app:prels}).
We show that an optimal solution computed by~\ourAlg provides an approximation for a generalization of the objective studied in~\citet{Adriaens2023}.
All missing proofs are in~\appref{app:proofs}.
Our results are twofold.
First, we show instance-dependent approximation factors holding for the solution of \ourAlg. 
Such guarantees are efficiently computable in practice, under specific (and mild) conditions on the connectivity between $R$ and $B$ (\Cref{cor:oneSided,cor:oneSidedEll}).
Second, we provide conditional approximation factors, characterizing classes of graphs (and their structural properties) on which~\ourAlg is a constant-factor approximation (\Cref{thm:approx,prop:generalApprox}), such bounds cannot be evaluated in practice.

By~\Cref{lemma:greedy},~\ourAlg returns an exact minimizer $\vx^*$ of the objective $\foneT(\bm{x})$ for~\probMinHit, equivalently an exact maximizer of the average escape $\escProb_{\impDist}(\bm{x})$ from \Cref{eq:escapePhi}. 
In this section we consider the inverse escape $\invEscpeObj=\left(1-\foneT(\bm{x})\right)^{-1}$, which $\vx^*$ also minimizes. 
We now generalize the objective studied in~\citep{Adriaens2023}. 
For $\impDist \in \Delta^{n_R-1}$ we define the $\impDist$-weighted average hitting time objective 
$
	\fImp(\vx) \doteq \impDist^{\top}(\bm{I}-\bm{P}_R(\bm{x}))^{-1}\bm{1}=\sum_{i\in R}{\impDisti}_i T_i(\bm{P}(\bm{x})).
$
Replacing $\foneT(\vx)$ with $\fImp(\vx)$ in~\Cref{probl:ournewProbl} and setting $\impDist = \uR$ recovers the exact formulation studied by~\citet{Adriaens2023}. 
Let 
$s_{\min}(\bm{x})\doteq\min_{i\in R}\oneT_i(\bm{P}(\bm{x}))$ and
$s_{\max}(\bm{x})\doteq\max_{i\in R}\oneT_i(\bm{P}(\bm{x}))$ 
be, respectively, the minimum and maximum 
probabilities of remaining in $R$ (or stay probabilities), from any node $i\in R$.
We also let $\escNode_i(\bm{x})=1-\oneT_i(\bm{P}(\bm{x}))$ be the
escape probability, at any $i\in R$. 

\para{Direct escape regime.} 
We first work in a \emph{direct-escape} regime where $s_{\max}(\bm{x})<1$ (or equivalently $\escNode_i>0$ for each $i\in R$). 
That is, for every node $i\in R$ there exists an edge of the form $(i,j)$ for some $j\in B$ in the graph $G'$ obtained \emph{after} the additions provided by a link-insertion vector $\vx$.
We use this regime to show why a solution for $\foneT$ is a good proxy for $\fImp$.
While it may appear restrictive, several important classes of random walks satisfy $s_{\max}(\vx^*)<1$, such as PageRank, where any node in $R$ has a non-zero probability of teleporting to $B$.
Moreover, we will only require this condition to hold for the solution $\vx^*$ reported by \ourAlg, and not for the (unknown) optimum $\vx^{\mathrm{opt}}$ of $\fImp$, as we show in~\Cref{cor:oneSided}.
We generalize this setting in the next section.

First note that both the terms of $s_{\min}(\vx)$ and $s_{\max}(\vx)$ only depend on $\vx$ and are independent from $\impDist$.
We use these terms to prove lower- and upper-bounds on the objectives $\foneT$ and $\fImp$ as follows.

\begin{lemma}\label[lemma]{lemma:sandwich}
For every $\bm{x}$ with $s_{\max}(\bm{x})<1$ and any distribution
$\impDist\in\Delta^{n_R-1}$, it holds that
\begin{align}
	(1-s_{\min}(\bm{x}))^{-1} &\mathrel{\overset{\textup{(a)}}{\le}} 1+\tfrac{\foneT(\bm{x})}{1-s_{\min}(\bm{x})} \mathrel{\overset{\textup{(b)}}{\le}}{} \fImp(\bm{x}) \nonumber\\
	 &\mathrel{\overset{\textup{(c)}}{\le}} 1+\tfrac{\foneT(\bm{x})}{1-s_{\max}(\bm{x})} \mathrel{\overset{\textup{(d)}}{\le}}{} (1-s_{\max}(\bm{x}))^{-1} \enspace, \text{ and}\label{eq:boundFalpha}\\
	(1-s_{\min}(\bm{x}))^{-1} &\le
	 \invEscpeObj \le  (1-s_{\max}(\bm{x}))^{-1}\label{eq:boundOuralpha}\enspace.
\end{align}
\end{lemma}

The bounds (b) and (c) in~\Cref{eq:boundFalpha} depend on $\impDist$ through the value of $\foneT(\vx)$, the objective minimized by \ourAlg.
All bounds hold with equality when $s_{\min}(\vx)=s_{\max}(\vx)$.
We will use the connection with the objective of \ourAlg, to obtain an approximation guarantee for $\fImp$ in the direct escape regime.

We now bound the ratio $\fImp(\vx)/\invEscpeObj$ at an arbitrary link-insertion vector $\vx$ under the direct escape regime.
We will use such result to show an approximation ratio of an optimal solution of~\ourAlg when evaluated for $\fImp$.
We first let 
$\escCond(\bm{x})\doteq\frac{1-s_{\min}(\bm{x})}{1-s_{\max}(\bm{x})}
=\frac{\max_{i\in R}\beta_i(\bm{x})}{\min_{i\in R}\beta_i(\bm{x})}\ge 1$ be the \emph{escape condition number}, which is an efficiently computable function of any link-insertion vector $\vx$. 
That is, $\escCond(\bm{x})$ measures the ratio between the largest and smallest probabilities of leaving $R$ after the additions from $\vx$.
We are now ready to prove our next technical proposition.

\begin{proposition}\label[proposition]{prop:kappa}
Given any distribution
$\impDist\in\Delta^{n_R-1}$, and any link-insertion vector $\vx$ with $s_{\max}(\vx)<1$ we have that
\begin{align}
	\tfrac{1}{\escCond(\bm{x})} &\le \tfrac{f_{\impDist}(\bm{x})}{\Phi_{\impDist}(\bm{x})^{-1}} \le \escCond(\bm{x}) \enspace.
	\label{eq:unKappaRatio}
\end{align}
\end{proposition}

As a special case, when $\escCond(\vx)=1$, i.e., when $s_{\min}(\vx)=s_{\max}(\vx)$, all escape probabilities $\beta_i(\vx)$, $i\in R$, coincide.
In that case $\fImp(\vx) = \invEscpeObj$.
Let $\escCond\doteq\sup\{\escCond(\vx) \mid \vc \ge \vx \ge \bm{0},\ \|\vx\|_1=\bar b \text{ and } s_{\max}(\vx) < 1\}$, where $\bar b\doteq\min\{b,\|\vc\|_1\}$.
We are now ready to show the approximation ratio to $\fImp$ of a solution computed by \ourAlg, in the general case of the direct escape regime, which depends on $\escCond$.

\begin{theorem}\label[theorem]{thm:approx}
	Fix any importance distribution $\impDist\in\Delta^{n_R-1}$. Let $\bm{x}^*$ be an optimal solution for $\invEscpeObj$ returned by~\ourAlg, and let
	$\bm{x}^{\mathrm{opt}}\in\argmin_{\bm{x}:\|\vx\|_1=\bar b} f_{\impDist}(\bm{x})$ be an optimal solution for $\fImp$. Assume the direct escape regime for both $\bm{x}^*$ and $\bm{x}^{\mathrm{opt}}$, we have that
	\begin{align*}
		\fImp(\bm{x}^*) \le \escCond(\bm{x}^*)\escCond(\bm{x}^{\mathrm{opt}}) \fImp(\bm{x}^{\mathrm{opt}}) \le \escCond^{2}\, f_{\impDist}(\bm{x}^{\mathrm{opt}}) \enspace.
	\end{align*}
\end{theorem}

Thus, for any distribution $\impDist$, \ourAlg is a $\escCond^2$-approximation for the weighted hitting time objective $\fImp$, which is a constant factor on graphs with bounded $\escCond$. Note that $\escCond$ can be large, e.g., as large as $\Theta(n)$ under a simple random walk, when more than $b$ nodes of $R$ have degree $d=\Theta(n)$ and a single neighbour in $B$, and there exists a node of $R$ with all its neighbors in $B$, it holds $\escCond(\vx)\ge d$ for every $\vx$ with $\|\vx\|_1=\bar b$.
Furthermore, when $\escCond=1$ over the relevant feasible solutions, an optimum returned by~\ourAlg is also optimal for $\fImp$.
We further note that $\escCond^2$ is a pessimistic upper bound attained only by graphs with very low one-step escape probabilities into $B$. 
That is, we will show in practice that an optimal solution to $\invEscpeObj$ as computed by~\ourAlg achieves a very small value once evaluated for $\fImp$, suggesting that our approximation ratio can be improved.

We conclude by noting that the assumption of~\Cref{thm:approx} on the optimum $\vx^{\mathrm{opt}}$ can be dropped, with a bound that depends uniquely on the solution $\vx^*$, i.e., which can be evaluated in practice.
Let $\instFac_{\impDist}(\vx)\doteq\bigl(1+\foneT(\vx)/(1-s_{\max}(\vx))\bigr)/\bigl(1+\foneT(\vx)\bigr)$.

\begin{corollary}\label[corollary]{cor:oneSided}
	Fix any importance distribution $\impDist\in\Delta^{n_R-1}$. 
	Let $\bm{x}^*$ be the minimizer of the  objective $\foneT(\vx)$ returned by~\ourAlg, and let
	$\bm{x}^{\mathrm{opt}}\in\argmin_{\bm{x}} f_{\impDist}(\bm{x})$ be an optimal solution for $\fImp$. 
	If $s_{\max}(\vx^*)<1$, then, for \emph{any} $\vx^{\mathrm{opt}}$,
	\begin{align*}
		\fImp(\bm{x}^*) \le \instFac_{\impDist}(\vx^*)\,\fImp(\bm{x}^{\mathrm{opt}})
		\le \tfrac{1}{1-s_{\max}(\vx^*)^2}\,\fImp(\bm{x}^{\mathrm{opt}}) \enspace.
	\end{align*}
\end{corollary}
The above guarantees rely on the \emph{exact optimality} of the solution returned by~\ourAlg, i.e., they do not hold for an arbitrary link-insertion vector $\vx$.
We also observe that the above bound is efficiently computable from the solution returned by~\ourAlg, since $1-s_{\max}(\vx^*) = \min_{i\in R}\escNode_i(\vx^*)$ and $\foneT(\vx^*)$ corresponds to the value computed by \ourAlg. That is, our guarantees provide an \emph{instance-dependent} approximation factor for minimizing $\fImp$~\citep{roughgarden2021beyond}, which is \NP-hard in general~\citep{Adriaens2023}\ifarxiv~(\Cref{app:nphard})\fi, provided that $\vx^*$ is in the direct escape regime. 
Thus, our corollary extends \Cref{thm:approx}, 
showing that we require the direct-escape regime only for $\vx^*$ in order to achieve an approximation of $\fImp$.
That is, our guarantee holds independently on the optimum of $\fImp$.
In~\appref{rem:largerB} we show how to use~\Cref{cor:oneSided} to reduce the number of link insertions in a solution $\vx^*$ while retaining approximation guarantees for $\fImp$.

From \Cref{thm:approx} and~\Cref{cor:oneSided}, by choosing $\impDist=\uR$, \ourAlg provides an approximation for the average hitting time objective of~\citet{Adriaens2023}.
Note that our result holds for arbitrary graphs and any admissible random-walk model, and not only for undirected graphs and simple random walks as in~\cite{Adriaens2023}.

\begin{corollary}\label[corollary]{cor:avgHit}
	Let $\bm{x}^*$ be a solution returned by \ourAlg under $\impDist=\uR$, and
	let $\optAvg\in\argmin_{\bm{x}}\fAvg(\bm{x})$ be an optimal solution of AHTM~(see~\appref{probl:probPrev})~\citep{Adriaens2023}. Since $f_{\uR}(\vx)=\fAvg(\vx)$, if $s_{\max}(\vx^*)<1$, then by~\Cref{cor:oneSided} we have
	\begin{align*}
		\fAvg(\bm{x}^*)\le \instFac_{\uR}(\vx^*)\,\fAvg(\optAvg)\le \tfrac{1}{1-s_{\max}(\vx^*)^2}\,\fAvg(\optAvg)\enspace.
	\end{align*}
	If moreover $s_{\max}(\optAvg)<1$, then by~\Cref{thm:approx}
	\begin{align*}
		\fAvg(\bm{x}^*)\le \min\big\{\escCond^{2},\,\instFac_{\uR}(\vx^*)\big\}\,\fAvg(\optAvg)\enspace.
	\end{align*}
	In particular, on any class of instances with bounded $\escCond$, \ourAlg is a polynomial-time $\escCond^2$-approximation algorithm for AHTM.
\end{corollary}

As already noted the guarantees of~\ourAlg hold for both directed and undirected graphs, differently from prior work, and the value $\instFac_{\uR}$ can be efficiently evaluated in practice, provided the direct escape regime of $\foneT(\vx^*)$. 
Furthermore, under the setting of simple random walks and $\impDist=\uR$ from~\cite{Adriaens2023} the time complexity of \ourAlg is $\bigO(m+n_R+b\log n_R)$, that is, almost linear in the graph's size. 
\Cref{thm:approx} holds for any $\impDist$.
In some applications the distribution $\impDist$ is expensive to compute, in~\appref{appsec:changingDist} we discuss how to use a different distribution (e.g., efficiently computable) to obtain guarantees on the final objective of~\fImp leveraging~\Cref{thm:approx}.

\para{General escape regime.}
\ourAlg's optimality is particularly useful in the direct escape regime.
However, once we fall outside the direct escape, we can no longer connect $\escProb_{\impDist}$ and $\fImp$, without additional assumptions.
In this section, we study two natural classes of input graphs for which a solution of~\ourAlg can provide tight approximation guarantees when evaluated under $\fImp$,
outside the direct escape regime.
More specifically, if even one node in $R$ has no positive-probability transition directly to $B$, then $s_{\max}(\bm{x})=1$ and the guarantees obtained for the direct-escape regime no longer hold.
That is, we have $\escCond=\infty$, even if both $\fImp$ and $\foneT$ are finite.
We let $H(\vx)=(R\cup B,E'(\vx))$ be the \emph{support graph} of the random walk induced by $\PMat(\vx)$, i.e., the (directed) graph with edge set $E'(\vx)=\{(i,j)\mid \PMat_{ij}(\vx)>0\}$ containing edges that can be traversed with non-zero probability under $\PMat(\vx)$.
For the admissible walk models we focus on since link insertions can only rescale transition probabilities over $G_R$, it holds $E'(\bm0)\subseteq E'(\vx)$ for every feasible $\vx$.
We write $H\doteq H(\bm0)$.
For $i\in R$, let $d_H(i,B)\doteq\min_{j\in B}d_H(i,j)$ be its minimum distance to $B$ in $H$, 
where $d_H(i,j)$ is the length (number of edges) of a shortest path from $i$ to $j$ in $H$, and $d_H(i,j)=\infty$ when no such path exists.
We let $\hor_R\doteq\max_{i\in R}d_H(i,B)$ be the \emph{escape radius} of $R$.
We note that $\hor_R$ is efficiently computable through a single multi-source BFS from $B$ by reversing the edges of $H$, yielding $d_H(i,B)$ for all $i\in R$ simultaneously.
Since $H$ is unweighted, this procedure has $\bigO(|V|+|E'(\bm 0)|)$ time complexity for both directed and undirected graphs.
When $\hor_R<\infty$, any $i\in R$ reaches $B$ with non-zero probability within $\hor\ge\hor_R$ steps in $H=H(\bm0)$. 
Moreover, since $E'(\bm0)\subseteq E'(\vx)$, we have $d_{H(\vx)}(i,B)\le d_{H(\bm0)}(i,B)\le\hor_R$, which holds for every feasible $\vx$.

Recall that $\bm{P}_R(\bm{x})$ is
the substochastic matrix encoding the transition probabilities over $H_R$, by definition we can express the probability that a walk $X_t, t\ge0$ for which $X_0 = i$ with $i\in R$ remains in $R$ for $\hor$ steps as
$(\bm{P}_R(\bm{x})^{\hor}\bm{1})_i=\Pr(X_1,\dots,X_{\hor}\in R\mid X_0=i)$. 
Its complement
\begin{align*}
\beta_i^{(\hor)}(\bm{x}) \doteq 1-\big(\bm{P}_R(\bm{x})^{\hor}\bm{1}\big)_i= \Pr(\exists\, t\le\hor:\ X_t\notin R\mid X_0=i)\enspace,
\end{align*}
corresponds to the \emph{$\hor$-step escape probability}, i.e., the probability of reaching $B$ in at most $\hor$
steps. 
We let
\begin{align*}
s^{(\hor)}_{\min}(\bm{x})\doteq
\min_{i\in R}\big(\bm{P}_R(\bm{x})^{\hor}\bm{1}\big)_i \, ,\qquad
s^{(\hor)}_{\max}(\bm{x})\doteq\max_{i\in R}\big(\bm{P}_R(\bm{x})^{\hor}\bm{1}\big)_i\enspace,
\end{align*}
be, respectively the lower and upper bounds of the $\hor$-step probability of remaining in $R$. 
In turn, we have
$s^{(\hor)}_{\min}(\vx)=1-\max_i\beta_i^{(\hor)}(\vx)$ and $s^{(\hor)}_{\max}(\vx)=1-\min_i\beta_i^{(\hor)}(\vx)$.
Note that for 
$\hor=1$ the above coincide with our previous definitions of $s_{\min}(\vx),s_{\max}(\vx)$, and the condition $s^{(\hor)}_{\max}(\bm{x})<1$ recovers our direct escape regime.

We now use the definitions introduced to bound the interval in which $\fImp$ ranges under the general escape regime, an analogous result to~\Cref{lemma:sandwich}.

\begin{lemma}\label[lemma]{lemma:sandwichEll}
Fix $\hor\ge \hor_R$, for any link-insertion vector $\bm{x}$ and any
$\impDist\in\Delta^{n_R-1}$, it holds that
\begin{align*}
(1-s^{(\hor)}_{\min}(\bm{x}))^{-1} &\mathrel{\overset{\textup{(a)}}{\le}} 1+\tfrac{\sum_{r=1}^{\hor}\impDist^\top\bm{P}_R(\vx)^{r}\bm1}{1-s^{(\hor)}_{\min}(\bm{x})} \mathrel{\overset{\textup{(b)}}{\le}}{} f_{\impDist}(\bm{x}) \\
&\mathrel{\overset{\textup{(c)}}{\le}} 1+\tfrac{\sum_{r=1}^{\hor}\impDist^\top\bm{P}_R(\vx)^{r}\bm1}{1-s^{(\hor)}_{\max}(\bm{x})} \mathrel{\overset{\textup{(d)}}{\le}}{} \hor(1-s^{(\hor)}_{\max}(\bm{x}))^{-1} \enspace.
\end{align*}
\end{lemma}
Note that for $\hor=1$ our result above recovers \Cref{lemma:sandwich}, since it holds $\impDist^\top\bm{P}_R(\vx)\bm1=\foneT(\vx)$.

Furthermore, \Cref{lemma:sandwichEll} bounds the objective $\fImp$ as a function of $\hor$, that is the objective $\fImp$ remains finite and its value depends on the bounds on the $\hor$-step escape probabilities. 
In turn, such bounds depend on the topology of $H$ and the transitions of $\PMat$.
We now show that the optimality of \ourAlg yields an instance-dependent guarantee even in the general escape regime, extending \Cref{cor:oneSided}.
Let $\instFac^{(\hor)}_{\impDist}(\vx)\doteq\bigl(1+\sum_{r=1}^{\hor}\impDist^\top\bm{P}_R(\vx)^{r}\bm1/(1-s^{(\hor)}_{\max}(\vx))\bigr)/\bigl(1+\foneT(\vx)\bigr)$.

\begin{corollary}\label[corollary]{cor:oneSidedEll}
	Fix any importance distribution $\impDist\in\Delta^{n_R-1}$.
	Let $\vx^*$ be the minimizer of $\foneT(\vx)$ returned by~\ourAlg, and let
	$\vx^{\mathrm{opt}}\in\argmin_{\vx}\fImp(\vx)$.
	For every $\hor\ge\hor_R$, and for \emph{any} $\vx^{\mathrm{opt}}$,
	\begin{align*}
		\fImp(\vx^*)\le \instFac^{(\hor)}_{\impDist}(\vx^*)\,\fImp(\vx^{\mathrm{opt}})
		\le \tfrac{\hor}{1-s^{(\hor)}_{\max}(\vx^*)}\,\fImp(\vx^{\mathrm{opt}})\enspace.
	\end{align*}
\end{corollary}

For $\hor=\hor_R=1$ it holds $\instFac^{(1)}_{\impDist}=\instFac_{\impDist}$, and we recover \Cref{cor:oneSided}.
Note that the value of $\instFac^{(\hor)}_{\impDist}(\vx^*)$ can be evaluated in practice in $\bigO(\hor(|E_R|+n_R))$ time (see~\appref{rem:computeEll}).
As in~\Cref{cor:oneSided}, our bound relies on the exact optimality of $\vx^*$ for $\foneT$.
Note that \ourAlg does not control $s^{(\hor)}_{\max}(\vx^*)$, thus the approximation factor may be large when some node of $R$ has small escape probability over $\hor$ steps.
To obtain an a-priori bound, we specialize our analysis by considering specific properties of the input graphs. We say that a link-insertion vector $\vx$ satisfies the \emph{$\escComp$-escape condition} if for $\escComp\ge 1$ it holds
\begin{inparaenum}[($i$)]
	\item $1-s^{(\hor)}_{\min}(\bm{x})\le \escComp \escProb_{\impDist}(\bm{x})$; and
	\item ${\escProb_{\impDist}(\bm{x})} \le \escComp(1-s^{(\hor)}_{\max}(\bm{x}))$.
\end{inparaenum} 
That is, the value of $\escProb_{\impDist}$ is related to the $\hor$-step escape probabilities through parameter $\escComp$. %
The next result, holds for the family of graphs where any link-insertion vector satisfies the $\escComp$-escape condition.

\begin{proposition}\label[proposition]{prop:generalApprox}
Let $G$ be a graph for which any link-insertion vector with $\|\vx\|_1=\bar b$ satisfies the $\escComp$-escape condition.
For any distribution $\impDist\in\Delta^{n_R-1}$ and $\hor\ge\hor_R$ \ourAlg outputs a solution $\bm{x}^*$ such that
\[
f_{\impDist}(\bm{x}^*)\le \hor\,\escComp^{2}\,f_{\impDist}(\bm{x}^{\mathrm{opt}}) \enspace,
\]
where $\bm{x}^{\mathrm{opt}}\in\argmin_{\bm{x}:\|\vx\|_1=\bar b} f_{\impDist}(\bm{x})$.
\end{proposition}
For $\hor=1$ (i.e., in the direct escape regime) we have $1-s^{(1)}_{\max}(\vx)=\min_i\beta_i(\vx)$ and $1-s^{(1)}_{\min}(\vx)=\max_i\beta_i(\vx)$, 
while $\escProb_{\impDist}(\vx)\in[\min_i\beta_i(\vx),\allowbreak \max_i\beta_i(\vx)]$ and the $\escComp$-escape condition is verified with
$
\escComp=\max\{\tfrac{\escProb_{\impDist}}{\min_i\beta_i},\allowbreak \tfrac{\max_i\beta_i}{\escProb_{\impDist}}\}
\le\tfrac{\max_i\beta_i}{\min_i\beta_i}=\escCond$,
and therefore $\hor\escComp^2\le\escCond^2$, recovering the guarantees of \Cref{thm:approx}. Combining \Cref{prop:generalApprox} with \Cref{cor:oneSidedEll}, under the $\escComp$-escape condition it holds $\fImp(\vx^*)\le\min\{\hor\escComp^2,\allowbreak\instFac^{(\hor)}_{\impDist}(\vx^*)\}\,\allowbreak\fImp(\vx^{\mathrm{opt}})$, where the second factor is computed from the solution $\vx^*$ of \ourAlg. We briefly discuss when~\Cref{prop:generalApprox} yields a constant-factor approximation to $\fImp$.
Fix $\hor=\hor_R$, this holds under the following conditions:
\begin{inparaenum}[($i$)]
	\item \emph{small radius}: every node in $R$ can reach $B$ within a constant number of steps, i.e., $\hor_R=\bigO(1)$, so that $\hor=\bigO(1)$;
	\item \emph{no bottleneck}: every node in $R$ escapes $R$ within $\hor$ steps with probability $\Omega(1)$, i.e., $\min_{i}\beta^{(\hor)}_i(\vx)=\Omega(1)$; and
	\item \emph{boundary mass}: the one-step escape optimized by~\ourAlg is large, i.e., $\escProb_{\impDist}(\vx) = \sum_{i\in R} {\impDisti}_i \escNode_i(\vx) = \Omega(1)$.
\end{inparaenum}
Upon these conditions we have $\escComp=\bigO(1)$ and $\hor=\bigO(1)$, hence $\hor\escComp^2=\bigO(1)$.
Since the $\escComp$-escape condition must hold for every link-insertion vector, $\escComp$ cannot be computed in general.
We further characterize condition ($ii$) in~\appref{appsec:synthetic}.
Note that evaluating a single vector $\vx$ provides a lower bound on $\escComp$. In our experiments such lower-bound can be large, e.g., $\escComp\ge\rhoZeroMath$, thus $\hor\escComp^2$ is not always informative. 

We summarize the approximation factors of this section in~\Cref{tab:guarantees} in the appendix.
We discuss a different class of input graphs for which \ourAlg can be effective in~\appref{appsec:uniformEscape}. We leave as a future direction characterizing specific classes on which \ourAlg provides a constant factor approximation for $\fImp$.
In our experiments \ourAlg is highly effective for $\fImp$ (see \Cref{sec:Exps}), suggesting that our results can be extended to real-world classes such as power-law graphs.

\begin{figure}[t]
	\centering
	\includegraphics[width=0.42\textwidth]{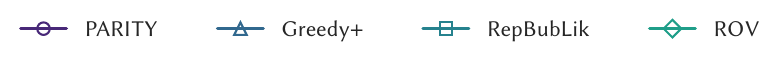}
	\begin{tabular}{c}
		\includegraphics[width=0.4\textwidth]{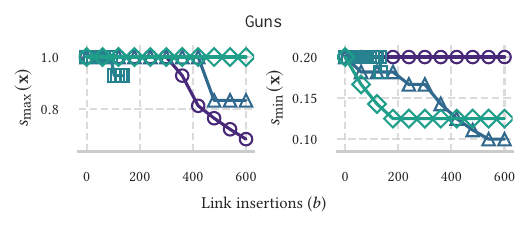}\\
		\includegraphics[width=0.4\textwidth]{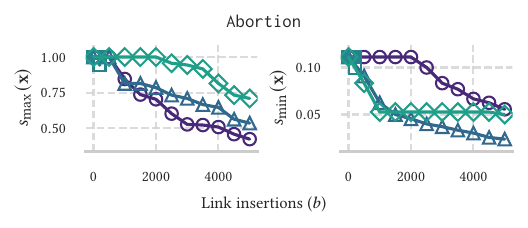}\\
	\end{tabular}
	\caption{Values of stay probabilities $s_{\max}(\vx)$ and $s_{\min}(\vx)$ over $R$, for increasing budget $\budg$.}
	\label{tab:staticMinRes}
\end{figure}

\begin{figure}[t]
	\centering
	\includegraphics[width=0.42\textwidth]{plots/onestep/legend.pdf}
	\begin{tabular}{ll}
		\includegraphics[width=0.18\textwidth]{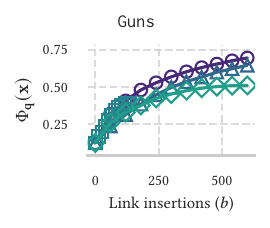}&
		\includegraphics[width=0.18\textwidth]{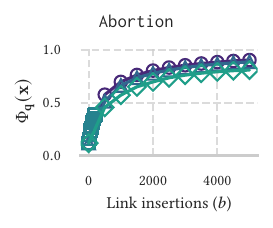}\\
	\end{tabular}
	\caption{Escape $\escProb_{\impDist}(\vx)$ (\Cref{eq:escapePhi}), for increasing budget $\budg$.}
	\label{tab:escObj}
\end{figure}

\begin{figure*}[t]
	\centering
	\includegraphics[width=0.8\textwidth]{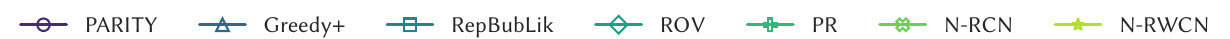}
	\begin{tabular}{lllll}
		\includegraphics[width=0.13\textwidth]{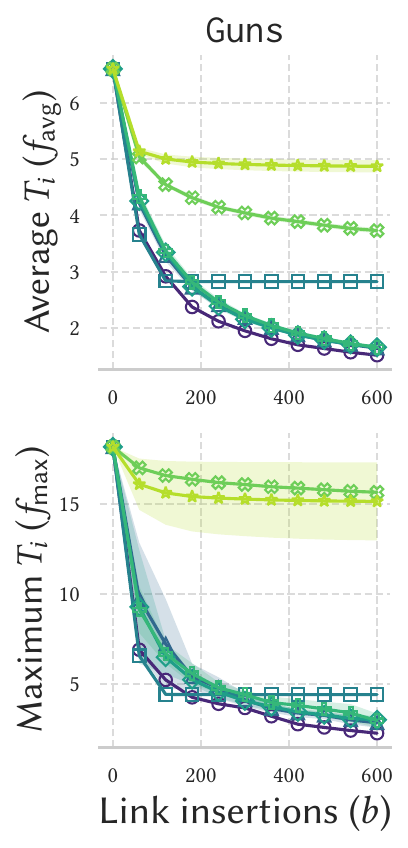}&
		\includegraphics[width=0.13\textwidth]{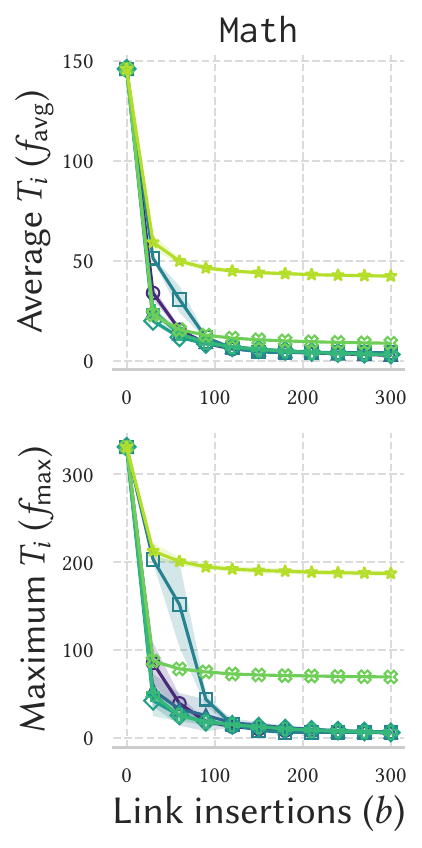}&
		\includegraphics[width=0.13\textwidth]{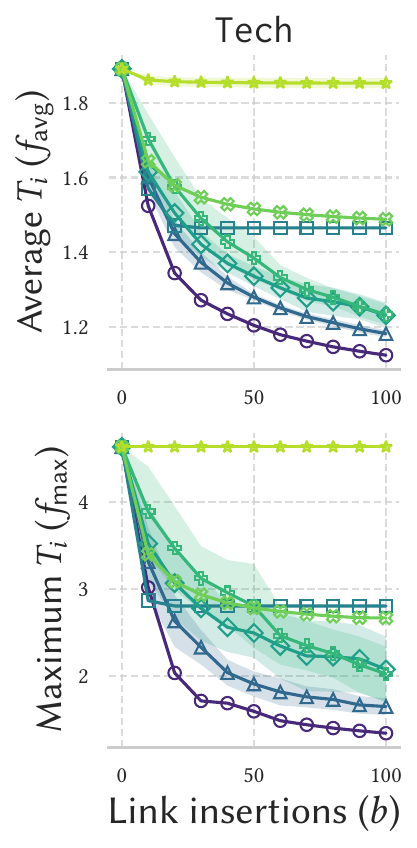}&
		\includegraphics[width=0.13\textwidth]{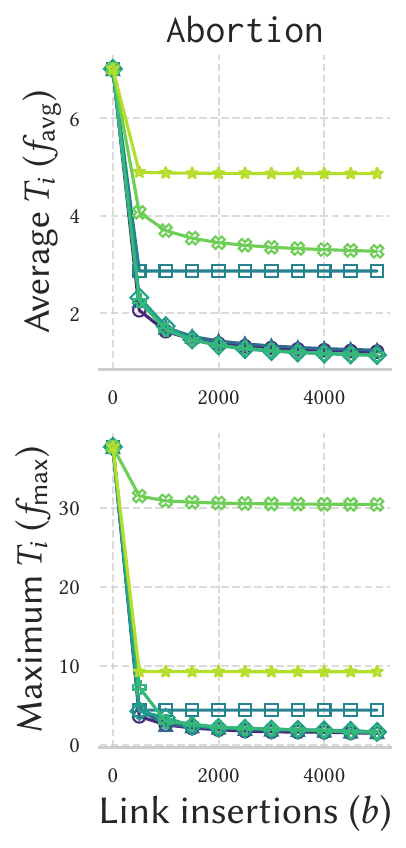}&
		\includegraphics[width=0.13\textwidth]{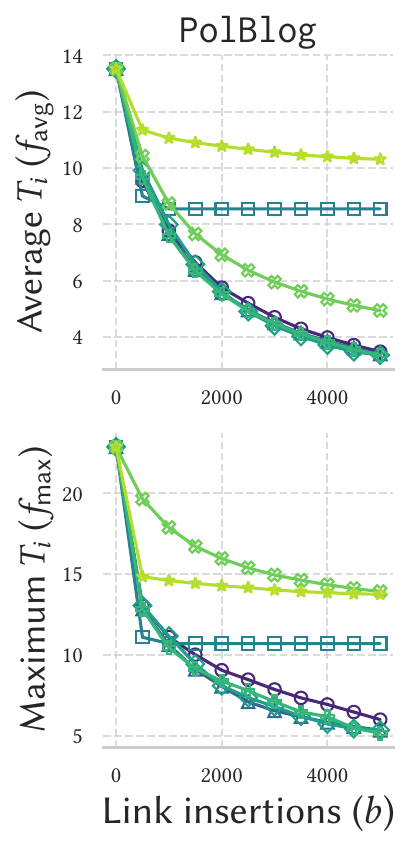}
		\\
	\end{tabular}
	\caption{Average hitting time \fAvg and maximum hitting time \fMax over $R$, for increasing budget $\budg$.}
	\label{tab:averageMaxHit}
\end{figure*}
\section{Experimental evaluation}
\label{sec:Exps}

Our experimental evaluation has the following goals: 

\para{Q1}.~Assess the value of the optimal objective reported by~\ourAlg for~\Cref{probl:ournewProbl} (\Cref{subsec:expEscape});\\
\para{Q2}.~Evaluate \ourAlg as proxy for established hitting-time metrics (\Cref{subsec:expHTM});\\
\para{Q3}.~Assess the scalability of~\ourAlg on large datasets, especially on directed graphs (\Cref{subsec:expsEff})\ifarxiv;\\
\para{Q4}.~Study synthetic graph families to assess when \ourAlg is a faithful proxy for $\fAvg$ (\Cref{appsec:synthetic});\\
\para{Q5}.~Evaluate \ourAlg for $\fAvg$ on large graphs (\Cref{appsec:largeHT})\fi.

We further report the approximation factors of~\Cref{cor:oneSided,cor:oneSidedEll} under the setting of \textbf{Q2}, over all graphs considered, computed from the solution of \ourAlg, in \appref{fig:factorsAll}.

\para{Baselines and setup.} We compare against state-of-the-art algorithms for polarization reduction through link insertions, based on hitting-time objectives. 
Our two major baselines are: 
(1) \repubB, \citep{haddadan2021repbublik}, which minimizes the \emph{bubble radius};
(2) \greedyB~\citep{Adriaens2023}, which aims to reduce the average and maximum hitting time over nodes in $R$.
We consider several other baselines, described in~\Cref{appsec:additionalBL}.
Due to the high computational cost of running the baselines (\Cref{subsec:expsEff}) we run each baseline once on \abortionData, \polBloData, and \socioData, and \seedNumRuns\ times on \gunsData, \mathData, and \techData, reporting the mean and standard deviation of the results, similarly we also run~\ourAlg once, given its extremely stable runtime (i.e., less than 1\% of variability across different runs). 
For all baselines, we use their default parameters as specified in the code\-base of previous work~\Cref{appsec:parameters}.
A key advantage of \ourAlg is that, unlike baselines, it does not require any hyper-parameters. 
Furthermore, our algorithm is \emph{deterministic}. 

The six small datasets of~\Cref{tab:datasets} form a standard benchmark by~\citet{haddadan2021repbublik}, with annotated partitions $R$ and $B$ (\Cref{app:data}).
Given that existing methods do not handle different walk models we consider simple random walks over undirected graphs $G$ when comparing \ourAlg with other baselines.
For each dataset, we considered its largest (strongly) connected component, which is required by prior work~\citet{Adriaens2023} (see \Cref{tab:datasets}).
Instead, for directed graphs we will consider $\PMat = \PMat^{\PR}_R$ since it enjoys $s_{\max}(\vx) < 1$.
The largest connected component is used both to evaluate the objective \probMinHit and as input to~\ourAlg in the comparison with prior methods. In~\appref{appsubsec:missingRes}, we additionally evaluate~\ourAlg on the entire directed graph $G$ using the PageRank model $\PMat=\PMatPR$.

\para{Evaluation metrics.} All methods return a set of links to be added to $G$. 
To assess the quality of the link insertions we consider: the objective function of~\probMinHit: $\foneT$ (or $\escProb_{\impDist}$ from~\Cref{eq:escapePhi}), for $\impDist=\uR$; $f_{\text{avg}} \doteq f_{\impDist}$ for $\impDist = \uR$, i.e., the \emph{average} hitting time; 
and $f_{\text{max}} \doteq \max_{i\in R} T_i(\bm{P}(\bm{x}))$, i.e., the \emph{maximum} hitting time over $R$, as considered in previous work~\citep{Adriaens2023,haddadan2021repbublik}. See~\Cref{appsec:baselinesStat} for more details.
The objectives are computed via matrix inversion but for large graphs.
Details on the datasets and additional results are provided in~\Cref{app:data} and~\appref{appsubsec:missingRes}. See~\Cref{app:code} for our code repository.

\subsection{Escape maximization}
\label{subsec:expEscape}

We address \textbf{Q1} by studying the one-step escape objective minimized by \ourAlg (or equivalently the maximization of $\escProb_{\impDist}$).

\vspace{1mm}
\noindent\textbf{Setting.}
We fix $\impDist=\uR$ as uniform over $R$, and a simple random walk $\PMat=\PMatSW_R$.
We run all methods on the six small datasets of \Cref{tab:datasets}, from \gunsData to \socioData.
We restrict \textbf{Q1} and \textbf{Q2} to such small datasets due to the poor scalability of state-of-the-art methods (see \textbf{Q3}).
For increasing budget $\budg$ we measure, for the solution returned by each method: the value $s_{\max}(\vx)$ and $s_{\min}(\vx)$, and the escape objective $\escProb_{\impDist}(\vx)$.

\noindent\textbf{Results.}
We report some representative behaviors of $s_{\max}(\vx)$ and $s_{\min}(\vx)$ in \Cref{tab:staticMinRes}, and the escape objective in \Cref{tab:escObj}.
Results on the remaining datasets are deferred to \appref{appsubsec:missingRes}.
First, we note that as $\budg$ grows, \ourAlg reduces $s_{\max}(\vx)$ (i.e.,  below 1) even if not directly optimizing for it.
That is, \ourAlg reaches the \emph{direct-escape} regime, under which the approximation guarantee of \Cref{thm:approx} holds.
In this regime, the pessimistic upper bound from~\Cref{cor:oneSided} certifies that a solution of~\ourAlg is a $1.2$-approximation to $\fImp$ on \abortionData, for example ($\budg=2.5\,K$, see~\appref{fig:factorsAll}).
We observe, however that~\ourAlg does not always report a solution in such regime, as we discuss in~\appref{appsubsec:missingRes}. In such cases~\Cref{cor:oneSidedEll} provides an approximation factor for the solution of~\ourAlg, for example on \socioData ($\budg=2\,K$) the factor is less than 5.
In fact, \ourAlg achieves remarkable results for the minimization of $\fImp$ (see~\textbf{Q2}). 
Concerning $s_{\min}$ we note that \greedyB is among the most effective baselines in minimizing such quantity. 
	We also report the escape objective $\escProb_{\impDist}$ in \Cref{tab:escObj}. As expected from our theoretical results, \ourAlg attains the best value at every value of $\budg$. We observe different trends: on~\gunsData, \ourAlg improves $\escProb_{\impDist}$ over the baselines by a larger amount than on~\abortionData, especially at larger $\budg$.
We defer to~\appref{appsubsec:missingRes} for the results on directed graphs.

\vspace{1mm}
\noindent\textbf{Summary.}
As captured by our analysis \ourAlg is optimal for the new objective of~\Cref{probl:ournewProbl}. 
We also note that the value of $\escProb_{\impDist}$ remains high e.g., below $0.8$ in many datasets, suggesting a high degree of separation between $R$ and $B$ in real world networks and the need of a large number of link additions to optimize OSEP.
Furthermore, the fact that $s_{\max}(\vx^*)<1$ suggests that $\escProb_{\impDist}$ is also a well-motivated objective for hitting-time minimization.

\subsection{Hitting time minimization}
\label{subsec:expHTM}

We now answer \textbf{Q2} by evaluating \ourAlg on the average and maximum hitting-time metrics of previous work~\citep{Adriaens2023}.
We use the same setup as \textbf{Q1}.

\noindent\textbf{Results.}
\Cref{tab:averageMaxHit} reports our results.
We observe that \ourAlg is always among the methods reporting the smallest values of $\fAvg$ and $\fMax$.
On \gunsData, \mathData, \techData, and \abortionData it attains the smallest average and maximum hitting time among all methods.
On \polBloData it reports a comparable result to the best methods.
That is, \ourAlg matches or improves over methods designed specifically for hitting times, such as \greedyB~\citep{Adriaens2023} and \repubB~\citep{haddadan2021repbublik}.
This confirms our theoretical insights from~\Cref{sec:guarantees}, and the experiments for \textbf{Q1}.
More specifically, on these datasets the one-step escape objective is a faithful proxy for hitting times.
We note that while $s_{\max}(\vx) = 1$ for dataset~\mathData, for example, \Cref{cor:oneSidedEll} provides an approximation factor for the solution of \ourAlg, (see~\appref{fig:factorsAll}).
We also note that among our baselines, \greedyB is the 
algorithm reporting solutions with smaller $\fAvg$ and $\fMax$, as it is specifically designed for such objectives.
For $\budg\le|R|$ all methods perform exactly $\budg$ link insertions, while for $\budg>|R|$ \repubB cannot insert further links, given its implementation (\Cref{appsec:parameters}).

\begin{figure}[t]
	\centering
	\begin{tabular}{ll}
		\includegraphics[width=0.24\textwidth]{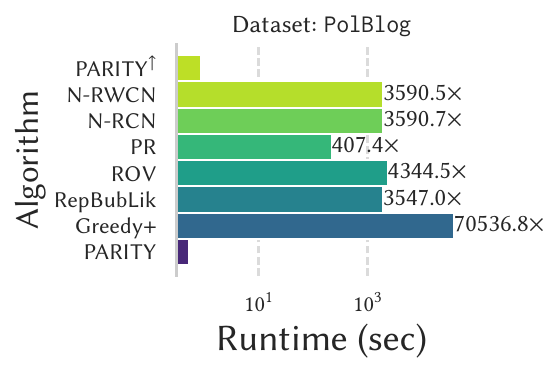}&
		\includegraphics[width=0.24\textwidth]{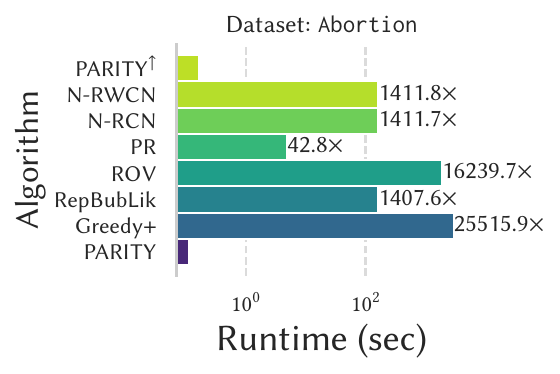}\\
	\end{tabular}
	\caption{Runtime of all algorithms to process the highest value of $\budg$ in the setting of \Cref{tab:averageMaxHit}. We use $\ourAlg^{\uparrow}$, to mark the runtime on directed graphs. We also report the speedup of~\ourAlg over each baseline algorithm on undirected graphs.}
	\label{fig:rtPlots}
\end{figure}

In addition to solution quality, \ourAlg is orders of magnitude faster than every baseline achieving a similar quality, as we show in~\Cref{fig:rtPlots}.
The speedup over \greedyB reaches four to five orders of magnitude: \ourAlg runs in $0.12$ seconds on \abortionData, where \greedyB requires more than $50$ minutes.
On \polBloData \greedyB requires more than ten hours, while \ourAlg terminates in under a second, similar speedups also apply compared to~\repubB, we report missing results in~\appref{figApp:rtPlots}.

\vspace{1mm}
\noindent\textbf{Summary.}
\ourAlg outputs solutions of extremely high quality for the minimization of $\fAvg$ and $\fMax$, matching state-of-the-art methods designed for such objectives.
Furthermore \ourAlg achieves orders of magnitude of speedup over existing methods.
Overall our results support the use of our new objective~\Cref{eq:escapePhi} as a proxy for optimizing hitting-time based metrics, as also captured by our theoretical results.

\subsection{Efficiency and scalability}\label{subsec:expsEff}

We address \textbf{Q3}, i.e., we assess the scalability of~\ourAlg to large graphs that the current methods cannot process.

\textbf{Results.}
We consider the four large graph/partition instances from~\Cref{tab:datasets}; current methods cannot process these instances.
See~\Cref{app:data,appsec:parameters} for more details on the setup.

\begin{figure}[t]
	\centering
	\includegraphics[width=0.42\textwidth]{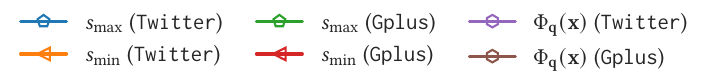}\\
	\begin{tabular}{c}
		\includegraphics[width=0.73\columnwidth]{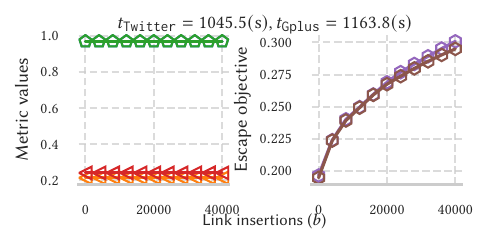}
	\end{tabular}
	\caption{Scalability of~\ourAlg on the directed large graphs \texttt{Twitter} and \texttt{Gplus} (partition $R$ and $B$ obtained as from~\Cref{app:data}), PageRank walks $\PMatPR_R$, with personalization proportional to the node degree. We show $s_{\max}(\vx)$, $s_{\min}(\vx)$, and the escape objective $\escProb_{\impDist}$ from~\Cref{eq:escapePhi}, for increasing budget $\budg$, and the total runtime in seconds.}
	\label{fig:bigGraphsDir}
\end{figure}

We report~\ourAlg's runtime together with $s_{\max}(\vx)$, $s_{\min}(\vx)$, and objective $\escProb_{\impDist}$, for increasing budget $\budg$, in \Cref{fig:bigGraphsDir} and \appref{fig:bigGraphUnd}.
On such massive graphs we cannot compute \fAvg and \fMax exactly (as they require a matrix inversion) however $\escProb_{\impDist}$ is efficiently computable, providing another advantage of our new objective\ifarxiv; we estimate \fAvg by sampling in~\Cref{appsec:largeHT}\fi.
We note that~\ourAlg can process $\budg = 40\,000$ in about $12$ to $20$ minutes, even on \texttt{Gplus}, which has $9.2$M edges.
Objective $\escProb_{\impDist}$ grows steadily with the budget on every graph, showing that~\ourAlg optimizes the~\probMinHit at scale, providing an extremely useful tool for bridging opposite groups on massive networks.
While we cannot use the value of $s_{\max}(\vx^*)$ to obtain tight guarantees on $\fImp$, since it is very close to 1,
we rely on \Cref{cor:oneSidedEll} to obtain an approximation factor for AHTM (see~\appref{fig:factorsAll}).

\vspace{1mm}
\noindent\textbf{Summary.}
\ourAlg scales to graphs with millions of edges that cannot be processed through current methods, designed for hitting time objectives. These results coupled with \textbf{Q2} suggest that our method can be highly effective in practice to bridge disparate groups on massive modern graphs with provable guarantees.

\balance
\section{Related work}
\label{sec:relwo}
There is extensive literature 
on the problem of modifying the structure of a graph
to optimize specific properties.
We now focus on methods that alter the graph structure to optimize hitting-time-based objectives. 
We defer to~\appref{app:relwoExtra} for additional discussion.

\para{Link-insertion methods.}
Link insertion has been studied as a strategy to mitigate adverse phenomena in graphs, 
such as polarization and echo chambers, by enhancing connectivity between disparate groups~\citep{colin2024optimizing,cinus2023rebalancing, chitra2020analyzing}. 
\citet{haddadan2021repbublik} define a node-level score \emph{based on hitting times}, 
and the average score yields a global measure of the bias in a graph. 
They propose greedy algorithms to reduce this bias by adding or swapping $k$ edges, 
leveraging the monotonicity and submodularity of the objective and sampling approaches for efficiency.
\citet{Adriaens2023} study the problem of adding edges to \emph{directly minimize} the hitting-time 
for a partition of the nodes in two groups, 
in contrast to earlier works that designed methods to \emph{maximize the reduction} in hitting-time-based objectives.  
\citet{Adriaens2023} show that the average hitting time is supermodular,
using this result to obtain bicriteria greedy methods.
Their methods compute a $\bigO(1+\varepsilon)$-approximation of the optimum over $\budg$ insertions,
by performing $\lceil \budg\ln(n^3/\varepsilon)\rceil$ link insertions (i.e., a bicriteria algorithm).
To the best of our knowledge, no current method can optimize AHTM with exactly $\budg$ link insertions.
Their methods are not scalable in practice and cannot be used on directed graphs, as we show in~\Cref{sec:Exps}.

\para{Edge-rewiring methods.} 
A different approach is to \emph{rewire} edges to optimize 
desirable properties~\citep{chan2016optimizing, sydney2013optimizing}. 
Such an operation is suitable in specific recommender-systems applications, e.g., 
``what to watch next'' recommendations in video-sharing platforms~\citep{fabbri2022rewiring}.  
Existing works apply greedy strategies for maximizing hitting-time reduction 
\citep{fabbri2022rewiring}, 
or for reducing the time spent on a given group of nodes associated with harmful content
\citep{coupette2023reducing}.
These works strongly differ from our setting, 
as we do not consider edge rewiring operations.

\para{Polarization metrics.}
A rich literature proposes polarization metrics (see the survey by \citet{interian2023network}); 
notably, \citet{garimella2018quantifying} introduce the random walk controversy (RWC) score, 
which captures cross-group exposure. 
Adding links to minimize RWC is a computationally challenging task, 
our baseline ($\mathsf{ROV}$) for this task is shown to perform poorly in our setting, see~\Cref{sec:Exps}.

\section{Conclusion}
\label{sec:concl}

We study the problem of adding links to reduce separation between two groups and introduce an efficiently computable expected one-step escape objective.
Our method \ourAlg optimizes this objective exactly in polynomial time for admissible models, including simple random walks and PageRank.
We establish approximation guarantees relating the solutions of \ourAlg to the weighted average hitting time objective. That is, we obtain approximation factors that are computable from the solution of~\ourAlg whenever every node of $R$ can reach $B$, and conditional factors characterizing when such factors are constant.
Experiments show that~\ourAlg matches or improves hitting-time metrics while running up to $70\,000\times$ faster, scaling to large directed graphs beyond the reach of prior methods.
Our objective can be a weak proxy for hitting times on graphs with bottlenecks, where our approximation factors are large.

Future work includes tightening the approximation bounds, optimizing link insertions jointly across more than two groups, identifying graph classes with near-optimal guarantees, and applying~\ourAlg to domains such as Markov Decision Processes and Graph Neural Networks (see~\appref{app:relwoExtra}).

\begin{acks}
We thank Meher Chaitanya for pointing out a critical error in an earlier version of this manuscript.

This research was supported by the Swedish Research Council under the Centre for AI Reasoning in Mathematics and Software (2026-02116) and the project ExCLUS (2024-05603), the Marie Curie Doctoral Training Network ARMADA (101168951), and the Wallenberg AI, Autonomous Systems and Software Program (WASP) funded by the Knut and Alice Wallenberg Foundation.
\end{acks}
\clearpage

\bibliography{ourbibicml}
\bibliographystyle{ACM-Reference-Format}

\newpage
\appendix

\ifarxiv %
\section*{Disclosure of AI Use}
We used large language models (Claude Opus 5.5, Fable 5.2, GPT Astra, and Gemini 3.1 Pro) to edit the text, to write code for the experiments and the C++ implementation, to produce the scripts generating plots and tables, to draft and check theoretical results, and to search the related literature.
The authors came up with the new objective and its use for the average hitting time formulation of previous work, and with the efficient algorithm~\ourAlg.
The authors verified all outputs, including every proof and citation, and take full responsibility for the content of this paper.
\fi

\ifarxiv %
\section{Further preliminaries}\label{app:prels}
For any $i \in R$ and $k \geq 0$, let 
$Y_{k,i} \doteq \indic[\{ X_0,\ldots, X_k\} \cap B \neq \emptyset \mid X_0=i]$. 
When $Y_{k,i}=0$ the first $k$ steps of the random walk, starting from $X_0 = i$, 
with $i\in R$, remain entirely within $R$. 
Let $Z_i$ be a random variable denoting the first index $j \geq 0$ such that $X_j \in B$, 
conditioned on $X_0 = i$. 
For any $k \geq 0$, we have $Z_{i} > k$ if and only if $Y_{k,i}=0$. 
The hitting time can be expressed~as
\begin{align}
	\label{eq:relationhittingtime-prob}
	T_{i} &=
	\sum_{k=0}^{\infty} k \Pr\left[Z_i = k\right] = 
	\sum_{k=0}^{\infty} \Pr\left[Z_i > k\right]  \,  .
\end{align}

\begin{align}
	\label{eq:relationtransition}
	\Pr\left[Y_{k,i}=0\right] =  \bm{e}_i^\top (\bm{P}_R)^k \bm{1} \,  .
\end{align}

Combining~\Cref{eq:relationhittingtime-prob,eq:relationtransition} yields $T_i=\sum_{k=0}^{\infty}(\bm{P}_R^{k}\bm{1})_i$. 
We let $\bm{T}$ be the \emph{hitting-time vector} with entries $T_i, i\in [n_R]$.  
The hitting-time vector is expressed through the \emph{fundamental matrix} of the walk as follows.
Let $\bm{P}_R$ be substochastic associated with a graph where every node of $R$ can be absorbed into $B$ with probability $1$, so that $\bm{I}-\bm{P}_R$ is invertible.

\begin{definition}\label[definition]{def:fundMatrix}
	 Under the condition above, we let \emph{fundamental matrix} of the walk be
	\begin{align*}
		\bm{N}\doteq(\bm{I}-\bm{P}_R)^{-1}=\sum_{k=0}^{\infty}\bm{P}_R^{k}\enspace,
	\end{align*}
	where $N_{ij}$ is the expected number of visits to $j\in R$ before visiting $B$, starting from $i\in R$. 
\end{definition}
The hitting-time vector can be expressed as
\[
\bm{T}=\bm{N}\bm{1}=(\bm{I}-\bm{P}_R)^{-1}\bm{1}\enspace,
\]
which we will use frequently.

\begin{problem}[\avgProb~\cite{Adriaens2023}]
	\label{probl:probPrev}
	Given an integer \emph{edge budget} $\budg \geq 1$, the \emph{Average Hitting Time Minimization} problem is defined  
	\begin{align*}
		&\min_{\bm{x}} \sum_{i \in R} \frac{1}{|R|}   T_i(\bm{P}(\bm{x})) \quad \mbox{ such that }\\
		&\tag{$\ast$} \bm{0} \leq \bm{x} \leq \bm{c} \quad\text{ and }\quad
		\lVert \bm{x} \rVert_{1} \leq b   \enspace  .
	\end{align*}  
\end{problem}

\begin{definition}\label[definition]{def:approx}
	Consider a minimization of a non-negative objective, and let $\mathrm{OPT}(I)$ denote the optimal value on an instance $I$. 
	For $\rho \ge 1$, a polynomial-time algorithm $\mathcal{A}$ is a \emph{$\rho$-approximation algorithm} if, for every instance $I$, $\mathcal{A}$ returns a solution with cost $\mathcal{A}(I) \le \rho \cdot \mathrm{OPT}(I)$. We call $\rho$ the \emph{approximation factor} of $\mathcal{A}$.
\end{definition}

\begin{definition}\label[definition]{def:PerronRoot}
	Let $\bm{A} = (a_{ij})$ be a non-negative $n \times n$ sub-stochastic matrix, i.e., $a_{ij} \ge 0$ and $\sum_{j=1}^n a_{ij} \le 1$ for all $1 \le i \le n$.
	The \emph{Perron root} of $\bm{A}$ is $\lambda(\bm{A}) = \max\{\, r \in \mathbb{R} : \exists\, \vv \neq \bm{0},\ \bm{A}\vv = r\vv \,\}$. By the Perron--Frobenius theorem $\lambda(\bm{A})$ equals the spectral radius of $\bm{A}$ and is attained by a non-negative eigenvector $\vv \ge \bm{0}$.
\end{definition}

\begin{definition}\label[definition]{def:TV}
	Let $\bm{z}_1,\bm{z}_2$ be two discrete distributions defined on a set $\mathcal{Z}$ we then let the \emph{total variation distance} $d_{TV}(\bm{z}_1,\bm{z}_2)$ be
	\[
	d_{TV}(\bm{z}_1,\bm{z}_2)\doteq \frac{1}{2}\sum_{i\in\mathcal{Z}} |\bm{z}_1(i)-\bm{z}_2(i)| = \frac{1}{2} ||\vz_1 - \vz_2||_1 \enspace.
	\]
\end{definition}

\begin{theorem}[Collatz--Wielandt bound, Theorem 8.1.26~\cite{Horn2013Matrix}]\label[theorem]{thm:collatzWielandt}
	Let $\bm{A}$ be a non-negative $n \times n$ matrix with Perron root $\lambda(\bm{A})$, and let $\vv > \bm{0}$ be any strictly positive vector. Then
	\begin{align*}
		\min_{1 \le i \le n} \frac{(\bm{A}\vv)_i}{v_i} \;\le\; \lambda(\bm{A}) \;\le\; \max_{1 \le i \le n} \frac{(\bm{A}\vv)_i}{v_i} \enspace.
	\end{align*}
	By setting $\vv = \bm{1}$ it holds $\min_i (\bm{A}\bm{1})_i \le \lambda(\bm{A}) \le \max_i (\bm{A}\bm{1})_i$.
\end{theorem}

Given vectors $\vu, \vv \in \R^n$ we will denote their inner product with $\langle\vu, \vv\rangle = \vu^\top \vv$.
For $p,q\in[1,\infty]$ with $\tfrac{1}{p}+\tfrac{1}{q}=1$, the norms $\lVert\cdot\rVert_p$ and $\lVert\cdot\rVert_q$ are dual to each other, i.e., $\lVert\bm{u}\rVert_q=\sup_{\lVert\bm{v}\rVert_p\le1}\langle\bm{u},\bm{v}\rangle$~\cite[App. A.1.6]{boyd2004convex}. The following inequality follows.
\begin{fact}[Hölder's inequality~\cite{boyd2004convex}]\label[fact]{fact:holder}
	Let $p,q\in[1,\infty]$ satisfy $\tfrac{1}{p}+\tfrac{1}{q}=1$. Then for all $\bm{u},\bm{v}\in\mathbb{R}^n$,
	\begin{align*}
		|\langle\bm{u},\bm{v}\rangle|\;\le\;\lVert\bm{u}\rVert_p\,\lVert\bm{v}\rVert_q\enspace.
	\end{align*}
	Note that for $(p,q)=(1,\infty)$, it holds $|\langle\bm{u},\bm{v}\rangle|\le\lVert\bm{u}\rVert_1\lVert\bm{v}\rVert_\infty$.
\end{fact}

\section{Missing proofs}\label{app:proofs}
\begin{proof}[Proof of~\Cref{lemma:objHitGeneral}]
    Recall that by \Cref{eq:oneHit}, we obtain
    \begin{align}
    	\label{eq:tmpproof}
        \oneT_i(\PMat(\bm{x})) = \bm{e}_i^\top \bm{P}_R(\bm{x}) \bm{1}  \enspace.
    \end{align}
    Using the definition of~\probMinHit (i.e., \Cref{opt_star}) we have that
    \begin{align*}
    \foneT(\bm{x}) &= \sum_{i\in R} {\impDisti}_i \oneT_i(\PMat(\bm{x})) \\
    &= \sum_{i\in R} {\impDisti}_i\bm{e}_i^\top \bm{P}_R(\bm{x})\bm{1}=\impDist^\top \PMat_R(\bm{x})\bm{1} \,.
    \end{align*}
\end{proof}

\begin{proof}[Proof of~\Cref{prop:specialCases}]
	\textbf{Simple random walk.} We first prove $(i)$. Recall that by definition under the simple random walk it holds that $\bm{P}_R^{\SW}(\bm{x})=\bm{D}(\bm{x})\bm{A}_R$ 
	hence for any link-insertion vector $\vx$ we can express 
	\[
	\oneT_i(\PMatSW_R(\bm{x}))=\frac{|\delta_{G_R}^+(i)|}{|\delta_G^+(i)|+{x}_i}\enspace,
	\] 
	by letting 
	$\bm{M} \doteq \diag(\impDist) \bm{A}_R \bm{1}\bm{1}^\top$, 
	so that ${M}_{ii} = {\impDisti}_i |\delta_{G_R}^+(i)|$, we have  
	\begin{align*}
	\foneT(\bm{x}) &= \sum_{i\in R} {\impDisti}_i\,\oneT_i(\PMatSW_R(\bm{x})) \\
	&=  \sum_{i\in R} {\impDisti}_i \frac{|\delta_{G_R}^+(i)|}{|\delta_G^+(i)|+{x}_i} = \sum_{i\in R} \frac{{M}_{ii}}{(|\delta_G^+(i)|+{x}_i)}\enspace, 
	\end{align*}
	which proves $(i)$.
	
	\textbf{PageRank walk.} We now prove $(ii)$.
	Recall that from~\Cref{eq:PRmat} and~\Cref{eq:oneHit} it holds that
	\[
		\oneT_i(\PMatPR_R(\bm{x})) = \bm{e}_i^\top \left(\gamma \bm{P}_R^{\SW}(\bm{x}) + (1-\gamma) \bm{1}\persR^\top\right) \bm{1} \enspace,
	\]
	by noting that
	\[
	e_i^\top \gamma \bm{P}_R^{\SW}(\bm{x}) \bm{1} = \frac{\gamma |\delta_{G_R}^+(i)|}{|\delta_G^+(i)|+{x}_i}\enspace,
	\]
	from our proof of $(i)$ and that
	\[
	(1-\gamma) \bm{e}_i^\top \bm{1}\persR^\top \bm{1} = (1-\gamma)\,\persRmass\enspace,
	\]
	since $e_i^\top\bm1=1$ and $\persR^\top\bm 1 =\sum_{i\in R}a_i=\persRmass$ is the teleport mass associated to the nodes of $R$ (i.e., the sum of the mass of the teleport vector $\bm{a} \in \Delta^{n-1}$ restricted to the nodes in $R$). 
	We thus have
	\begin{align}\label{eq:oneTPR}
		\oneT_i(\PMatPR_R(\bm{x})) = \gamma\frac{ |\delta_{G_R}^+(i)|}{|\delta_G^+(i)|+{x}_i} + (1-\gamma)\,\persRmass\enspace,
	\end{align}
	and in turn
	\begin{align*}
		\foneT(\bm{x}) &=  \sum_{i\in R} {\impDisti}_i\ \left(\frac{\gamma|\delta_{G_R}^+(i)|}{|\delta_G^+(i)|+{x}_i} + (1-\gamma)\,\persRmass\right)\\
		&= \gamma\sum_{i\in R} \frac{ {M}_{ii}}{(|\delta_G^+(i)|+{x}_i)} + (1-\gamma)\,\persRmass\enspace,
	\end{align*}
	where the last step follows since $\impDist^\top\bm1=1$, concluding the proof.
\end{proof} 

\begin{proof}[Proof of~\Cref{prop:admissSimpPR}]
	We start by proving the claim for the simple random-walk model $\PMat^{\SW}(\vx)$.
	First observe that from the proof of~\Cref{prop:specialCases} for any $i\in R$ it holds $ \oneT_i(\PMat^{\SW}(\vx))=\frac{|\delta_{G_R}^+(i)|}{|\delta_G^+(i)|+{x}_i} $ hence by simply defining $\phi_i(x_i) = \frac{|\delta_{G_R}^+(i)|}{|\delta_G^+(i)|+{x}_i} $ condition $(i)$ of an admissible model is verified.
	Extending $\phi_i$ to $x_i\in\mathbb{R}_{\ge0}$, note that $\phi_i$ is non-increasing in $x_i$ and twice differentiable, with its second derivative
	\[
	\diff[2]{\phi_i}{x_i} = \frac{2|\delta_{G_R}^+(i)|}{(|\delta_G^+(i)|+{x}_i)^3} \enspace,
	\]
		which is nonnegative for $x_i \ge 0$, satisfying condition $(ii)$ of an admissible model and proving the first part of the claim.
	
	We now prove the claim for the personalized PageRank model, from~\Cref{eq:oneTPR} it holds for any node $i\in R$ that
	\[
	\oneT_i(\PMatPR_R(\vx)) = \phi_i(x_i) =  \gamma\frac{ |\delta_{G_R}^+(i)|}{|\delta_G^+(i)|+{x}_i} + (1-\gamma)\,\persRmass\enspace.
	\]
	which is non-increasing in $x_i$ and an affine transformation of $\oneT_i(\PMat^{\SW}(\vx))$ (the constant offset $(1-\gamma)\,\persRmass$ does not affect monotonicity or convexity). This shows that personalized PageRank is an admissible model and concludes the proof.
\end{proof}

\begin{proof}[Proof of \Cref{lemma:greedy}]
	Under an admissible insertion model (\Cref{def:admissible}), for any $i\in R$ such that $\vx+\bm e_i$ is feasible, the change in the objective is
	\begin{align*}
		\foneT(\vx) - \foneT(\vx+\bm{e}_i)
		&= \sum_{j\in R} {\impDisti}_j\big(\oneT_j(\PMat(\vx))-\oneT_j(\PMat(\vx+\bm{e}_i))\big)\\
		&= {\impDisti}_i\big(\phi_i(x_i)-\phi_i(x_i+1)\big)
		= g_i(x_i)\enspace,
	\end{align*}
	where the second equality follows because admissibility implies that every term indexed by $j\neq i$ is zero.
	That is by letting $g_i(t)\doteq{\impDisti}_i\big(\phi_i(t)-\phi_i(t+1)\big)$ corresponding to the gain (i.e., decrease) in the objective by adding link $t+1\le c_i$ to $i$.\footnote{Recall by~\Cref{def:admissible} $\oneT_i(\PMat(\vx)) = \phi_i(x_i)$ for any $i\in R$.} 
	For a fixed $\vx$, it holds that $\gap_i=g_i(x_i)$ for any $i\in R$. By admissibility, $\foneT$ can be written as $\foneT(\vx)=\sum_{i\in R}{\impDisti}_i\phi_i(x_i)$, and each gain $g_i(\cdot)$ is non-negative and non-increasing by the convexity of $\phi_i$.
	
	We now use a standard exchange argument to prove optimality. 
	Let $\bm{x}^\mathrm{G}$ be the greedy solution returned by~\Cref{alg:greedy}, and suppose for contradiction that some $\bm{x}^\dagger=(x_1^\dagger,\dots,x_{n_R}^\dagger)$ has $\foneT(\bm{x}^\dagger)<\foneT(\bm{x}^\mathrm{G})$. 
	Since each $\phi_i$ is non-increasing, allocating an additional feasible edge can never increase the objective. Thus, with $\bar b\doteq\min\{b,\sum_{i\in R}c_i\}$, we may assume without loss of generality that $\sum_i x_i^\dagger=\sum_i x_i^\mathrm{G}=\bar b$.
	
	We turn $\bm{x}^\dagger$ into $\bm{x}^\mathrm{G}$ by the following procedure that allocates one link at a time.
	While $\bm{x}^\dagger\neq\bm{x}^\mathrm{G}$, 
	since both solutions allocate the same number of edges there exists at least one 
	node $i\in R$ with $x^\dagger_i<x^\mathrm{G}_i$ and a node $h\in R$ with $x^\dagger_h>x^\mathrm{G}_h\ge0$. 
	Hence $x^\dagger_h\ge1$ (and $h\neq i$). 
	We move one link insertion from $h$ to $i$, i.e., $\bm{x}^\dagger\leftarrow\bm{x}^\dagger-\bm{e}_h+\bm{e}_i$, note that this is feasible since $x^\dagger_i<x^\mathrm{G}_i\le c_i$; in fact, $\foneT$ depends only on $\bm{x}$, and not on its endpoint in $B$. This changes the objective $\foneT(x^\dagger)$ by $g_h(x^\dagger_h-1)-g_i(x^\dagger_i)$. 
	By the fact that the gains $g_j(\cdot)$ are non-increasing  for all $j\in R$ (i.e., by the convexity of $\phi_j$):
	\begin{compactenum}[($i$)]
		\item $x^\dagger_i\le x^\mathrm{G}_i-1$ which implies $g_i(x^\dagger_i)\ge g_i(x^\mathrm{G}_i-1)$;
		\item $x^\dagger_h-1\ge x^\mathrm{G}_h$ which implies $g_h(x^\dagger_h-1)\le g_h(x^\mathrm{G}_h)$;
		\item 
		now consider the iteration $k$ at which~\ourAlg added the last link to $i$ and let $t_h$ be the links of $h$ at such an iteration $k$, i.e., $t_h\le x^\mathrm{G}_h$.
		By the greedy choice for $i$ we have $g_i(x^\mathrm{G}_i-1)\ge g_h(t_h)\ge g_h(x^\mathrm{G}_h)$, where the last step follows again by convexity.
	\end{compactenum}
	By the above we have $g_i(x^\dagger_i)\ge g_i(x^\mathrm{G}_i-1) \ge g_h(x^\mathrm{G}_h) \ge g_h(x^\dagger_h-1)$, that is, our allocation does not increase $\foneT(\bm{x}^\dagger)$.
	So after processing all link insertions, we have that $\bm{x}^\dagger=\bm{x}^\mathrm{G}$ while $\foneT$ never increases, contradicting $\foneT(\bm{x}^\dagger)<\foneT(\bm{x}^\mathrm{G})$. This proves that~\ourAlg is optimal.
\end{proof}

\begin{proof}[Proof of~\Cref{lemma:complexity}]
	We now bound the cost of the individual phases of~\ourAlg.
	
	\emph{Phase~(1).} The cost of such phase is $\bigO(\Talpha)$ by definition.
	
	\emph{Phase~(2).} Each value $\oneT_i(\PMat(\bm{0}))=\bm{e}_i^\top\PMat_R\bm{1}$ corresponds to the sum of the elements in the $i$-th row of $\PMat_R$.
	Therefore, computing all values $\oneT_i(\PMat(\bm{0}))$ for each $i\in R$ can be done with a single pass over the edges of $G_R$, i.e., the time complexity is $\bigO(n_R + m)$. 
	Next, to evaluate each initial gain $\gap_i$~\ourAlg requires the computation of $\phi_i$ which is bounded by $\bigO(\Tphi)$. 
	Therefore, evaluating the initial gain for all the $n_R$ nodes has cost $\bigO(n_R \Tphi)$, while building the priority queue costs $\bigO(n_R)$.
	
	\emph{Phase~(3).} Each of the $\budg$ link insertions after performing the greedy choice requires an evaluation of $\gap_i$, i.e., $\bigO(\Tphi)$, for a single node in $i\in R$ (i.e., the node picked by the greedy rule), by admissibility. 
	Updating the priority queue requires $\bigO(\log n_R)$ time, hence Phase~(3) costs $\bigO\big(\budg(\log n_R + \Tphi)\big)$.
	
	Therefore, summing all three phases yields the time complexity bound in the claim. 
	Finally, storing the graph $G$ and the priority queue uses $\bigO(n_R + m)$ memory, while computing $\impDist$ and evaluating the maps $\phi_i$ requires no more than $\bigO(\Salpha + \Sphi)$ memory complexity.
	Summing these contributions yields the bound on the memory complexity $\bigO(n_R + m + \Salpha + \Sphi)$, proving the claim.
\end{proof}

\begin{proof}[Proof of~\Cref{lemma:appxDistr}]
	Let $\bm{h}(\bm{x})\doteq\bm{P}_R(\bm{x})\bm{1}$ be the vector of one-step probabilities of remaining in $R$, where the $i$-th entry is $\oneT_i(\bm{P}(\bm{x}))\in[0,1]$ for an admissible model. 
	Note that $h_i$ has closed form solution as from~\Cref{prop:specialCases} for the simple walk, and PageRank walks. 
	Hence $\lVert\bm{h}(\bm{x})\rVert_\infty\le1$. 
	Since $\Psi_{\impEst}(\bm{x})-\Psi_{\impDist}(\bm{x})=\langle\impEst-\impDist,\bm{h}(\bm{x})\rangle$,
	by H\"older's inequality (\Cref{fact:holder}) we have that, for every $\bm{c}\ge \bm{x}\ge0$,
	\[
	|\Psi_{\impEst}(\bm{x})-\Psi_{\impDist}(\bm{x})|\le
	\lVert\impDist-\impEst\rVert_1\,\lVert\bm{h}(\bm{x})\rVert_\infty\le 2\,d_{TV}(\impDist, \impEst)\enspace,
	\]
	Let $\varphi\ge 0$ denote the right-hand side. Since $\bm{\hat{x}}$ minimizes $\Psi_{\impEst}$, it holds $\Psi_{\impEst}(\bm{\hat{x}})\le\Psi_{\impEst}(\bm{x}^*)$, therefore
	\[
	\Psi_{\impDist}(\bm{\hat{x}})\le
	\Psi_{\impEst}(\bm{\hat{x}})+\varphi\le
	\Psi_{\impEst}(\bm{x}^*)+\varphi\le
	\Psi_{\impDist}(\bm{x}^*)+2\varphi \enspace,
	\]
	where the last step follows from $\Psi_{\impEst}(\bm{x}^*) \le \Psi_{\impDist}(\bm{x}^*) + \varphi$.
	By substituting $\varphi=2 d_{TV}(\impEst, \impDist)$ the claim follows.
	Note that when $||\impDist-\impEst||_1\le \varepsilon$, since $4\,d_{TV}(\impEst,\impDist)=2\,||\impDist-\impEst||_1$, the bound above yields $\foneT(\bm{\hat{x}})-\foneT(\bm{x}^*) \le 2\varepsilon$, concluding the proof.
\end{proof}

\begin{proof}[Proof of \Cref{lemma:sandwich}]
	We first show,
	that for each $i\in R$ it holds
	\[
	(s_{\min}(\bm{x})^{k}\bm{1})_i \le(\bm{P}_R(\bm{x})^{k}\bm{1})_i\le (s_{\max}(\bm{x})^{k}\bm{1})_i \enspace,
	\]
	for any $k\ge0$, by induction on $k$. 
	
	\textbf{Base case.} For $k=0$ we have that $(\bm{1})_i \le (\bm{1})_i \le (\bm{1})_i$ which is trivial. Furthermore note that for $k=1$ by definition
	$s_{\min}(\bm{x}) = \min_{i\in R} (\bm{P}_R(\bm{x})\bm{1})_i$, and $s_{\max}(\vx) = \max_{i\in R} (\bm{P}_R(\bm{x})\bm{1})_i$ so the hypothesis holds.
	
	\textbf{Inductive step.} Assume that our claim holds for $k\ge1$, and note that
	$\bm{P}_R(\bm{x})$ is nonnegative, therefore
	\begin{align*}
		(\bm{P}_R(\bm{x})^{k+1}\bm{1})_i&=(\bm{P}_R(\bm{x})\bm{P}_R(\bm{x})^{k}\bm{1})_i\\
		&=\sum_{j=1}^{n_R}(\bm{P}_R(\bm{x}))_{ij}(\bm{P}_R(\bm{x})^{k}\bm{1})_j\\
		&\le s_{\max}(\vx)^{k}\sum_{j=1}^{n_R}\big(\bm{P}_R(\bm{x})\big)_{ij}\\
		&=s_{\max}(\vx)^{k} \oneT_i(\bm{P}(\bm{x}))\le s_{\max}(\vx)^{k+1}\enspace,
	\end{align*}
	proving the upper bound.
	Symmetrically we obtain
	\[
	(\bm{P}_R(\bm{x})^{k+1}\bm{1})_i\ge s_{\min}(\vx)^{k} \oneT_i(\bm{P}(\bm{x})) \ge s_{\min}(\vx)^{k+1} \enspace,
	\]
	concluding the induction.
	
	Note that the vector of hitting times $\bm{T}(\PMat(\bm{x}))$ for all nodes in $R$ can be expressed as 
	\[
	\bm{T}(\PMat(\bm{x}))=(\bm{I}-\bm{P}_R(\bm{x}))^{-1}\bm{1}
	=\sum_{k\ge0}\bm{P}_R(\bm{x})^{k}\bm{1}\enspace,
	\]
	Note that each term in the sum has nonnegative entries, hence for every $i\in R$ and every finite $N\ge0$ by the induction above we have
	\[
	\big(\sum_{k=0}^{N}\bm{P}_R(\bm{x})^{k}\bm{1}\big)_i = \sum_{k=0}^{N}\big(\bm{P}_R(\bm{x})^{k}\bm{1}\big)_i \le \sum_{k=0}^{N} s_{\max}(\vx)^{k}\enspace.
	\]
	Both sides are nondecreasing in $N$, and since $0\le s_{\max}(\vx)<1$ the right-hand side converges to $\tfrac{1}{1-s_{\max}(\vx)}$ by letting $N\to\infty$, therefore it holds
	\[
	T_i(\PMat(\bm{x})) = \sum_{k\ge0}\big(\bm{P}_R(\bm{x})^{k}\bm{1}\big)_i \le \frac{1}{1-s_{\max}(\vx)} \enspace.
	\]
	Hence, again by symmetry it follows that
	\[
	\tfrac{1}{1-s_{\min}(\vx)}\le T_i(\PMat(\bm{x}))\le\tfrac{1}{1-s_{\max}(\vx)}\enspace,
	\]
	for every $i\in R$. 
	
	Now note that for any distribution 
	$\impDist\in\Delta^{n_R-1}$ we have that
	\begin{align*}
		f_{\impDist}(\bm{x}) &= \impDist^{\top}\bm{T}(\PMat(\bm{x})) = \sum_{i\in R} {\impDisti}_i T_i(\PMat(\bm{x})) \\
		&\le \frac{1}{1-s_{\max}(\vx)} \sum_{i\in R} {\impDisti}_i = \frac{1}{1-s_{\max}(\vx)}\enspace,
	\end{align*}
	and analogously $f_{\impDist}(\bm{x}) \ge \frac{1}{1-s_{\min}(\vx)}$. Together this proves the claim
	\[
	(1-s_{\min}(\vx))^{-1}\le f_{\impDist}(\bm{x})\le (1-s_{\max}(\vx))^{-1}\enspace,
	\]
	i.e.,~\Cref{eq:boundFalpha} without its middle terms.

	We now prove inequalities (b) and (c) of~\Cref{eq:boundFalpha}.
	Since $\impDist\ge\bm0$ and $\bm{P}_R(\vx)\ge\bm0$, the row vector $\impDist^\top\bm{P}_R(\vx)$ has nonnegative coordinates.
	By the induction above, for every $k\ge1$ it holds
	\[
	s_{\min}(\vx)^{k-1}\bm1\le\bm{P}_R(\vx)^{k-1}\bm1\le s_{\max}(\vx)^{k-1}\bm1\enspace.
	\]
	Multiplying on the left by the term thus $\impDist^\top\bm{P}_R(\vx)$ preserves both inequalities, and $\impDist^\top\bm{P}_R(\vx)\bm1=\foneT(\vx)$.
	Hence, for every $k\ge1$,
	\[
	s_{\min}(\vx)^{k-1}\foneT(\vx) \le\impDist^\top\bm{P}_R(\vx)^{k}\bm1\le s_{\max}(\vx)^{k-1}\foneT(\vx) \enspace.
	\]
	Hence
	\[
	1+\frac{\foneT(\vx)}{1-s_{\min}(\vx)}\le
	f_{\impDist}(\vx)=1+\sum_{k\ge1}\impDist^\top\bm{P}_R(\vx)^{k}\bm1
	\le 1+\frac{\foneT(\vx)}{1-s_{\max}(\vx)}\enspace,
	\]
	by summing over $k\ge1$, and adding the term for $k=0$, which equals $\impDist^\top\bm1=1$,
	which proves (b) and (c).
	It remains to prove (a) and (d).
	Note that $\foneT(\vx)=\sum_{i\in R}{\impDisti}_i\oneT_i(\PMat(\vx))$, thus $s_{\min}(\vx)\le\foneT(\vx)\le s_{\max}(\vx)$ since $\oneT_i(\PMat(\vx)) \in [s_{\min}(\vx),s_{\max}(\vx)]$ and $\sum_i{\impDisti}_i$=1 .
	Rearranging, we have
	\[
	\frac{1}{1-s_{\min}(\vx)}\le 1+\frac{\foneT(\vx)}{1-s_{\min}(\vx)}
	\,\,\text{and}\,\,
	1+\frac{\foneT(\vx)}{1-s_{\max}(\vx)}\le\frac{1}{1-s_{\max}(\vx)}\enspace,
	\]
	respectively, which proves (a) and (d), and concludes the first part of the claim.

	Now we prove~\Cref{eq:boundOuralpha}. First observe that by definition of $s_{\min}(\vx)$ and $s_{\max}(\vx)$ we have for any distribution $\impDist\in \Delta^{n_R-1}$
	\[
	s_{\min}(\vx)\le\foneT(\bm{x})=\impDist^{\top}\bm{P}_R(\bm{x})\bm{1}\le s_{\max}(\vx)\enspace.
	\]
	Hence for $\Phi_{\impDist}(\bm{x})=1-\foneT(\bm{x})$ it holds 
	\[
	1-s_{\max}(\vx)\le \Phi_{\impDist}(\bm{x}) \le 1-s_{\min}(\vx)\enspace,
	\]
	and since the inverse function is strictly decreasing on $(0,+\infty)$ we have
	\[
	\frac{1}{1-s_{\min}(\vx)}\le \invEscpeObj \le \frac{1}{1-s_{\max}(\vx)} \enspace,
	\]
	proving~\Cref{eq:boundOuralpha}, which concludes the proof.
\end{proof}

\begin{proof}[Proof of \Cref{prop:kappa}]
	Let $L(\bm{x})\doteq \tfrac{1}{1-s_{\min}(\bm{x})}$ and $U(\bm{x})\doteq\tfrac{1}{1-s_{\max}(\bm{x})}$.
	Note that for the ratio $U(\vx)/L(\vx)$ it holds
	\[
	\frac{U(\vx)}{L(\vx)}=\frac{1-s_{\min}(\vx)}{1-s_{\max}(\vx)}=\escCond(\vx)\enspace.
	\]
	Furthermore, by \Cref{lemma:sandwich}, for any
	$\impDist$ and any fixed $\vx$, both $\fImp(\vx)$ and $\invEscpeObj$ lie in the interval $[L(\vx),U(\vx)]$. 
	Hence
	\[
	\fImp(\vx)\le U(\vx) = L(\vx) \escCond(\vx)  \le \invEscpeObj  \escCond(\vx)\enspace,
	\]
	and, symmetrically,
	\[
	\fImp(\vx)\ge L(\vx) = \frac{U(\vx)}{\escCond(\vx)}  \ge \frac{\invEscpeObj}{\escCond(\vx)}\enspace,
	\]
	yielding~\Cref{eq:unKappaRatio} and the claim.
\end{proof}

\begin{proof}[Proof of \Cref{thm:approx}]
	First observe that we are in the direct escape regime for both $\vx^*$ and $\vx^{\mathrm{opt}}$, that is $s_{\max}(\vx^*)<1$ and $s_{\max}(\vx^{\mathrm{opt}})<1$.
	By~\Cref{lemma:greedy}, \ourAlg returns $\bm{x}^*\in\argmin_{\bm{x}}\foneT(\bm{x})$ which is also a minimizer of $\Phi_{\impDist}(\bm{x})^{-1}$. 
	In particular then
	\[
	\Phi_{\impDist}(\bm{x}^*)^{-1}\le\Phi_{\impDist}(\bm{x}^{\mathrm{opt}})^{-1}\enspace.
	\]
	Hence we have that
	\begin{align*}
		f_{\impDist}(\bm{x}^*) &\le \escCond(\bm{x}^*)\Phi_{\impDist}(\bm{x}^*)^{-1}
		\le \escCond(\bm{x}^*)\Phi_{\impDist}(\bm{x}^{\mathrm{opt}})^{-1}\\
		&\le \escCond(\bm{x}^*)\escCond(\bm{x}^{\mathrm{opt}})f_{\impDist}(\bm{x}^{\mathrm{opt}}) \enspace.
	\end{align*}
	where in the first and last inequalities we used~\Cref{prop:kappa}, and in the second inequality we used the optimality of $\vx^*$.
	Note that by definition of $\escCond$ it holds $\escCond(\bm{x}^*) \le \escCond$ and $\escCond(\bm{x}^{\mathrm{opt}}) \le \escCond$ since both solutions belong to the set of link-insertion vectors with $\bar b$ insertions (for $\vx^*$ this holds by construction of~\ourAlg) under the direct escape regime, which concludes the proof.
\end{proof}

\begin{proof}[Proof of~\Cref{cor:oneSided}]
	Let $\vx^*$ be the solution in output to \ourAlg. For ease of notation let us define $s\doteq s_{\max}(\vx^*)$ and $\Psi\doteq\foneT(\vx^*)$.
	Since we are in the direct escape regime, i.e., $s<1$, by the inner upper bound of~\Cref{eq:boundFalpha} it follows
	\[
	\fImp(\vx^*)\le 1+\frac{\Psi}{1-s}\enspace.
	\]
	We now obtain a lower-bound $\fImp(\vx^{\mathrm{opt}})$.
	Since $\vx^{\mathrm{opt}}$ minimizes $\fImp$, it clearly holds $\fImp(\vx^{\mathrm{opt}})\le\fImp(\vx^*)<\infty$, thus the matrix $\bm{I}-\bm{P}_R(\vx^{\mathrm{opt}})$ is invertible.
	Given that the matrix $\bm{P}_R(\vx^{\mathrm{opt}})$ is nonnegative with row sums at most $1$ (i.e., it is substochastic), its spectral radius is at most $1$, and by the Perron--Frobenius theorem, the spectral radius is strictly smaller than $1$. That is the series
	$\fImp(\vx^{\mathrm{opt}})=\sum_{k\ge0}\impDist^\top\bm{P}_R(\vx^{\mathrm{opt}})^{k}\bm1$ converges.
	All the terms contributing to $\fImp(\vx^{\mathrm{opt}})$ are non negative hence, 
	\[
	\fImp(\vx^{\mathrm{opt}})\ge \impDist^\top\bm1+\impDist^\top\bm{P}_R(\vx^{\mathrm{opt}})\bm1=1+\foneT(\vx^{\mathrm{opt}})\enspace,
	\]
	by retaining the term for $k=0$ and $k=1$.
	Now recall that from \Cref{lemma:greedy}, $\vx^*$ minimizes $\foneT$ over all link-insertion vectors, and $\vx^{\mathrm{opt}}$ is one of such vectors, thus $\foneT(\vx^{\mathrm{opt}})\ge\Psi$.
	Therefore $\fImp(\vx^{\mathrm{opt}})\ge1+\Psi$.  Combining the two bounds,
	\[
	\fImp(\vx^*)\le\frac{1+\Psi/(1-s)}{1+\Psi}\,\fImp(\vx^{\mathrm{opt}})=\instFac_{\impDist}(\vx^*)\,\fImp(\vx^{\mathrm{opt}})\enspace,
	\]
	which proves the first inequality of the claim.
	We now prove the second inequality of the claim.
	Note that
	\[
	\frac{1+\Psi/(1-s)}{1+\Psi}=\frac{1-s+\Psi}{(1-s)(1+\Psi)}
	\quad\text{and}\quad
	\frac{1}{1-s^2}=\frac{1}{(1-s)(1+s)}\enspace.
	\]
	Since $1-s>0$ by assumption and $1+\Psi>0$, it holds
	\begin{align*}
	\frac{1-s+\Psi}{(1-s)(1+\Psi)}\le\frac{1}{(1-s)(1+s)}
	&\iff (1-s+\Psi)(1+s)\le 1+\Psi\\
	&\iff s\Psi\le s^2\enspace.
	\end{align*}
	Where the last inequality holds since $s\ge0$ and $\Psi\le s$, as shown in the proof of~\Cref{lemma:sandwich}.
	This concludes the proof.
\end{proof}

\begin{proof}[Proof of~\Cref{lemma:distanceUniform}]
	Let $\bm{T}(\bm{P}(\bm{x}))\doteq(\bm{I}-\bm{P}_R(\bm{x}))^{-1}\bm{1}$ be the vector of hitting times for all nodes in $R$.
	That is, $T_r(\bm{P}(\bm{x}))$ corresponds to the expected hitting time to $B$ from $r\in R$.
	We have that
	\[
	f_{\impDist}(\bm{x})=\impDist^\top\bm{T}(\bm{P}(\bm{x})) =  \langle\impDist,\bm{T}(\bm{P}(\bm{x}))\rangle\enspace,
	\]
	and similarly
	\[
	f_{\impEst}(\bm{x})=\langle\impEst,\bm{T}(\bm{P}(\bm{x}))\rangle\enspace.
	\]
	Since
	$f_{\impDist}(\bm{x})-f_{\impEst}(\bm{x})=\langle\impDist-\impEst,\bm{T}(\bm{P}(\bm{x}))\rangle$, by applying H\"older's
	inequality (\Cref{fact:holder}) we have that
	\begin{align*}
		|f_{\impDist}(\bm{x})-f_{\impEst}(\bm{x})| &\le
		\lVert\impDist-\impEst\rVert_1 \lVert \bm{T}(\bm{P}(\bm{x}))\rVert_\infty
		\\
		&=2d_{TV}(\impDist,\impEst)\,\max_{r\in R}T_r(\PMat(\bm{x}))\enspace,
	\end{align*}
	using $\lVert\impDist-\impEst\rVert_1=2d_{TV}(\impDist,\impEst)$ for the two distributions. 
	By \Cref{lemma:sandwich} since $s_{\max}(\bm{x})<1$ we have that $T_r(\PMat(\bm{x}))\le(1-s_{\max}(\bm{x}))^{-1}$ for every
	$r\in R$.
	Hence $\max_{r\in R}T_r(\PMat(\bm{x}))\le(1-s_{\max}(\bm{x}))^{-1}$,
	which concludes the proof.
\end{proof}

\begin{proof}[Proof of \Cref{lemma:sandwichEll}]
	Let $\bm{Q}\doteq\bm{P}_R(\bm{x})^{\hor}$, and observe that $\bm{Q}$ is nonnegative since $\bm{P}_R(\bm{x})\ge \bm0$.
	Then by definition we have
	\begin{align*}
		(\bm{Q}\bm{1})_i&= (\bm{P}_R(\bm{x})^{\hor} 1)_i = 
		1-\beta_i^{(\hor)}(\bm{x})\enspace,
	\end{align*}
	and note that it holds that $1-\beta_i^{(\hor)}(\bm{x})\in[s^{(\hor)}_{\min}(\vx),s^{(\hor)}_{\max}(\vx)]$ for each $i\in R$.
	Recall that for $\hor \ge \hor_R$ we have $s^{(\hor)}_{\max}(\vx)<1$. 
	Hence we can express the vector of hitting times of the nodes from $R$ to $B$ as
	\begin{align}
		\bm{T}(\bm{P}(\bm{x}))
		&=(\bm{I}-\bm{P}_R(\bm{x}))^{-1}\bm{1}\nonumber\\
		&=(\sum_{k\ge0}\bm{P}_R(\bm{x})^{k})\bm{1}\nonumber\\
		&=(\sum_{j=0}^{\hor-1}\sum_{h\ge0}\bm{P}_R(\bm{x})^{j}(\bm{P}_R(\bm{x})^{\hor})^h)\bm{1}\label{eqinner:splitcountPQ}\\
		&=(\sum_{j=0}^{\hor-1}\bm{P}_R(\bm{x})^{j})\big(\sum_{h\ge0}\bm{Q}^{h})\bm{1}\nonumber\\
		&=\walkMat(\bm{x})\,\bm{g}\nonumber\enspace,
	\end{align}
	where in the first equality we use the definition of hitting time, in the second equality we use the definition of Neumann series, in the third equality we use the fact that any integer $k$ can be written as $k=\hor h + j$ for integers $h\ge0 $ and $j\in [0, \hor-1]$, the fourth equality follows from the definition of $\bm{Q}$ and the associativity of matrix multiplication, and the last equality follows by defining $\walkMat(\bm{x}) \doteq \sum_{k=0}^{\hor-1}\bm{P}_R(\bm{x})^{k}$ and $\bm{g}\doteq(\bm{I}-\bm{Q})^{-1}\bm{1}$.
	Since $s^{(\hor)}_{\max}(\vx)<1$ the matrix $\bm{I}-\bm{Q}$ is invertible yielding $(\bm{I}-\bm{Q})\bm{g}=\bm{1}$, that is $\bm{g}=\bm{1}+\bm{Q}\bm{g}$.
	Hence for each coordinate $i\in[n_R]$ it holds 
	\[
	g_i=1+\sum_{j=1}^{n_R}\bm{Q}_{ij}\,g_j\enspace,
	\]
	where $\bm{Q}_{ij}\ge0$ and $\sum_{j=1}^{n_R}\bm{Q}_{ij}=(\bm{Q}\bm{1})_i\in[s^{(\hor)}_{\min}(\vx),s^{(\hor)}_{\max}(\vx)]$.
	Therefore by letting $g_{\max} \doteq \max_{i\in [n_R]} g_i $ we have
	$
	g_i \le 1 + g_{\max} \sum_{j=1}^{n_R}\bm{Q}_{ij}
	$
	and therefore by taking the maximum over $i\in[n_R]$ for both sides
	$g_{\max}\le 1+s^{(\hor)}_{\max}(\vx)g_{\max}$ that is $g_{\max} \le \frac{1}{1-s^{(\hor)}_{\max}(\vx)}$.
	Similarly by defining $g_{\min} \doteq \min_{i\in [n_R]} g_i$
	we have $g_i \ge 1 + g_{\min} \sum_{j=1}^{n_R}\bm{Q}_{ij}$
	and by taking the minimum on both sides $g_{\min}\ge 1+s^{(\hor)}_{\min}(\vx)g_{\min}$, and therefore $g_{\min} \ge \frac{1}{1-s^{(\hor)}_{\min}(\vx)}$. Hence for every $i\in[n_R]$,
	$g_i\in\big[\tfrac{1}{1-s^{(\hor)}_{\min}(\vx)},\tfrac{1}{1-s^{(\hor)}_{\max}(\vx)}\big]$. 
	
	Furthermore, we have that  $(\walkMat(\bm{x})\bm{1})_i=\sum_{k=0}^{\hor-1}(\bm{P}_R(\bm{x})^{k}\bm{1})_i$ which implies that $(\walkMat(\bm{x})\bm{1})_i\in[1,\hor]$. 
	That is, when $k=0$ it holds $(\walkMat(\bm{x})\bm{1})_i = 1$; and since $\bm{P}_R(\bm{x})$ is substochastic each term $(\bm{P}_R(\bm{x})^{k}\bm{1})_i $ for $k\in[1,\hor-1]$ ranges in $[0,1]$. 
	Therefore
	$T_i(\bm{P}(\bm{x}))=\sum_j\walkMat(\bm{x})_{ij}\,g_j$ lies in $\big[g_{\min},\ \hor g_{\max}\big]
	$.
	That is, $T_i(\bm{P}(\bm{x}))$ is bounded in the interval $[\tfrac{1}{1-s^{(\hor)}_{\min}(\vx)},$ $\tfrac{\hor}{1-s^{(\hor)}_{\max}(\vx)}]$.
	Hence
	\[
	\fImp = \sum_{i\in R} {\impDisti}_i T_i(\bm{P}(\bm{x})) \le \frac{\hor}{1-s^{(\hor)}_{\max}(\vx)} \sum_{i}{\impDisti}_i = \frac{\hor}{1-s^{(\hor)}_{\max}(\vx)}\enspace,
	\]
	and similarly
	$\fImp\ge \tfrac{1}{1-s^{(\hor)}_{\min}(\vx)}$, which proves the claim without its middle terms.

	We now prove inequalities (b) and (c) of the claim.
	For any $r\ge0$ let $a_r\doteq\impDist^\top\bm{P}_R(\vx)^{r}\bm1$, thus $a_0=\impDist^\top\bm1=1$ and $\fImp(\vx)=\sum_{k\ge0}a_k$.
	Hence
	\[
	\fImp(\vx)=1+\sum_{r=1}^{\hor}\sum_{h\ge0}\impDist^\top\bm{P}_R(\vx)^{r}\,\bm{Q}^{h}\bm1\enspace,
	\]
	following the same steps as in~\Cref{eqinner:splitcountPQ}, and writing each $k\ge 1$ as $k=r+\hor h, r\in[1,\hor], h\ge 0$.
	We first show by induction on $h\ge0$ that it holds
	\[
	s^{(\hor)}_{\min}(\vx)^{h}\bm1\le\bm{Q}^{h}\bm1\le s^{(\hor)}_{\max}(\vx)^{h}\bm1\enspace.
	\]
	\textbf{Base case.} The case $h=0$ is trivial, with the convention $0^0=1$.\\
	\textbf{Inductive step.} Let $h\ge1$ and assume the claim for $h-1$.
	Since $\bm{Q}\ge\bm0$, by the induction hypothesis $\bm{Q}^{h}\bm1=\bm{Q}(\bm{Q}^{h-1}\bm1)\le s^{(\hor)}_{\max}(\vx)^{h-1}\bm{Q}\bm1\le s^{(\hor)}_{\max}(\vx)^{h}\bm1$, where the last inequality holds since $\bm{Q}\bm1\le s^{(\hor)}_{\max}(\vx)\bm1$ by definition of $s^{(\hor)}_{\max}(\vx)$, and the lower bound follows analogously, concluding the induction.
	Thus
	\[
	s^{(\hor)}_{\min}(\vx)^{h}a_r\le\impDist^\top\bm{P}_R(\vx)^{r}\,\bm{Q}^{h}\bm1\le s^{(\hor)}_{\max}(\vx)^{h}a_r\enspace,
	\]
	where the inequalities are preserved since we multiplied on the left by $\impDist^\top\bm{P}_R(\vx)^{r}$, i.e., a row vector with nonnegative coordinates, since $\impDist\ge\bm0$ and $\bm{P}_R(\vx)\ge\bm0$.
	Summing over $h\ge0$ and $r\in[1,\hor]$, 
	\[
	1+\frac{\sum_{r=1}^{\hor}a_r}{1-s^{(\hor)}_{\min}(\vx)}\le\fImp(\vx)\le1+\frac{\sum_{r=1}^{\hor}a_r}{1-s^{(\hor)}_{\max}(\vx)}\enspace,
	\]
	where we used the fact $s^{(\hor)}_{\min}(\vx)\le s^{(\hor)}_{\max}(\vx)<1$ and the geometric series. That is, we proved (b) and (c).

	We now prove (a) and (d).
	First note that $a_{\hor}=\impDist^\top\bm{Q}\bm1\in[s^{(\hor)}_{\min}(\vx),\allowbreak s^{(\hor)}_{\max}(\vx)]$, since $(\bm{Q}\bm1)_i\in[s^{(\hor)}_{\min}(\vx),s^{(\hor)}_{\max}(\vx)]$ for every $i\in R$ and $\sum_{i\in R}{\impDisti}_i=1$.
	Moreover, $a_r\in[0,1]$ for every $r\ge1$, since $\bm{P}_R(\vx)$ is substochastic.
	For $r\ge2$ we also have $a_r=\impDist^\top\bm{P}_R(\vx)\big(\bm{P}_R(\vx)^{r-1}\bm1\big)\le\impDist^\top\bm{P}_R(\vx)\bm1=\foneT(\vx)$, since $\bm{P}_R(\vx)^{r-1}\bm1\le\bm1$ and $\impDist^\top\bm{P}_R(\vx)\ge\bm0$.
	Thus, $\sum_{r=1}^{\hor}a_r\ge a_{\hor}\ge s^{(\hor)}_{\min}(\vx)\ge 0$, that is
	\[
	\frac{1}{1-s^{(\hor)}_{\min}(\vx)}
	=
	1+\frac{s^{(\hor)}_{\min}(\vx)}{1-s^{(\hor)}_{\min}(\vx)}
	\le 1+\frac{\sum_{r=1}^{\hor}a_r}{1-s^{(\hor)}_{\min}(\vx)}\enspace.
	\]
	Furthermore, $\sum_{r=1}^{\hor}a_r\le(\hor-1)+a_{\hor}\le\hor-1+s^{(\hor)}_{\max}(\vx)$, which rearranges to
	\[
	1+\frac{\sum_{r=1}^{\hor}a_r}{1-s^{(\hor)}_{\max}(\vx)}
	\le\frac{\hor}{1-s^{(\hor)}_{\max}(\vx)}\enspace.
	\]
	This concludes the proof.
\end{proof}

\begin{proof}[Proof of~\Cref{cor:oneSidedEll}]
	Let $\vx^*$ be the solution in output to \ourAlg, and let $\Psi\doteq\foneT(\vx^*)$.
	We also let
	\[
	N\doteq1+\frac{\sum_{r=1}^{\hor}\impDist^\top\bm{P}_R(\vx^*)^{r}\bm1}{1-s^{(\hor)}_{\max}(\vx^*)}\enspace,
	\]
	and therefore $\instFac^{(\hor)}_{\impDist}(\vx^*)=N/(1+\Psi)$.

	Since $\hor\ge\hor_R$, it holds $s^{(\hor)}_{\max}(\vx^*)<1$.
	By the inner upper bound of~\Cref{lemma:sandwichEll} for $\vx=\vx^*$,
	\[
	\fImp(\vx^*)\le N\enspace.
	\]

	Since $\hor\ge\hor_R$, also $s^{(\hor)}_{\max}(\vx^{\mathrm{opt}})<1$, hence $\fImp(\vx^{\mathrm{opt}})<\infty$ and, as in the proof of~\Cref{lemma:sandwichEll},
	\[
	\fImp(\vx^{\mathrm{opt}})\ge\impDist^\top\bm1+\impDist^\top\bm{P}_R(\vx^{\mathrm{opt}})\bm1=1+\foneT(\vx^{\mathrm{opt}}) \ge1+\Psi\enspace,
	\]
	by the optimality of $\vx^*$for $\foneT$.

	Thus
	\[
	\fImp(\vx^*)\le N\le N\cdot\frac{\fImp(\vx^{\mathrm{opt}})}{1+\Psi}=\instFac^{(\hor)}_{\impDist}(\vx^*)\,\fImp(\vx^{\mathrm{opt}})\enspace,
	\]
	proving the first inequality of the claim.
	By~\Cref{lemma:sandwichEll} it holds $N\le\hor/(1-s^{(\hor)}_{\max}(\vx^*))$.
	Moreover $1+\Psi\ge1$, since $\Psi\ge0$.
	Hence
	\[
	\instFac^{(\hor)}_{\impDist}(\vx^*)=\frac{N}{1+\Psi}\le N\le\frac{\hor}{1-s^{(\hor)}_{\max}(\vx^*)}\enspace,
	\]
	which concludes the proof.
\end{proof}

\begin{proof}[Proof of~\Cref{prop:gapObjective}]
	By the definition of $\gapEsc$, for any link-insertion vector $\vx$ we have
	\[
	s^{(\hor)}_{\max}(\bm{x})\le(1-\gapEsc)^{\hor}\enspace,
	\] 
	and therefore by~\Cref{lemma:sandwichEll} we have
	\[
	f_{\impDist}(\bm{x})\le \frac{\hor}{(1-s^{(\hor)}_{\max}(\bm{x}))}\le
	\frac{\hor}{(1-(1-\gapEsc)^{\hor})}\enspace,
	\]
	yielding the claim.
\end{proof}

\begin{proof}[Proof of \Cref{prop:generalApprox}]
	For ease of notation let $\phi^*\doteq \escProb_{\impDist}(\bm{x}^*)$ be the optimum (i.e., maximum) of $\escProb_{\impDist}(\cdot)$ evaluated at an optimal solution in output to~\ourAlg. 
	Similarly, let $\phi^{\mathrm{opt}}\doteq \escProb_{\impDist}(\bm{x}^{\mathrm{opt}})$ be $\escProb_{\impDist}(\cdot)$  evaluated at an optimal solution $\bm{x}^{\mathrm{opt}}$ for $\fImp$.
	We have
	\[
	f_{\impDist}(\bm{x}^*)\le \frac{\hor}{(1-s^{(\hor)}_{\max}(\bm{x}^*))}\le \frac{\hor\escComp}{\phi^*} \enspace,
	\]
	where the first inequality follows by~\Cref{lemma:sandwichEll} and the second inequality follows by the fact that any link-insertion vector $\vx$ with $\|\vx\|_1=\bar b$, such as $\vx^*$, satisfies the $\escComp$-escape condition.
	
	By~\Cref{lemma:greedy} it holds that $\bm{x}^*$ is maximizer of $\escProb_{\impDist}$, hence
	$\phi^*\ge\phi^{\mathrm{opt}}$ and $\tfrac{1}{\phi^*}\le \tfrac{1}{\phi^{\mathrm{opt}}}$. 
	Therefore
	\[
	f_{\impDist}(\bm{x}^{\mathrm{opt}})\ge \frac{1}{1-s^{(\hor)}_{\min}(\bm{x}^{\mathrm{opt}})}\ge \frac{1}{\escComp\,\phi^{\mathrm{opt}}}\enspace,
	\]
	where the first inequality follows by~\Cref{lemma:sandwichEll} and the second inequality follows by the $\escComp$-escape condition for $\bm{x}^{\mathrm{opt}}$.
	That is, we have $\tfrac{1}{\phi^{\mathrm{opt}}}\le\escComp f_{\impDist}(\bm{x}^{\mathrm{opt}})$. 
	Combining the above inequalities,
	\begin{align*}
		f_{\impDist}(\bm{x}^*)
		\le \frac{\hor\,\escComp}{\phi^*}
		\le \frac{\hor\,\escComp}{\phi^{\mathrm{opt}}}
		\le\hor\escComp^{2}f_{\impDist}(\bm{x}^{\mathrm{opt}})\enspace,
	\end{align*}
	yielding the claim.
\end{proof}

\section{\ourAlg -- pseudocode}\label{appsec:pseudocode}
\begin{algorithm2e}[t]
	\KwIn{Graph $G$, admissible walk model $\PMat$ and upper-bound vector $\bm{c}$ (obtained from $G$), budget $\budg$, distribution $\impDist$.}
	\KwOut{$\bm{x}=\bm{x}^*$ optimal solution to \probMinHit.}
		$\bm{x} \gets \bm{0}\in \mathbb{Z}_{\ge0}^{n_R}$; list $L \gets \emptyset$\;
	\For{$i \gets 1$ \KwTo $n_R$\label{algline:forMain}}{
		$\oneT_i(\bm{P}(\bm{x})) \gets \bm{e}_i^\top \bm{P}_R \bm{1}$\label{algline:getDiags}\;
		\If{${x}_i < {c}_i$}
		{
			$\gap_i \gets {\impDisti}_i\big(\oneT_i(\bm{P}(\bm{x})) - \oneT_i(\bm{P}(\bm{x}+\bm{e}_i))\big)$\tcp*{\small Gain}
			
				$L$.\texttt{append}($(\gap_i, i)$) \;
			}
		}
		$PQ \gets \texttt{build-max-heap}(L)$\;
	\For{$t \gets 1$ \KwTo $b$\label{algline:forAllocate}}
	{
		\lIf{$PQ = \emptyset$}{\textbf{break}}
		$(\gap_i, i)$ $\gets PQ$.\texttt{pop}() \tcp*{Highest gain $\gap_i$}\label{algline:largestGain}
		
		${x}_i \gets {x}_i + 1$\;
		
		\If{${x}_i < {c}_i$}
		{
			$\gap_i \gets {\impDisti}_i\big(\oneT_i(\bm{P}(\bm{x})) - \oneT_i(\bm{P}(\bm{x}+\bm{e}_i))\big)$\tcp*{\small Recompute}\label{algline:recomputeGain}
			
			$PQ$.\texttt{insert}($(\gap_i, i)$)\label{algline:insertUpdatedGain}\;
		}
	}
	\KwRet{$\bm{x}$;}
	\caption{\ourAlg}\label{alg:greedy}
\end{algorithm2e}
The pseudocode of our method~\ourAlg (oPtimAl algoRIThm for one-step escape, greedilY), is presented in~\Cref{alg:greedy}.

\subsection{Remarks}\label{appsec:remarks}

\begin{remark}\label[remark]{rem:supportH}
	In our setting the walk model $\PMat$ induces a \emph{support graph} $H=(V,E')$ with edge set $E'=\{(i,j):\PMat_{ij}>0\}$, i.e., the (directed) edges that a walk can traverse with positive probability. 
	The walk traverses $H$, whereas our goal is to add edges to $G=(R\cup B, E)$. 
	The two graphs are connected by $\PMat$.
	That is, the transitions encoded by $\PMat$ depend on the topology of $G$, hence adding an edge to $G$ modifies $\PMat$ and, possibly, $H$. 
	For a simple random walk on an undirected graph we have $H=G$, whereas for other models (e.g., PageRank) $H$ and $G$ may differ. We illustrate this with the following example.
	\begin{example}
		Consider $G=(R\cup B, E)$ with $R=\{v_1,v_2\}$, $B=\{v_3\}$, and $E=\{(v_1,v_2),(v_2,v_3)\}$. 
		Under a simple random walk the transition matrix is
		\[
		\PMat=\,\, \bordermatrix{
			& v_1 & v_2 & v_3 \cr
			v_1   & 0   & 1   & 0   \cr
			v_2   & \tfrac{1}{2} & 0 & \tfrac{1}{2} \cr
			v_3   & 0   & 1   & 0   \cr}\enspace,
		\]
		therefore $E'=E$ and $H=G$. 
		Furthermore, adding a new edge $(v_1, v_3)$ alters $\PMat$ and consequently $H$.
		In contrast, under a PageRank walk with damping factor
		$\gamma\in(0,1)$ and a full-support personalization vector, every entry of $\PMat$ is strictly positive, hence
		$H$ is the complete graph on $V$ and $H\neq G$.
		Note that in this case, adding $(v_1, v_3)$ does not alter $H$, but it increases the probability of the transition from $v_1$ to $v_3$.
	\end{example}
\end{remark}

\begin{remark}\label[remark]{rem:MH}
	In a Markov Chain of a MH approach, a transition from a node $i$ to $j\neq i$ follows a proposal distribution $q_{ij}$ and is accepted with the ratio $\min\{1,(\pi_j q_{ji})/(\pi_i q_{ij})\}$, where $\bm{\pi}$ is a target stationary distribution, i.e., $\PMat_{ij} = q_{ij}\min\{1,\tfrac{\pi_j q_{ji}}{\pi_i q_{ij}}\}$.
	This transition depends on the \emph{target} node $j$ through its stationary mass $\pi_j$ and, when the proposal encodes the graph's structure (e.g., $q_{ji}\propto 1/|\neigh{j}|$), through the degree $|\neigh{j}|$ of $j$.
	That is, MH walks fall outside of our interest, as formalized in~Observation~\ref{obs:blue-does-not-matter}.
	Consequently in a MH walk each $\oneT_i(\PMat(\vx))$ \begin{inparaenum}[$(i)$]
		\item depends on \emph{which} node in $B$ a new link insertion is added to, so Observation~\ref{obs:blue-does-not-matter} no longer applies; and
		\item depends non-trivially on multiple coordinates of $\vx$: we cannot express $\oneT_i(\PMat(\vx))$ as $\phi_i({x}_i)$, violating Property~$(i)$ of \Cref{def:admissible}.
	\end{inparaenum}
\end{remark}

\begin{remark}\label[remark]{rem:largerB}
Recall that $\fImp(\vx)=\impDist^{\top}(\bm{I}-\bm{P}_R(\vx))^{-1}\bm{1}$ is the $\impDist$-weighted average hitting time.
\Cref{cor:oneSided} bounds the optimal value of $\fImp$ at a \emph{target} budget $\budg$ by a solution of~\ourAlg.
We now show how to obtain a bound on $\fImp$
by running~\ourAlg up to a possibly \emph{larger} budget $\budg'\ge\budg$.
Let $\vx^*$ be the solution computed by~\ourAlg with $\budg'$ under the direct-escape regime, i.e., $s_{\max}(\vx^*)<1$.
We now show how to use $\vx^*$ to approximate $\fImp$, by removing $\budg'-\budg$ insertions.
Our result builds on the following observations:
\begin{inparaenum}[($i$)]
	\item $s_{\min}(\vx)$ and $s_{\max}(\vx)$ depend on $\vx$ only and are independent of $\impDist$; hence a single solution in the direct-escape regime approximates every $\fImp$ at once;
	\item by~\Cref{def:admissible}, $\oneT_i(\PMat(\vx))=\phi_i(x_i)$ depends only on the number $x_i$ of links inserted at $i$, where $\phi_i$ is non-increasing.
	That is, each $\escNode_i(\vx)=1-\phi_i(x_i)$ depends only on $x_i$, 
	and removing a link from $\vx$ inserted at $i$ (decreasing $x_i$) can only decrease $\escNode_i$ while leaving $\escNode_{i'}$, $i'\neq i$, unaltered. Consequently, a removal $(i,j)$ affects $s_{\max}$ only through node $i$.
\end{inparaenum}
We are now ready to state our result.

\begin{proposition}\label[proposition]{prop:rollback}
	Let $\vx$ be any link-insertion vector with $\lVert\vx\rVert_1=\budg'$ and $s_{\max}(\vx)<1$, and for a budget $\ell$ let $\vx^{\mathrm{opt},\ell}_{\impDist}\in\argmin_{\lVert\vy\rVert_1\le \ell} \fImp(\vy)$ be an optimal solution under at most $\ell$ link insertions.
	Then, for \emph{every} $\impDist\in\Delta^{n_R-1}$ simultaneously,
	\begin{equation}\label{it:free}
		\fImp(\vx)\le\frac{1}{1-s_{\max}(\vx)}\,\fImp\big(\vx^{\mathrm{opt},\budg'}_{\impDist}\big)\enspace.
	\end{equation}
	Moreover, for a target budget $\budg\le\budg'$, let $\tilde\vx$ be obtained from $\vx$ by removing the $\budg'-\budg$ link insertions that minimize $s_{\max}(\tilde\vx)$. Whenever $s_{\max}(\tilde\vx)<1$, it holds for \emph{every} $\impDist\in\Delta^{n_R-1}$ that
	\begin{equation}\label{it:roll}
		\fImp(\tilde\vx)\le\frac{1}{1-s_{\max}(\tilde\vx)}\,\fImp\big(\vx^{\mathrm{opt},\budg}_{\impDist}\big)\enspace,
	\end{equation}
	that is, the bound of~\Cref{it:free} at the target budget $\budg$.
\end{proposition}
\begin{proof}[Proof of~\Cref{prop:rollback}]
	Since $s_{\min}(\vx)$ and $s_{\max}(\vx)$ depend on $\vx$ and are independent of $\impDist$, the upper bound of~\Cref{eq:boundFalpha} holds for every $\impDist\in\Delta^{n_R-1}$, that is $\fImp(\vx)\le\left(1-s_{\max}(\vx)\right)^{-1}$.
	Moreover, as in the proof of~\Cref{cor:oneSided}, $T_i(\bm{P}(\vx^{\mathrm{opt},\budg'}_{\impDist}))\ge1$ for every $i\in R$ hence by $\sum_{i\in R}{\impDisti}_i=1$ we have $\fImp(\vx^{\mathrm{opt},\budg'}_{\impDist})\ge1$. Combining the two inequalities,
	\[
	\fImp(\vx)\le\frac{1}{1-s_{\max}(\vx)}\le\frac{1}{1-s_{\max}(\vx)}\,\fImp(\vx^{\mathrm{opt},\budg'}_{\impDist})\enspace,
	\]
	proving~\Cref{it:free}, for any $\impDist$.
	
	We now prove our second claim.
	By observation ($ii$), removing a link insertion at a node $i$ from a vector $\vx$ leaves $\escNode_{i'}$ unchanged for every $i'\neq i$ and can only decrease $\escNode_i$.
	Therefore, any $\tilde\vx$ obtained from $\vx$ by removing $\budg'-\budg$ insertions provides a feasible solution to $\fImp$, since $\lVert\tilde\vx\rVert_1=\budg$.
	Furthermore, $s_{\max}(\tilde\vx)$ is computable directly from $\vx$.
	If $s_{\max}(\tilde\vx)<1$, applying the first part of the claim to $\tilde\vx$ at budget $\budg$ yields~\Cref{it:roll}.
	
	We now show how to compute the removal that minimizes $s_{\max}(\tilde\vx)$, or, equivalently, that maximizes $\min_{i\in R}\escNode_i(\tilde\vx_i)$.
		Note that since $\escNode_i(\vx)=1-\phi_i(x_i)$ depends only on the coordinate $x_i$ and is non-decreasing (as $\phi_i$ is non-increasing), the problem can be solved optimally in polynomial time.
	That is, given a link-insertion vector with $\lVert\vx\rVert_1=\budg'$ we can optimize the objective
	\[
	\tilde{\vx} \in \arg\max_{\bm{0}\le\vy\le\vx,\ \lVert\vy\rVert_1=\budg}\ \min_{i\in R}\escNode_i(\vy_i) \enspace,
	\]
	through the following greedy approach,
	\begin{itemize}
		\item initialize $\tilde\vx\gets\vx$ storing a (maximally ordered) priority queue over the nodes $i\in R$ with $x_i>0$.
		Each node has its key with value $\escNode_i(x_i-1)$, i.e., the escape that $i$ would attain after one removal;
		\item perform $\budg'-\budg$ iterations, where at each iteration: we extract node $i$ with the largest key, set $\tilde\vx_i\gets\tilde x_i-1$, and, if $\tilde x_i>0$, update the priority queue by inserting $i$ with key $\escNode_i(\tilde x_i-1)$;
		\item at the end of the loop we return $\tilde\vx$.
	\end{itemize}
	The greedy approach above removes exactly the $\budg'-\budg$ insertions of largest resulting escape $\escNode$ to $B$.
	Since the escapes $\escNode_i$ are independent for all nodes in $R$ and non-increasing in the number of removals, a standard exchange argument shows that the returned $\tilde\vx$ maximizes $\min_{i\in R}\escNode_i(\tilde\vx_i)$, hence minimizes $s_{\max}(\tilde\vx)$, in $\bigO(\budg'\log n_R)$ time.
	Whenever $s_{\max}(\tilde\vx)<1$ by~\Cref{it:free} the claim holds, which concludes the proof.
\end{proof}

That is, by the above statement we can obtain an approximate value of the objective $\fImp$ by any solution computed from~\ourAlg under the direct escape regime, obtained with a larger budget $\budg'$, provided that removing $\budg'-\budg$ still enjoys the direct escape regime.
\end{remark}

\begin{remark}\label[remark]{rem:spectral}
	The $\hor$-step probabilities of staying in $R$, involved in~\Cref{prop:gapObjective} have a spectral interpretation in terms of the matrix $\PMat_R(\vx)$.
	Let $\lambda(\bm{x})$ be the Perron root of
	$\bm{P}_R(\bm{x})$ (see \Cref{def:PerronRoot}).
	We therefore have
	\begin{align*}
		s^{(\hor)}_{\min}(\bm{x}) = \min_{i\in R} \big(\bm{P}_R(\bm{x})^{\hor}\bm1\big)_i \le \lambda(\bm{x})^\hor \le \max_{i\in R} \big(\bm{P}_R(\bm{x})^{\hor}\bm1\big)_i = s^{(\hor)}_{\max}(\bm{x})\enspace,
	\end{align*}
	which follows by applying the Collatz--Wielandt bound (\Cref{thm:collatzWielandt}) to the nonnegative matrix $\bm{P}_R(\bm{x})^{\hor}$ with vector $\vv= \bm{1}$ and since
	$\lambda(\bm{P}_R(\bm{x})^{\hor})=\lambda(\bm{x})^\hor$. Hence,
	\begin{align}\label{eq:intervPerr}
		(s^{(\hor)}_{\min}(\bm{x}))^{1/\hor}
		\le \lambda(\bm{x})
		\le(s^{(\hor)}_{\max}(\bm{x}))^{1/\hor}\enspace,
	\end{align}
	for every $\hor\ge1$.
	When $\hor=1$ we recover the direct escape regime and
	$s_{\min}(\bm{x})\le\lambda(\bm{x})\le s_{\max}(\bm{x})$.
	In particular, from the upper bound in~\Cref{eq:intervPerr} we get $\gapEsc = 1-\max_{\vx}\big(s^{(\hor)}_{\max}(\vx)\big)^{1/\hor} \le 1-\max_{\vx}\lambda(\vx)$.
	Implying that graphs from $\famG$ need to have a Perron root bounded away from $1$ over all link-insertion vectors $\vx$.
\end{remark}

\begin{remark}\label[remark]{rem:computeEll}
	The value $\instFac^{(\hor)}_{\impDist}(\vx^*)$ in~\Cref{cor:oneSidedEll} can be computed from $\vx^*$, i.e., the solution returned by \ourAlg.
	In fact to evaluate the bound it is sufficient to compute $2\hor$ matrix-vector products with the matrix $\bm{P}_R(\vx^*)$.
	That is, to compute the numerator we perform $\hor$ products on the left by $\impDist^\top$ accumulating the sum.
	Similarly, to obtain $s^{(\hor)}_{\max}(\vx^*)$ we perform $\hor$ products by $\bm1$ on the right.
	Such an algorithm has a time complexity bounded by $\bigO(\hor(|E_R|+n_R))$ (holding for both the simple walk and PageRank), used to output the instance-dependent approximation factor.
	The factor holds for any $\hor\ge\hor_R$, hence for computational efficiency it can be evaluated at $\hor=\hor_R$, which is small on all datasets in~\Cref{tab:datasets}.
\end{remark}

\section{Special importance distributions}\label{appsec:PRmodel}

\spara{Stationary distribution on undirected graphs and simple walks.}
Suppose that $G_R$ is undirected and has no isolated nodes, and let $\impDist=\bm{\pi}_R$ be the degree-proportional stationary distribution of a simple random walk constructed on $G_R$.
In this case, each value of $(\pi_R)_r$ for $r\in R$ is proportional to the degree $|\delta_{G_R}(r)|$~\citep[Th.\ 7.13]{mitzenmacher2017probability}.
If $G_R$ is connected, this stationary distribution is unique; if it is disconnected, the degree-proportional formula specifies one particular mixture of the stationary distributions of its connected components.
Therefore, $\Talpha=\bigO(n_R + m)$ and the total complexity of~\ourAlg is bounded $\bigO(n_R + m + \budg\log n_R)$. 

\spara{PageRank.}
The substochastic block $\PMat_R(\vx)$ used in our escape and hitting-time objectives is not itself a Markov transition matrix and therefore does not, in general, have a stationary distribution.
To define a PageRank-based importance distribution, we instead construct a separate row-stochastic PageRank chain on $G_R$,
\[
\widetilde{\bm P}^{\PR}_R
\doteq \gamma\widetilde{\bm P}^{\SW}_R+(1-\gamma)\bm1\widetilde{\bm a}_R^\top,
\]
where $\widetilde{\bm P}^{\SW}_R$ includes a fixed dangling-node convention and $\widetilde{\bm a}_R\in\Delta^{n_R-1}$ is a personalization distribution normalized on $R$.
We then choose $\impDist=\bm{\pi}_R$, where $\bm{\pi}_R^\top\widetilde{\bm P}^{\PR}_R=\bm{\pi}_R^\top$.
This chain, and its stationary distribution, are distinct from the full-graph PageRank model $\PMat(\vx)$ used to evaluate the objective.
An exact dense linear solve costs $\Talpha=\bigO(n_R^3)$.
Alternatively, one can apply the \emph{power method}~\citep{wilkinson1988algebraic} or more advanced techniques~\citep{cohen2016faster}.
For PageRank, the power iteration is an $\ell_1$ contraction by a factor of at most $\gamma$: after $q$ iterations,
\[
\|\widehat{\bm{\pi}}_R-\bm{\pi}_R\|_1\le 2\gamma^q.
\]
Thus $q\ge \log(2/\varepsilon)/(-\log\gamma)$ suffices for $\ell_1$ error at most $\varepsilon$ and, consequently, for $\ell_2$ error at most $\varepsilon$.
Each sparse iteration costs $\bigO(|E_R|+n_R)$.
This approach makes a PageRank-based importance distribution computationally feasible on large sparse graphs.
When an approximate distribution $\widehat{\bm{\pi}}_R$ is used in place of the exact $\bm{\pi}_R$, \ourAlg returns the minimizer $\bm{\hat{x}}$ associated to $\impDist= \widehat{\bm{\pi}}_R$. 
The next lemma bounds the resulting suboptimality on  $\foneT$ by the total-variation distance between the two distributions, see~\Cref{def:TV}.

\begin{lemma}\label[lemma]{lemma:appxDistr}
	Let $\impDist, \impEst \in \Delta^{n_R-1}$ and let $\bm{\hat{x}}\in\argmin_{\bm{x}}\Psi_{\impEst}(\bm{x})$ be an optimal solution returned by \ourAlg with importance distribution $\impEst$.
	Furthermore let $\bm{x}^*\in\argmin_{\bm{x}}\foneT(\bm{x})$ be an optimal solution under $\impDist$. 
	Then, for \emph{any} admissible model we have
	\[
	0\;\le\;\foneT(\bm{\hat{x}})-\foneT(\bm{x}^*)\;\le\;4\,d_{TV}(\impEst,\impDist) \enspace.
	\]
	Furthermore, when $||\impDist-\impEst||_1\le \varepsilon$, $\foneT(\bm{\hat{x}})-\foneT(\bm{x}^*) \le 2\varepsilon$.
\end{lemma}
Therefore, from \Cref{lemma:complexity} when~\ourAlg uses the power-method to estimate $\bm{\pi}_R$ such that $||\widehat{\bm \pi}_R-\bm{\pi}_R||_1\le \varepsilon$ it has time complexity bounded by
\[
\bigO\!\left( (|E_R|+n_R)\frac{\log(2/\varepsilon)}{-\log\gamma} + m + \budg \log n_R \right) \enspace .
\]

\section{Changing importance distribution}\label{appsec:changingDist}

When the distribution $\impDist$ is expensive to compute, e.g., the stationary distribution on directed graphs, we can instead run~\ourAlg with a different distribution $\impEst$ (e.g., an approximation of $\impDist$), obtaining a solution $\vx^*$ that exactly maximizes the objective $\escProb_{\impEst}$.
We now quantify the cost of using $\vx^*$ for $\fImp$.
\begin{lemma}\label[lemma]{lemma:distanceUniform}
	For any two distributions $\impDist,\impEst\in\Delta^{n_R-1}$ and any $\bm{x}$ with $s_{\max}(\bm{x})<1$,
	\begin{align*}
		|f_{\impDist}(\bm{x})-f_{\impEst}(\bm{x})|\le \frac{2 d_{TV}(\impDist,\impEst)}{1-s_{\max}(\bm{x})}\enspace.
	\end{align*}
\end{lemma}

As a corollary, $|f_{\impEst}(\bm{x}^*)-f_{\impDist}(\bm{x}^*)| \le \frac{2 d_{TV}(\impDist,\impEst)}{1-s_{\max}(\bm{x}^*)}$ when $\vx^*$ is an optimal solution for $\escProb_{\impEst}$.

\section{Choosing an importance distribution}\label{appsec:distrib}
Some examples for choosing an importance distribution for the objective of~\probMinHit are,
\begin{enumerate}
	\item \emph{Uniform} (canonical), $\impDist=\uR\doteq\bm{1}/n_R$: all nodes in $R$ are equally important, and $\foneT$ is the average one-step stay probability, whose complement is the average one-step escape---the surrogate we relate to the average hitting time in~\Cref{sec:guarantees};
	\item \emph{Stationary distribution over $G_R$}, $\impDist=\bm{\pi}_R$: each node $i\in R$ is weighted by the frequency with which a walk restricted to $G_R$ visits $i$ when the steps of the walk grow.\footnote{Formally, this is well defined when the Markov chain associated to the random-walk model yielding $\bm{P}$, when \emph{conditioned} to the states of $R$ with transitions based on $G_R$, is irreducible and aperiodic~\citep{mitzenmacher2017probability}.} 
	\item \emph{Custom}, $\impDist=\bm{a}$: 
	any importance vector over $R$: 
	an indicator of a set of target red nodes, a centrality- or degree-proportional normalized weighting. 
	We will consider for our experiments 
	\[
	\va^\top = (t_1/t_{G_R},\dots, t_{n_R}/t_{G_R})\enspace,
	\] 
	where $t_i, i\in[n_R]$ are the number of triangles in which $i\in R$ participates, and $t_{G_R} = \sum_{i=1}^{n_R} t_i$.
\end{enumerate}

We now discuss some simple and useful settings for $\bm{a}^\top\in \R^n$, that can be used as personalization vector for PageRank. Note that differently from the importance distribution $\impDist$, the personalization vector $\va$ is defined over the entire $V=R\cup B$ since, each red node has non-zero probability of teleporting to a node of $B$. 
\begin{compactenum}
\item (\emph{uniform}) $\bm{a}_1 = \tfrac{1}{n}\bm{1}$, which assigns equal importance to all nodes in $G$ 
\item (\emph{size-based}) $\bm{a}_2^\top = (\tfrac{\sigma(1)}{\sigma(G)}, \dots , \tfrac{\sigma(n)}{\sigma(G)})$, where $\sigma:V\mapsto\mathbb{Z}_{>0}$ is a function that assigns the size of the (strongly) connected component containing $i\in [n]$, and $\sigma(G) = \sum_{i=1}^{n} \sigma(i)$. That is, $\bm{a}$ assigns higher (and equal) importance to nodes in larger strongly connected components over $G$. 
\item (\emph{size- and degree-based})  
\[
\bm{a}_3^\top = \frac{1}{2}\left(\tfrac{|\delta_{G}(1)|}{2m}+\tfrac{\sigma(1)}{\sigma(G)}, \dots , \tfrac{|\delta_{G}(n)|}{2m}+\tfrac{\sigma(n)}{\sigma(G)}\right)\enspace,
\]
where
\[  |\delta_{G}(i)| = |\delta_{G}^+(i)| + |\delta_{G}^-(i)|
\]
for directed graphs. That is, $\bm{a}$ assigns higher importance to nodes in $R$ having higher degree and belonging to larger strongly connected components over $G_R$.
\item (\emph{degree-based}) $\bm{a}_4^\top = (\tfrac{|\delta_{G}(1)|}{2m}, \dots , \tfrac{|\delta_{G}(n)|}{2m})$, which assigns to each node of $G$ an importance proportional to its degree.
\end{compactenum}

\section{Graphs with uniform escape}\label{appsec:uniformEscape}
We say that an instance $G\in \famG$ belongs to the \emph{uniform escape gap} family, if
$
\gapEsc\doteq 1-\max_{\bm{x}}(s^{(\hor)}_{\max}(\bm{x}))^{1/\hor}\in(0,1]$, where the $\max$ is evaluated over all feasible link insertions $\vc \ge \vx \ge \bm 0$.
That is, every walk leaves $R$ at a geometric rate at least $\gapEsc$ at each step, we also observe that this rate has a spectral interpretation, which we discuss in~\Cref{rem:spectral}. 
Hence even when 
$s_{\max}(\bm{x})=1$ we can use the gap $\gapEsc$ to provide a bound on $\fImp$ using~\Cref{lemma:sandwichEll}.

\begin{proposition}\label[proposition]{prop:gapObjective}
	Let $\hor\ge\hor_R$ and let $G\in\famG$ belong to the uniform escape family. 
	Then for every distribution
	$\impDist\in\Delta^{n_R-1}$ and every link-insertion vector $\bm{x}$,
	\begin{align*}
		f_{\impDist}(\bm{x})\le\frac{\hor}{1-(1-\gapEsc)^{\hor}}\enspace.
	\end{align*}
\end{proposition}

In particular, since $f_{\impDist}(\bm{x}^{\mathrm{opt}})\ge 1$ by definition, an optimal solution $\bm{x}^*$ to $\escProb_{\impDist}(\vx)$ produced by \ourAlg 
achieves $f_{\impDist}(\bm{x}^*)\le\allowbreak \tfrac{\hor}{1-(1-\gapEsc)^{\hor}}\,\allowbreak f_{\impDist}(\bm{x}^{\mathrm{opt}})$. 
Which is a constant-factor approximation whenever $\hor=\bigO(1)$ and $\gapEsc=\Omega(1)$.
Note that in~\Cref{prop:gapObjective} the approximation factor holds for \emph{any} link-insertion vector. 
We did not use any of the properties provided by \ourAlg.
\fi %

\begin{table}[t]
	\centering
	\caption{Approximation factors of \ourAlg for $\fImp$.
	Instance-dependent factors are evaluated from the solution $\vx^{\mathrm{*}}$ of \ourAlg. A-priori conditions cannot be computed efficiently.}
	\label{tab:guarantees}
	\small
	\begin{tabular}{@{}llll@{}}
		\toprule
		Type & Factor & Condition & Result \\
		\midrule
		Instance-dep.\ & $\instFac_{\impDist}(\vx^*)$ & direct escape of $\vx^*$ & Cor.~\ref{cor:oneSided} \\
		 & $\instFac^{(\hor)}_{\impDist}(\vx^*)$ & $\hor\ge\hor_R$ & Cor.~\ref{cor:oneSidedEll} \\
		\midrule
		A-priori & $\escCond^2$ & direct escape of $\vx^*,\vx^{\mathrm{opt}}$ & Thm.~\ref{thm:approx} \\
		 & $\hor\escComp^2$ & $\escComp$-escape & Prop.~\ref{prop:generalApprox} \\
		\ifarxiv & $\hor/(1-(1-\gapEsc)^{\hor})$ & uniform escape gap & Prop.~\ref{prop:gapObjective} \\\fi
		\bottomrule
	\end{tabular}
\end{table}

\begin{table*}[t]
	\caption{Datasets used in the experimental evaluation. We report: $|V|$ and $|E|$ the number of nodes and edges; $|R|$ (resp. $|B|$) the number of red (resp. blue) nodes; $|E|_{R\leftrightarrow B}$ the existing number of edges from $R$ to $B$; $\zeta$ the number of connected components over $G_R$, and the number of nodes (of $R$) in the largest component under $\zeta_{\max}$. We also mark under ``$\mathsf{Dir}$'' if we used the dataset in our experiments as directed (\texttt{D}), undirected (\texttt{U}), or both. When marked with both \texttt{D} and \texttt{U} the statistics in the table refer to the undirected graph. The suffix \texttt{\textsc{-met}} denotes partitions of $R$ and $B$ obtained with METIS, while \texttt{\textsc{-rnd}} denotes partitions obtained at random. $\hor_R$ reports the escape radius of each (undirected) dataset, and $\lambda(\bm{0})$ the Perron root of $G_R$. On large graphs we estimated the value of $\lambda$, to avoid matrix inversion. $\escComp(\bm0)\doteq\max\{\max_i\beta^{(\hor)}_i(\bm0)/\escProb_{\impDist}(\bm0),\,\escProb_{\impDist}(\bm0)/\min_i\beta^{(\hor)}_i(\bm0)\}$ is the smallest $\escComp$ for which $\vx=\bm0$ satisfies the $\escComp$-escape condition, with $\hor=\hor_R$ and $\impDist=\uR$; $\escComp(\bm0)$ is a lower bound on $\escComp$.}
	\label{tab:datasets}
	\centering
	\resizebox{0.8\textwidth}{!}{
		\begin{tabular}{lrrrrrrrrrrr}
			\toprule
Name & $|V|$ & $|E|$ & $|R|$ & $|B|$ & $|E|_{R\leftrightarrow B}$ & $\zeta$ & $\zeta_{\max}$ & $\mathsf{Dir}$ & $\hor_R$ & $\lambda(\bm{0})$ & $\escComp(\bm{0})$ \\
\midrule
\gunsData & 251 & 550 & 134 & 117 & 132 & 10 & 124 & \texttt{U},\texttt{D} & 3 & 0.91 & \rhoZeroGuns\\
\mathData & 171 & 287 & 160 & 11 & 16 & 3 & 158 & \texttt{U},\texttt{D} & 8 & 1.0 & \rhoZeroMath\\
\techData & 88 & 146 & 25 & 63 & 56 & 14 & 7 & \texttt{U},\texttt{D} & 2 & 0.72 & \rhoZeroTech\\
\abortionData & 604 & 1\,585 & 208 & 396 & 232 & 14 & 189 & \texttt{U},\texttt{D} & 5 & 0.96 & \rhoZeroAbortion\\
\polBloData & 1\,222 & 16\,717 & 636 & 586 & 1\,575 & 11 & 622 & \texttt{U},\texttt{D} & 4 & 0.93 & \rhoZeroPolBlog\\
\midrule
\socioData & 3\,236 & 8\,745 & 648 & 2\,588 & 430 & 30 & 615 & \texttt{U},\texttt{D} & 4 & 0.96 & \rhoZeroSociology\\
\texttt{S-br-\textsc{rnd}} & 56\,739 & 212\,945 & 45\,246 & 11\,493 & 67\,755 & 4\,012 & 40\,537 & \texttt{U} & 7 & 0.98 & \rhoZeroSbrRnd\\
\texttt{S-br-\textsc{met}} & 56\,739 & 212\,945 & 28\,369 & 28\,370 & 18\,178 & 18 & 28\,263 & \texttt{U} & 8 & 1.0 & \rhoZeroSbrMet\\
\texttt{Twitter-\textsc{rnd}} & 68\,413 & 1\,685\,152 & 54\,737 & 13\,676 & 410\,554 & 2\,416 & 51\,621 & \texttt{D} & 1 & 1.0 & \rhoZeroTwitterRnd\\
\texttt{Gplus-\textsc{rnd}} & 69\,501 & 9\,168\,660 & 55\,565 & 13\,936 & 2\,509\,144 & 1\,382 & 54\,111 & \texttt{D} & 1 & 1.0 & \rhoZeroGplusRnd\\
			\bottomrule
	\end{tabular}}
\end{table*}

\section{Experiments}\label{app:exps}
\subsection{Code repository}\label{app:code}
Our code is available at~\codeURL.

\subsection{Datasets}\label{app:data}
A summary of the datasets and key statistics is reported in \Cref{tab:datasets}.
We refer to the publication introducing the six small benchmark instances for more details~\cite{haddadan2021repbublik}. In particular, \gunsData, \abortionData, and \socioData are collected from Wikipedia; \mathData and \techData are derived from Amazon book categories; and \polBloData captures hyperlinks between political blogs.

To further test the scalability of our algorithm~\ourAlg we also select four large graph/partition instances derived from three networks in widely used graph repositories.\footnote{\texttt{S-br} from \url{https://networkrepository.com/} and \texttt{Twitter} and \texttt{Gplus} from \url{https://snap.stanford.edu/data/}.}
Because these networks do not provide the binary node labels required by our setting, we obtain $R$ and $B$ as follows:
\begin{inparaenum}[($i$)]
    \item for the \texttt{-\textsc{rnd}} instances, we assign 80\% of the nodes uniformly at random to $R$ and the remaining nodes to $B$;
    \item for \texttt{S-br-\textsc{met}}, we use \METISalg~\citep{karypis1998fast}, a widely adopted scalable algorithm, to obtain a node-balanced partition of the undirected graph.
\end{inparaenum}
The suffixes \texttt{-\textsc{rnd}} and \texttt{-\textsc{met}} in~\Cref{tab:datasets} denote these two procedures. We apply \METISalg only to the undirected \texttt{S-br} network.

We use the first six datasets through \socioData in the experiments of~\Cref{subsec:expHTM}. We use \socioData in the experiments on directed graphs reported in~\appref{tab:staticMinResDirApp}. Finally, the final four graph/partition instances assess \ourAlg's scalability in~\Cref{subsec:expsEff}.

\subsection{Additional baselines}\label{appsec:additionalBL}
Following previous work \citep{haddadan2021repbublik,Adriaens2023}, we also considered the following baselines:
(3) \texttt{PR} is a simple approach that selects nodes in $R$, likely to have large hitting times,\footnote{These are named \emph{parochial} nodes in the work of~\citet{haddadan2021repbublik}.} at random and connects them to nodes in $B$ if possible; 
(4) \texttt{ROV}~\citep{garimella2017reducing} outputs $k$ edges to reduce a controversy score defined over the groups red $R$ and~$B$ (see~\cite{garimella2017reducing, haddadan2021repbublik} and \cref{sec:relwo} for more details); we also consider: 
(5) \texttt{N-RCN} and 
(6) \texttt{N-RWCN}, which are variations of \repubB that adopt simple greedy approaches to determine where to add new edges. 
Note that we do not consider other approaches, e.g., based on machine-learning techniques as they generally do not offer guarantees and are designed for simpler non-integer objective functions. 
\subsection{Experimental environment}\label{appsec:expSetup}
We implemented~\ourAlg in Python 3.8.0 and executed it on a server with 96 CPUs (4x Intel Xeon Gold 6252N CPU @ 2.30/3.60GHz) and 3TB of RAM. All the software was executed within a container running a Ubuntu image.\footnote{\url{https://apptainer.org/}}

All experiments were performed single threaded, with a maximum RAM memory of 20 GB, with the exception of the experiments for large scale data in~\Cref{subsec:expsEff}, where we set 100 GB of RAM memory limit.
We considered all graphs as undirected given that the state-of-the-art approach by \cite{Adriaens2023} cannot be executed on directed graphs as it is impractical, unless otherwise stated.\footnote{\url{https://github.com/HonglianWang/Minimizing-Hitting-Time-between-Disparate-Groups-with-Shortcut-Edges/tree/main}}
For all settings, the time limit of each execution was 2 hours, except for the large-scale experiments of~\Cref{subsec:expsEff}, for which we allowed 6 hours of computation.
Details on the parameter settings are reported in \Cref{appsec:parameters}.

\ifarxiv %
\begin{figure*}[t]
	\centering
	\includegraphics[width=0.6\textwidth]{plots/onestep/legend.pdf}
	\begin{tabular}{lll}
		\includegraphics[width=0.32\textwidth]{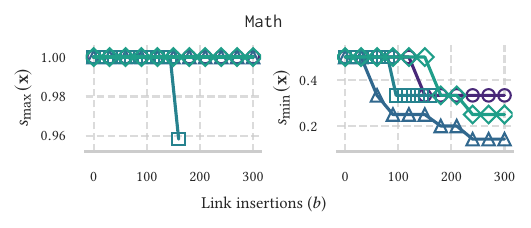}&
		\includegraphics[width=0.32\textwidth]{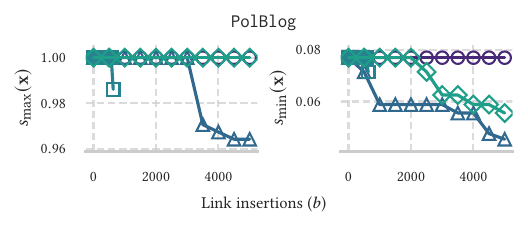} & 
		\includegraphics[width=0.32\textwidth]{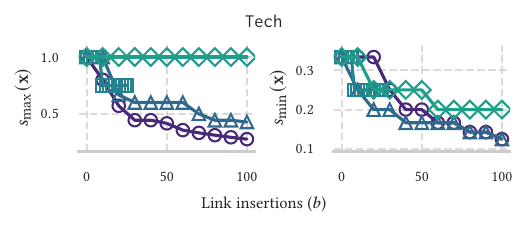} 
		\\
	\end{tabular}
	\caption{Values of stay probabilities $s_{\max}(\vx)$ and $s_{\min}(\vx)$ over $R$, for increasing budget $\budg$, missing results from~\Cref{subsec:expEscape}.}
	\label{tab:staticMinResApp}
\end{figure*}

\begin{figure*}[t]
	\centering
	\includegraphics[width=0.42\textwidth]{plots/onestep/legend.pdf}
	\begin{tabular}{lll}
		\includegraphics[width=0.25\textwidth]{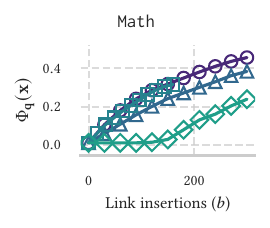}&
		\includegraphics[width=0.25\textwidth]{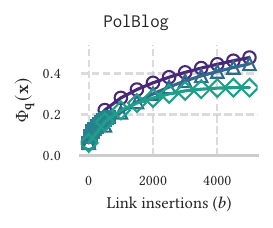}
		&
		\includegraphics[width=0.25\textwidth]{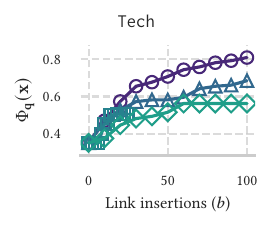}\\
	\end{tabular}
	\caption{Escape objective $\escProb_{\impDist}(\vx)$ (\Cref{eq:escapePhi}), for increasing budget $\budg$, missing results from~\Cref{subsec:expEscape}.}
	\label{tab:escObjApp}
\end{figure*}

\begin{figure*}[t]
	\centering
	\includegraphics[width=0.4\textwidth]{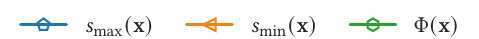}
	\begin{tabular}{lll}
		\includegraphics[width=0.22\textwidth]{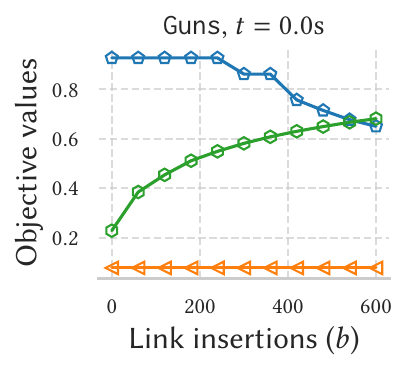}&
		\includegraphics[width=0.22\textwidth]{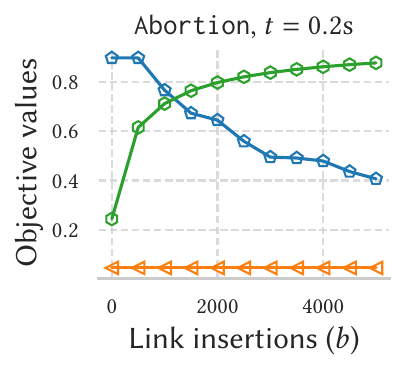} & 
		\includegraphics[width=0.22\textwidth]{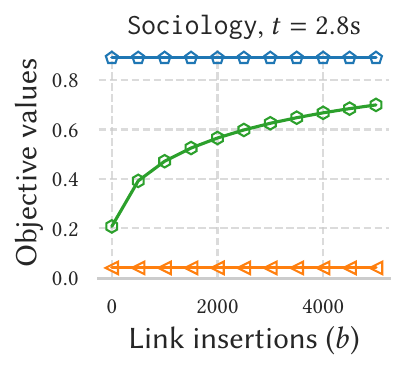} 
		\\
		\includegraphics[width=0.22\textwidth]{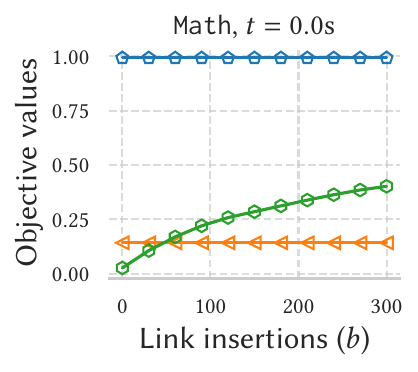}&
		\includegraphics[width=0.22\textwidth]{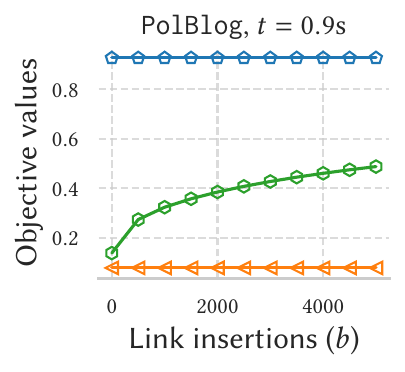} & 
		\includegraphics[width=0.22\textwidth]{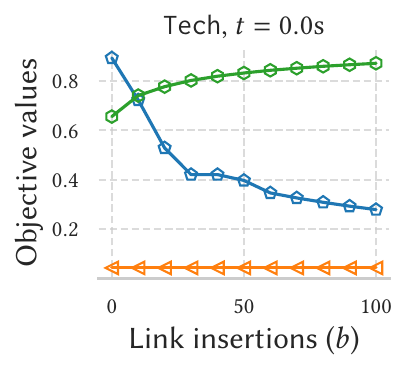} 
		\\
	\end{tabular}
	\caption{Directed datasets. Maximum and minimum probabilities $s_{\max}(\vx)$, $s_{\min}(\vx)$, and the escape objective $\escProb_{\impDist}(\vx)$ with $\impDist=\uR$, for increasing budget $\budg$, under the PageRank walk $\PMatPR_R$. Only \ourAlg is shown: no baseline can directly optimize hitting times on directed graphs. Under $\PMatPR_R$ the direct-escape regime $s_{\max}(\vx)<1$ holds at every budget, controlled by the damping factor (\Cref{sec:guarantees}).}
	\label{tab:staticMinResDirApp}
\end{figure*}

\begin{figure*}[t]
	\centering
	\begin{tabular}{ccc}
        \includegraphics[width=0.235\textwidth]{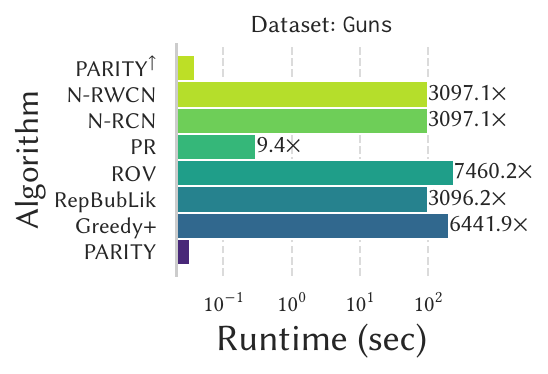} &
		\includegraphics[width=0.235\textwidth]{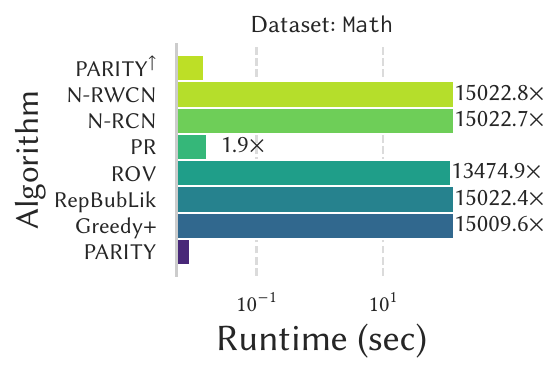} &
		\includegraphics[width=0.235\textwidth]{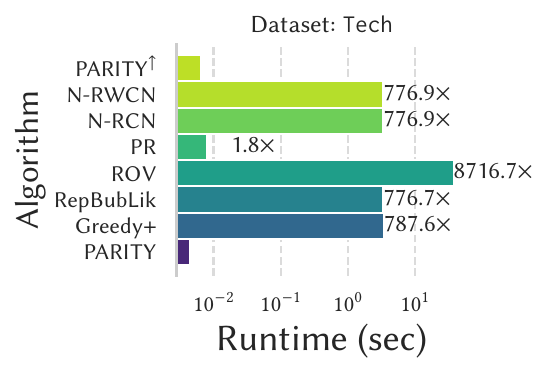}\\
	\end{tabular}
	\caption{Runtime of all algorithms to process the highest value of $\budg$ in the setting of \Cref{tab:averageMaxHit}. We use $\ourAlg^{\uparrow}$, \ourAlg on the respective directed graph. We also report the speedup of~\ourAlg over each baseline algorithm on undirected graphs. Missing results from \Cref{subsec:expsEff}.}
	\label{figApp:rtPlots}
\end{figure*}
\fi %

\subsection{Parameters}\label{appsec:parameters}
The various baselines that we consider have various parameters, our setting is the same as the one considered by~\citet{Adriaens2023}. 
In particular for~\repubB the parameters are set to $t=15$ (corresponding to the length of the random walks), $b=2$ (threshold for defining the good nodes), $k=10$ (its percentage defining the nodes to consider), $m=50$ (maximum edges to add to the graph). We note that, in this original implementation, \repubB generates at most one candidate edge per node in~$R$, always connecting it to the \emph{same fixed node} in~$B$.
Therefore, \repubB can never add more than $|R|$ edges to the graph, irrespective of $m$ or $b$. 
For datasets and budgets where $\budg>|R|$, \repubB therefore exhausts its candidate edges when adding more than $|R|$ edges.
Hence, in our result, the metrics related to~\repubB stop at $\budg >|R|$.

For the algorithm of~\greedyB we use all the parameters as default, and we also note that some of them are hard-coded by the authors. Finally all the variants of~\repubB consider $k=10$, for the top-$k$ nodes on which to add the candidate edges. 
For more details refer to our source code (\codeURL) and the source code of~\citet{Adriaens2023}.

Regarding $\ourAlg^{\uparrow}$ we use such label to denote our algorithm \ourAlg (see~\appref{alg:greedy}) when executed on the respective directed network,  for which we recall $\PMat=\PMat^{\PR}$, coupled with the personalization $\va = \bm{a}_4$, proportional to the node degree (see~\appref{appsec:distrib}), and $\gamma=0.85$ (the damping factor).

\textbf{Scalability experiment (Q3).} 
On the undirected graphs we use a simple random walk. 
On the directed graphs we use the personalized PageRank walk $\PMatPR_R$, with damping $\gamma=0.85$ (i.e., teleport probability $1-\gamma=0.15$) and the personalization vector $\bm a = \bm{a}_4$, proportional to the node degree.

\subsection{Baseline evaluation}\label{appsec:baselinesStat}
To assess the objective function $\fImp(\bm{x})$ (in \Cref{subsec:expHTM}) for the baselines we considered we proceeded as follows.
	\begin{itemize}
		\item We execute each baseline algorithm with budget $\budg$ to obtain a link-insertion vector $\bm{x}_{BL}$, where $BL$ refers to each baseline algorithm.
		\item We then consider the objective function $\fImp(\bm{x}_{BL})$ and evaluate its value by computing a matrix inversion.
\end{itemize}
The distribution $\impDist$ was fixed to $\uR$ across all our experiments from~\Cref{subsec:expHTM}, since prior methods are designed specifically for such setting.

\ifarxiv %
\subsection{Additional results}\label{appsubsec:missingRes}
\textbf{Missing results.} We report the results on the remaining datasets from~\Cref{tab:datasets} (see~\Cref{app:data}) under the experimental setup of~\Cref{appsec:expSetup}.

\textbf{Additional results for \textbf{Q1}.} The remaining datasets follow the same trend discussed in \Cref{subsec:expEscape}. 
On \techData, \ourAlg outputs a solution with $s_{\max}(\vx^*)<1$, i.e., under the direct-escape regime already at small $\budg$.
Through~\Cref{cor:oneSided}, the resulting value of $s_{\max}$ yields an a posteriori approximation factor close to $2$ for the objective $\fImp$.
On \mathData and \polBloData, instead, the value $s_{\max}(\vx)$ stays at $1$.
That is, the reported solution does not belong to the direct-escape regime, hence \Cref{thm:approx} does not directly apply. 
Regarding our new objective value $\escProb_{\impDist}$: \ourAlg always maximized it exactly, interestingly on~\polBloData, for example such value remains low (i.e., $\escProb_{\impDist} < 0.5$) even after 4000 new edge additions, suggesting a high degree of separation between $R$ and $B$. 

\textbf{Result for Q1 on directed datasets.} 
We show our results in~\Cref{tab:staticMinResDirApp}.
Recall that in such setting we set the PageRank walk $\PMatPR_R$ with $\impDist=\uR$. 
We report only \ourAlg since no existing baseline can directly optimize hitting times on directed graphs (\Cref{appsec:expSetup}). 
We first observe that $s_{\max}(\vx)<1$ (i.e., the direct escape regime) holds at every $\budg$
given by the non-zero mass that the walk has to teleport to $B$, including on \mathData and \polBloData (where the value of $s_{\max}$ is very close to 1). 
We observe that as $\budg$ increases the value of $s_{\max}$ has very different behaviors on the different datasets. 
It can decrease abruptly, such as on~\techData, or steadily, on~\gunsData. 
We also observe that $\Psi_{\impDist}$, while steadily increasing has different rates of increase on the various datasets (i.e., it grows fast on~\socioData, and very slowly on \polBloData).
Note that the objective is overall very similar to the undirected case by \Cref{prop:specialCases} since the objective of PageRank is an affine transformation of a simple random walk.

\begin{figure}[t]
	\centering
	\includegraphics[width=0.42\textwidth]{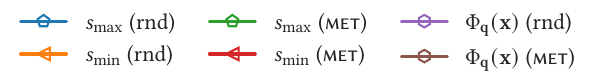}\\
	\begin{tabular}{c}
		\includegraphics[width=0.9\columnwidth]{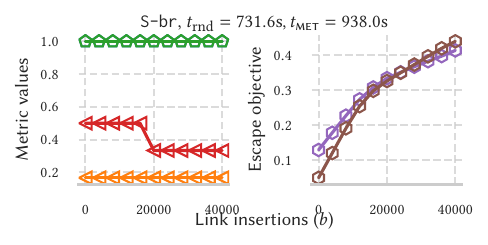}
	\end{tabular}
	\caption{Scalability of~\ourAlg on the undirected large graph \texttt{S-br}, for both the \texttt{-\textsc{rnd}} and \texttt{-\textsc{met}} partitions, under a simple random walk. We show $s_{\max}(\vx)$, $s_{\min}(\vx)$, and objective $\escProb_{\impDist}$ from~\Cref{eq:escapePhi}, for increasing budget $\budg$, and the total runtime in seconds. No baseline can process this graph.}
	\label{fig:bigGraphUnd}
\end{figure}

\begin{figure*}[t]
	\centering
	\includegraphics[width=0.45\textwidth]{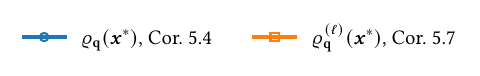}\\
	\includegraphics[width=\textwidth]{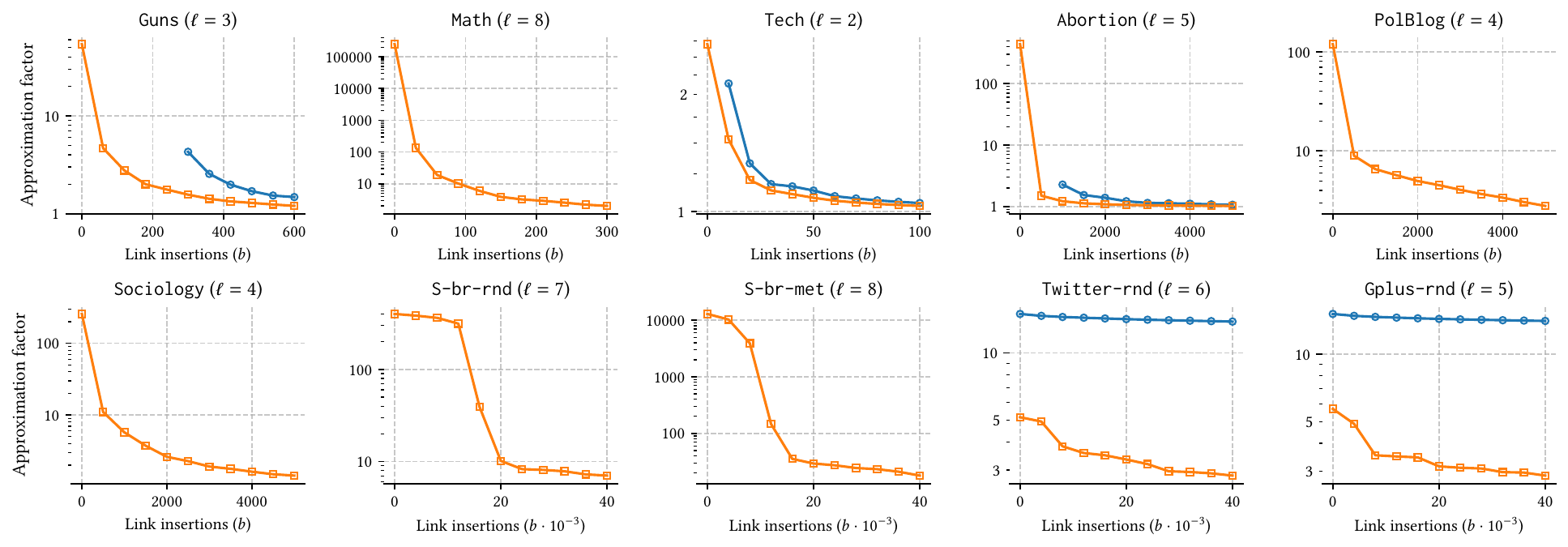}
	\caption{Approximation factors $\instFac_{\impDist}(\vx^*)$ of \Cref{cor:oneSided} and $\instFac^{(\hor)}_{\impDist}(\vx^*)$ of \Cref{cor:oneSidedEll}, computed from the solution $\vx^*$ of \ourAlg, for increasing budget $\budg$ and $\impDist=\uR$, on every dataset of \Cref{tab:datasets} (log scale) and $\hor = \hor_R$. Both terms bound $\fAvg(\vx^*)/\fAvg(\vx^{\mathrm{opt}})$. We do not report \Cref{cor:oneSided} when $s_{\max}(\vx^*)=1$. On the undirected graphs we use the simple random walk $\PMatSW_R$ and $\hor=\hor_R$. On \texttt{Twitter-\textsc{rnd}} and \texttt{Gplus-\textsc{rnd}} we use $\PMatPR_R$, where $\hor_R=1$ (\Cref{tab:datasets}), and we report $\hor$ equal to the largest distance from $R$ to $B$ in $G$, which satisfies $\hor\ge\hor_R$.}
	\label{fig:factorsAll}
\end{figure*}

\section{\texorpdfstring{Synthetic experiments}{Synthetic experiments}}\label{appsec:synthetic}

We now address question \para{Q4}.~Where does the one-step escape objective stop being a proxy for \fAvg, and how tight are the certificates of \Cref{cor:oneSided,cor:oneSidedEll} on challenging instances?

To answer \textbf{Q4} we build a family of synthetic small graphs named \decoyData, where exact enumeration is feasible.
That is we will compute the optimum of \fAvg by exhaustive search at every value of $b$ we consider.

\subsection{\texorpdfstring{The \decoyData family}{The Decoy family}}\label{appsubsec:decoy}

The red set $R$ consists of a ``hub'' $h$, of $k$ ``leaves'' $l_1,\dots,l_k$, and of a set $Q$ of $s$ nodes $q_1,\dots,q_s$, where $|R|=1+k+s$. \Cref{fig:decoy} reports an illustration of the two classes we will consider.
Specifically, the hub $h$ is the unique node of $R$ adjacent to $B$, thus every random walk from $R$ must use $h$ to leave $R$.
We build $G$ with the following procedure.
\begin{compactenum}[(a)]
	\item \emph{Blue set.} 
		Consists of a random tree on the nodes of $B$, i.e., the subgraph induced by $B$ is connected.
	\item \emph{Hub.} The hub node $h$ is connected to $c_\times$ total blue nodes, where $c_\times$ is a design parameter.
	\item \emph{Set $Q$.} A random connected graph, on $q_1,\dots,q_s$ nodes with $[ds/2]$ edges,\footnote{Function $[\cdot]$ represents the rounding to the closest integer of the argument.} i.e., average degree $d$, a design parameter.
	\item \emph{Path to $Q$.} One edge joins $h$ to $q_1\in Q$.
	\item \emph{Leaves.} We then consider the following two classes ($i$) \texttt{hub}: each leaf is attached to $h$; and 
	 \texttt{blob}: each leaf is attached to $q_s\in Q$.
\end{compactenum}
All random choices come from one random stream, initialised with a seed.

\begin{figure}[t]
	\centering
	\definecolor{cbR}{HTML}{D55E00}
\definecolor{cbB}{HTML}{0072B2}
\tikzset{
  decoyR/.style={circle,draw=black!80,fill=cbR!22,line width=0.6pt,inner sep=0pt,minimum size=2.5mm},
  decoyL/.style={decoyR,draw=black,fill=cbR,line width=0.8pt},
  decoyB/.style={circle,draw=black!80,fill=cbB!22,line width=0.6pt,inner sep=0pt,minimum size=2.5mm},
  decoyE/.style={black,line width=0.7pt},
  decoyBox/.style={rounded corners=3pt,fill=black!6,draw=black!50,line width=0.5pt},
  decoyLbl/.style={font=\footnotesize,inner sep=1.5pt},
}
\providecommand{\decoyBase}{}
\renewcommand{\decoyBase}{%
  \foreach \n/\y in {1/0.35,2/0,3/-0.35} \coordinate (b\n) at (0,\y);
  \coordinate (h) at (0.8,0);
  \foreach \n/\a in {1/180,2/108,3/252,4/36,5/324} \coordinate (q\n) at ($(2.15,0)+(\a:0.45)$);
  \draw[decoyBox] (-0.3,-0.6) rectangle (0.3,0.6);
  \draw[decoyBox] (1.3,-0.75) rectangle (2.95,0.6);
  \node[decoyLbl,anchor=south] at (0,0.6) {$B$};
  \node[decoyLbl,anchor=south east] at (2.95,0.6) {$Q$};
  \draw[decoyE] (b1)--(b2)--(b3) (b2)--(h)--(q1);
  \foreach \u/\v in {1/2,1/3,1/5,2/3,2/4,3/4,3/5,4/5} \draw[decoyE] (q\u)--(q\v);
}
\providecommand{\decoyNodes}{}
\renewcommand{\decoyNodes}{%
  \foreach \n in {1,2,3} \node[decoyB] at (b\n) {};
  \node[decoyR] at (h) {};
  \foreach \n in {1,...,5} \node[decoyR] at (q\n) {};
  \node[decoyLbl,anchor=north] at ($(h)+(0,-0.1)$) {$h$};
  \node[decoyLbl,anchor=south east] at ($(q1)+(-0.05,0.05)$) {$q_1$};
}
\begin{tikzpicture}[line cap=round,line join=round]
  \decoyBase
  \foreach \n/\x in {1/0.35,2/0.75,3/1.5} \coordinate (l\n) at (\x,0.85);
  \foreach \n in {1,2,3} \draw[decoyE] (h)--(l\n);
  \decoyNodes
  \node[decoyLbl,anchor=west] at ($(q5)+(0.1,0)$) {$q_s$};
  \foreach \n/\l in {1/{l_1},2/{l_2},3/{l_k}} \node[decoyL] at (l\n) {};
  \foreach \n/\l in {1/{l_1},2/{l_2},3/{l_k}} \node[decoyLbl,anchor=south] at ($(l\n)+(0,0.1)$) {$\l$};
  \node[decoyLbl] at (1.125,0.85) {$\cdots$};
  \node[decoyLbl,anchor=north] at (1.3,-0.9) {(a) class \texttt{hub}};
\end{tikzpicture}\hfill
\begin{tikzpicture}[line cap=round,line join=round]
  \decoyBase
  \foreach \n/\y in {1/0.5,2/0.15,3/-0.65} \coordinate (l\n) at (3.5,\y);
  \foreach \n in {1,2,3} \draw[decoyE] (q5)--(l\n);
  \decoyNodes
  \node[decoyLbl,anchor=north] at ($(q5)+(-0.02,-0.1)$) {$q_s$};
  \foreach \n/\l in {1/{l_1},2/{l_2},3/{l_k}} \node[decoyL] at (l\n) {};
  \foreach \n/\l in {1/{l_1},2/{l_2},3/{l_k}} \node[decoyLbl,anchor=west] at ($(l\n)+(0.1,0)$) {$\l$};
  \node[decoyLbl] at (3.5,-0.2) {$\vdots$};
  \node[decoyLbl,anchor=north] at (1.6,-0.9) {(b) class \texttt{blob}};
\end{tikzpicture}
	\caption{The two classes of the \decoyData family we generate, where $R=Q\cup\{l_1,\dots, l_k\}\cup\{h\}$ with $|Q|=s=5$. Filled markers represent ``leaves'' in $R$ for $l_1,\dots,l_k$. Node $h\in R$ is the only ``hub'' adjacent to $B$. Grey boxes group the nodes of $B$ (a tree, three nodes shown) and of $Q$. (a): the leaves are incident to $h$ (class \texttt{hub}). (b): the leaves are attached to $q_s\in Q$ (class \texttt{blob}).}
	\label{fig:decoy}
\end{figure}

\para{Intuition.}
Our goal is to show instances where \fAvg and \foneT differ substantially. That is, the leaves on \decoyData will act as decoys for \ourAlg.
In fact, by \Cref{prop:specialCases}, under a simple random each node $i\in R$ contributes to the objective $\foneT(\vx)$ with a value ${\impDisti}_i|\delta^+_{G_R}(i)|/(|\delta^+_G(i)|+x_i)$.
Since each $l_i, i\in[k]$ has degree $1$ and no blue neighbour, a link insertion to a leaf reduces $\foneT$ by ${\impDisti}_i/2$, while
every other node $R$ will have degree at least $2$, reducing $\foneT$ by at most ${\impDisti}_i/3$.
With $\impDist=\uR$,  for any $b\le k$ the link insertions of \ourAlg will be thus attached to the $k$ leaves.

Furthermore, since the leaves are not central in $R$,
we expect the link insertions of the optimal solution for \fAvg to be attached to more central nodes in $Q$, as they significantly reduce the average objective.

No other node than  $h$ is connected to $B$.
Hence $s_{\max}(\vx)=1$ for every $\vx$ with $x_i=0$ for some $i\in R\setminus\{h\}$, and in particular for every $\budg<|R|-1$.
In such scenario \Cref{thm:approx,cor:oneSided} do not apply, and we can only evaluate \Cref{cor:oneSidedEll}, since the graph is connected.
We let $\budg^*$ be the smallest value of $b$ such that a solution $\vx^*$ of \ourAlg with budget $b$ has $s_{\max}(\vx^*)<1$, thus $\budg^*\ge|R|-1$.
Clearly, when $\budg\ge\budg^*$ the solution is in the direct-escape regime, and we can also evaluate the certificate of \Cref{cor:oneSided}.
Note that when $b\le \budg^*$ the nodes in $R$ have a \emph{bottleneck}, i.e., condition ($ii$) discussed after \Cref{prop:generalApprox} fails.

\subsection{\texorpdfstring{Setting}{Setting}}\label{appsubsec:decoySetting}

\para{Environment.}
For this experiment we implemented \ourAlg and the evaluation of \fAvg in C++17, compiled with \texttt{-O3}.
We compute hitting times exactly, by a dense linear solve of size $|R|$.
All runs were performed single threaded on a laptop with an Apple M2 Pro processor.

\para{Procedure.}
We set $|Q|= s=5$ and  its average degree $d=3$, that is $Q$ is a clique on $5$ nodes with $2$ random edges that are removed.
We set $c_\times=1$ and $|B|=60$, i.e., set $B$ is sufficiently large to allow any link insertions for the small values of the budget $b$ we will consider.
We fix $k\in\{2,4,6\}$ in the class \texttt{hub} and $k\in\{2,4\}$ in the class \texttt{blob}, thus $|Q|+1+k=|R|\in\{8,10,12\}$.
For each configuration we generate five random instances, for a total of $25$ total instances.
We fix $\impDist=\uR$ and the simple random walk $\PMatSW_R$.
We set $\hor=\hor_R$, which is $3$ or $4$ on our instances to evaluate the certificate of \Cref{cor:oneSidedEll}.

We first run \ourAlg with increasing $b$ to identify $\budg^*$ on every instance.
We then set $\budg_{\max}$, i.e., the maximum value of $b$ to be processed, to the largest $\budg^*+4$.
For every $\budg\le\budg_{\max}$ we then compute $\vx^{\mathrm{opt}}\in\argmin_{\vx}\fAvg(\vx)$ by enumerating all $\vx$ with $\bm0\le\vx\le\vc$ and $\|\vx\|_1=\budg$; 
requiring the processing of at most $\binom{|R|+\budg_{\max}}{\budg_{\max}}$ link-insertion vectors per instance. 
Motivating our choice of a small $k$.

For each instance and budget $\budg$ we measure the exact ratio $\mu(\budg)\doteq\fAvg(\vx^*)/\allowbreak\fAvg(\vx^{\mathrm{opt}})$, and the empirical certificate on the approximation ratio $\Gamma(\budg)\doteq\min\{\instFac_{\uR}(\vx^*),\instFac^{(\hor)}_{\uR}(\vx^*)\}$ obtained from \Cref{cor:oneSided,cor:oneSidedEll}, that can be computed from the solution of \ourAlg.
Where $\vx^*$ and $\vx^{\mathrm{opt}}$ are the solutions obtained at budget $\budg$.
By \Cref{cor:oneSided,cor:oneSidedEll} it holds $1\le\mu(\budg)\le\Gamma(\budg)$.
To evaluate $\instFac^{(\hor)}_{\uR}(\vx^*)$ we fix $\hor = \hor_R$, note that a different approach is to consider multiple values of $\hor'\ge \hor_R$ and retain the minimum $\instFac^{(\hor')}_{\uR}(\vx^*)$.
We let $\instFac_{\uR}(\vx^*)=\infty$ when $s_{\max}(\vx^*)=1$.

\begin{table*}[t]
	\centering
	\caption{Results on the \decoyData family, for the exact ratio $\mu(\budg)$ and the certificate $\Gamma(\budg)$ discussed in \Cref{appsubsec:decoySetting}, with $\hor=\hor_R$.
	The columns $\mu(1)$ and $\mu(\budg_{\max})$ report the average over the five seeds; the maxima are over the five seeds and over the budgets in the reported range.
	The last four columns report the median and the maximum of $\Gamma(\budg)/\mu(\budg)$ over the five seeds and over the indicated values of $\budg$: a value of $1$ denotes a tight empirical certificate. When $\budg<\budg^*$ only the result from \Cref{cor:oneSidedEll} is finite.}
	\label{tab:decoyExact}
	\small
	\begin{tabular}{llrrrrrrrrr}
\toprule
$k$ & class & $\budg^*$ & $\mu(1)$ & $\max_{\budg<\budg^*}\mu(\budg)$ & $\max_{\budg\ge\budg^*}\mu(\budg)$ & $\mu(\budg_{\max})$ & \multicolumn{2}{c}{$\Gamma(\budg)/\mu(\budg)$, $\budg<\budg^*$} & \multicolumn{2}{c}{$\Gamma(\budg)/\mu(\budg)$, $\budg\ge\budg^*$} \\
\cmidrule(lr){8-9}\cmidrule(lr){10-11}
 & & & & & & & median & max & median & max \\
\midrule
2 & \texttt{hub} & 7--9 & 1.98 & 2.58 & 1.12 & 1.06 & 4.87 & 54.9 & 1.91 & 2.32 \\
4 & \texttt{hub} & 9 & 1.79 & 2.66 & 1.14 & 1.14 & 27.1 & 92.9 & 2.06 & 2.35 \\
6 & \texttt{hub} & 11 & 1.65 & 2.54 & 1.12 & 1.12 & 69.6 & 138 & 2.09 & 2.34 \\
2 & \texttt{blob} & 10--11 & 1.30 & 1.41 & 1.11 & 1.02 & 3.27 & 24.3 & 1.68 & 1.93 \\
4 & \texttt{blob} & 16--18 & 1.35 & 1.43 & 1.08 & 1.01 & 2.31 & 27.5 & 1.50 & 1.69 \\
\bottomrule
\end{tabular}

\end{table*}

\subsection{\texorpdfstring{Results}{Results}}\label{appsubsec:decoyRes}

\Cref{tab:decoyExact} reports our results.
On all $25$ instances and at every budget it holds $1\le\mu(\budg)\le\Gamma(\budg)$, as captured by our results from \Cref{cor:oneSided,cor:oneSidedEll}.

Consider the \texttt{hub} class, then $\mu(\budg)$ (the ratio with the optimal solution to \fAvg) grows in the regime $\budg<\budg^*$, as expected from our construction, since \ourAlg perform its link insertions to the leaves by construction.
Consider for example $k=6$, then the average of $\mu(1)$ is $1.65$, while the maximum of $\mu(\budg)$ for $\budg<\budg^*$ is $2.54$.
Interestingly, the maximum of $\mu(\budg)$ decreases to $1.12$ when $\budg \ge \budg^*$, denoting the importance of the direct-escape regime.
In the class \texttt{blob} we observe a similar behaviour, mitigated by the fact that the leaves have larger hitting times, by construction.

We note thus that when $\budg< \budg^*$, $\mu(\budg)$ reaches $2.66$ for the class \texttt{hub}, and $1.43$ for the class \texttt{blob}, the largest values observed.
That is, when the direct escape regime is not met, and under our adversarial family of \decoyData the objective \foneT does not result in a faithful proxy for \fAvg.
Instead when $\budg\ge \budg^*$, i.e., in the direct-escape regime of \Cref{thm:approx}, $\mu(\budg)\le1.14$ on every configuration;
confirming that in the direct-escape regime our new objective well approximates \fAvg, even on adversarial instances.

Finally we discuss the tightness of our certificates $\Gamma(b)$ that are computed from the solution of \ourAlg uniquely.
When $\budg<\budg^*$ our certificate $\Gamma(b)$ is very loose. That is, for the class \texttt{hub}, the maximum of $\Gamma(\budg)/\mu(\budg)$ is larger than $50$, and for the class \texttt{blob} it ranges from $24$ to $28$.
This is mainly due to our construction: the factor of \Cref{cor:oneSidedEll} depends on $1-s^{(\hor)}_{\max}(\vx^*)=\min_i\escNode^{(\hor)}_i(\vx^*)$, which is small when $\budg <\budg^*$, and is a quantity not directly optimized by \ourAlg.
Instead, when $\budg \ge \budg^*$, both the median and the maximum of $\Gamma(\budg)/\mu(\budg)$ decrease, to values below $2.4$ on every configuration. That is, our certificate is within a factor $2.4$ of the exact ratio on such adversarial instances.

\para{Summary.}
We validated the approximation ratio of \ourAlg with respect to the optimal solution of \fAvg on the \decoyData family of graphs. Such family is built to act as an adversarial input for \ourAlg in the quality of approximation for \fAvg.
The results show that, under the direct escape regime, the solution reported by \ourAlg is a faithful proxy even on such challenging instances, and that the empirical certificate we report is within a factor $2.4$ of the exact ratio. In contrast, this may not be the case when the direct escape regime is not met. 

\section{\texorpdfstring{Average hitting time on large graphs}{Average hitting time on large graphs}}\label{appsec:largeHT}

We now address the following question: is the one-step escape objective a good proxy for the average hitting time \fAvg, on the large instances of \Cref{subsec:expsEff}, where \fAvg cannot be computed by matrix inversion? We mark such question as \textbf{Q5}.

To answer \textbf{Q5} we estimate \fAvg by using a Monte Carlo approach, comparing the solution of \ourAlg with a random baseline.

\subsection{\texorpdfstring{Setting}{Setting}}\label{appsubsec:largeHTSetting}

\para{Instances.}
We use the four large instances of \Cref{tab:datasets}, with the walk models of \Cref{subsec:expsEff}.
On \socBRDataRND and \socBRDataMET we use the simple random walk $\PMatSW_R$.
On \texttt{Twitter-\textsc{rnd}} and \texttt{Gplus-\textsc{rnd}} we use the PageRank walk $\PMatPR_R$ with $\gamma=0.85$.
In all cases $\impDist=\uR$, and the solutions $\vx^*$ of \ourAlg are those of \Cref{fig:bigGraphsDir,fig:bigGraphUnd}, for $\budg\in\{0,4\,000,\dots,40\,000\}$.

\para{Estimator.}
We use a simple Monte Carlo approach that collects a multiset (i.e., performing sampling with replacement) $\mathcal{S}$ of $|\mathcal{S}|=n_R$ nodes drawn uniformly at random from $R$.
We define the estimate of the objective under the link-insertion vector $\vx$ as
\[
\hat f_{\text{avg}}(\vx) = \frac{1}{|\mathcal{S}|}\sum_{r\in \mathcal{S}}\tau_r(\vx)\enspace,
\]
where $\tau_r(\vx)$ is obtained by sampling a random walk under $\PMat(\vx)$ from $r$ and counting the steps until the walk reaches $B$.\footnote{For practical efficiency, we stop a walk after $10^6$ steps, which can only bias the estimate downwards; however, in our experiments no walk reached this limit.}
Since $\E[\tau_r(\vx)]=T_r(\vx)$ and $r$ is uniform on $R$, it holds $\E[\hat f_{\text{avg}}(\vx)]=\fAvg(\vx)$.
We compute the estimator on three independent runs, and we report the average of the runs unless otherwise stated.

\para{Random baseline.}
None of our baseline methods (\Cref{sec:Exps}) can process the large graphs (\Cref{subsec:expsEff}).
Therefore, we consider a simple random baseline \randbl, which adds $\budg$ distinct edges of the type $(i,j)$, $i\in R$, $j\in B$, drawn uniformly at random among the edges that are not in $G$, with the red endpoint in the set of red nodes considered by \ourAlg.
We draw three such allocations, and we estimate \fAvg on each of them with three independent runs.
We use such baseline to verify if \ourAlg reduces \fAvg more than an arbitrary set of $\budg$ link insertions.

\begin{figure*}[t]
	\centering
	\includegraphics[width=0.3\textwidth]{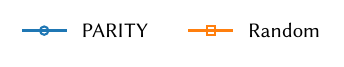}\\
	\includegraphics[width=\textwidth]{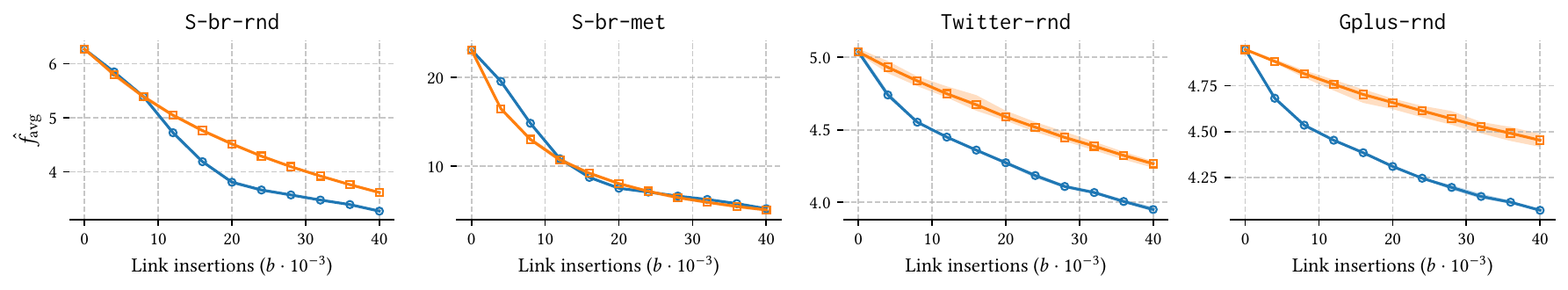}
	\caption{Estimate $\hat f_{\text{avg}}$ for increasing budget $\budg$, for the solutions of \ourAlg and of \randbl, with $\impDist=\uR$. \socBRDataRND and \socBRDataMET use the simple random walk, while \texttt{Twitter-\textsc{rnd}} and \texttt{Gplus-\textsc{rnd}} use $\PMatPR_R$ with $\gamma=0.85$. Lines report the mean over three runs for \ourAlg and over nine runs (three allocations, three runs each) for \randbl. The shaded areas report the minimum and the maximum over the same runs.}
	\label{fig:largeHT}
\end{figure*}

\subsection{\texorpdfstring{Results}{Results}}\label{appsubsec:largeHTRes}

\Cref{fig:largeHT} reports our results.
We recall that on the directed instances under the PageRank walk, the teleport of the transition matrix $\PMatPR_R$ forces $s_{\max}(\vx)<1$ for every $\vx$, and the solutions of \ourAlg are in the direct escape regime of \Cref{thm:approx}.
In such case \ourAlg reduces \fAvg consistently more than \randbl for all values of $\budg>0$, on all runs.

In contrast, on the undirected instances (\texttt{S-br}) it holds $s_{\max}(\vx^*)=1$ for each budget (\Cref{fig:bigGraphUnd}).
On \socBRDataRND \ourAlg reports a solution with lower $\hat f_{\text{avg}}$ than \randbl, especially for large budgets.
Instead, on \socBRDataMET, partitioned with \METISalg, the solution of \randbl has a lower $\hat f_{\text{avg}}$ than the solution of \ourAlg for small budgets, and the two are close for larger budgets.
We relate these results to the behaviour on the \decoyData family (\Cref{appsec:synthetic}).
In fact, \texttt{S-br} has many ``leaf'' nodes, i.e., nodes of $R$ with extremely small degree and no neighbour in $B$, that act as decoys for \ourAlg, on both partitions. 
Furthermore, \METISalg minimizes the number of edges in the cut, so that fewer red nodes have a blue neighbour introducing bottlenecks, a setting where the guarantee of \Cref{prop:generalApprox} is weak.

\para{Summary.}
In the direct escape regime the one-step escape objective appears to be a faithful proxy for \fAvg, also on large graphs.
In contrast, when the direct escape regime is not met, our method \ourAlg may report a solution that is not necessarily a good approximation for \fAvg. 
We remark that these results are captured by our theoretical results, and that a bound on the approximation of \ourAlg can be obtained from \Cref{cor:oneSided}, and \Cref{cor:oneSidedEll}.

\section{Further related work}\label{app:relwoExtra}

\textbf{Graph modifications for structural properties.} Modifying the structure of a graph to optimize certain structural properties, has been widely studied in the literature. 
For example, popular settings consider edge connectivity~\citep{frank1992augmenting}, 
centrality measures~\citep{crescenzi2016greedily,medya2018group}, 
density~\citep{zhou2019k,chen2021edge}, and PageRank~\cite{tsioutsiouliklis2022link, Wang2026PR}.

\textbf{MDPs and GNNs.} 
Optimizing hitting-time metrics via edge additions has been studied in the context of Markov Decision Processes (MDPs)~\citep{jinnai2020exploration, jinnai2019discovering}, and Graph Neural Networks (GNNs) over-squashing and over-smoothing prevention~\citep{arnaiz2022diffwire,black2023understanding}.
For example, the seminal work by \citet{diGiovanni2023over} proved theoretical lower bounds for the over-squashing of message passing neural networks. 
The bounds depend on the hitting time of simple random walks, showing that larger hitting times imply a higher over-squashing effect over the message passing architecture.

\section{\texorpdfstring{\NP-hardness of \avgProb}{NP-hardness of AHTM}}\label{app:nphard}

\subsection{Motivation}

\citet{Adriaens2023} state that minimizing the average hitting time from $R$ to $B$ with at most $\budg$ link insertions (\avgProb, \Cref{probl:probPrev}) is \NP-hard.
In their work, the proof is omitted for brevity.
The authors state that the proof follows from a reduction from minimum set cover that is ``very similar'' to the one of \citet{haddadan2022reducing}.

The reduction of \citet[Lemma 5]{haddadan2022reducing} concerns the \emph{smallest} number of insertions after which all nodes of $R$ have their \emph{bubble radius} strictly smaller than a given threshold $r$.
Let $t\in\mathbb{N}_+$ be a bound on the length of the walks, 
and for $v\in R$ let $\tau_v$ be the number of steps that a random walk from $v$ requires to reach $B$.
The \emph{bubble radius} of $v$ is the expected hitting time of $B$ for the walk truncated at $t$ steps, i.e., $\mathbb{E}[\min\{t,\tau_v\}]$.
The construction of~\citet{haddadan2022reducing} considers an instance $(U,(S_j)_{j=1}^m)$ of the minimum set cover problem such that $U=\{u_1,\dots,u_n\}$ and $S_1,\dots,S_m\subseteq U$.
Without loss of generality, $S_1\cup\dots\cup S_m=U$, since otherwise the instance has no set cover.
The reduction is for \emph{directed} graphs.
It adds a node $u_i\in R$ for each element and a node $s_j\in R$ for each set $S_j$, $j\in[m]$, with an edge $(u_i,s_j)$ whenever $u_i\in S_j$.
It then sets $B=\{w\}$ for a new node $w$.
Furthermore, each node $s_j$ has a \emph{unique directed path} of length $r-1$ to the single node of $B$, where all internal nodes of the path are in $R$.
Every walk from a node $u_i$, $i\in[n]$, reaches $B$ in exactly $r$ steps, so for an integer $3\le r\le t$ the bubble radius of $u_i$ equals $r$.
The key idea is that a link insertion from $s_j$, $j\in[m]$, to $w$ strictly decreases the bubble radius of $u_i$ if and only if $u_i\in S_j$.
Hence, there exists a set cover of size $k$ if and only if there exists a set $J\subseteq[m]$ with $|J|=k$ for which the link insertions from the nodes $s_j$, $j\in J$, to $w$ reduce the bubble radius of \emph{every node} $u_i$, $i\in[n]$, to a value strictly smaller than $r$.
By construction, the set cover corresponds to $\{S_j:j\in J\}$.

Such a construction fails on undirected graphs. Indeed, on an undirected connected graph, a link insertion from a node $v\in R$ to $B$, where $v$ has a neighbour in $R$, strictly decreases the hitting time of \emph{every node} in the connected component of $G_R$ containing $v$.
To see this, let $K$ be the connected component of $G_R$ containing $v$, let $d_v$ be the degree of $v$ before the insertion, and let $W_1$ and $W_2$ be the walks from the same (arbitrary) node $u\in K$ before and after the insertion, respectively.
We couple the two walks as follows: at each visit to $v$, $W_2$ takes the new edge with probability $\frac{1}{d_v+1}$, and otherwise $W_2$ makes the same move as $W_1$.
Then $W_2$ is a simple random walk on the graph after the insertion, and it coincides with $W_1$ until it takes the new edge, which moves $W_2$ to $B$.
Hence the hitting time of $W_2$ is at most that of $W_1$.
Moreover, with positive probability $W_1$ reaches $v$ along the edges of $G_R$ and then moves to a node of $R$, while $W_2$ takes the new edge; on this event the hitting time of $W_2$ is strictly smaller.
Hence, the expected hitting time of every node $u\in K$ is strictly smaller on the graph with the new link insertion.

In the reduction of \citet{haddadan2022reducing}, a link insertion from $s_j$ to $w\in B$ affects, among the nodes $u_i$, $i\in[n]$, only those nodes with $u_i\in S_j$, and the reduction relies only on the fact that the bubble radius of each such $u_i$ strictly decreases, not on the value of the decrease.
In contrast, on the undirected version of such a construction, a link insertion from $s_j$ to $w$ strictly decreases the hitting time of every node in the connected component of $G_R$ containing $s_j$, including all the nodes $u_i, i\in[n]$ with $u_i\notin S_j$.
In general, $G_R$ may be connected, in which case a link insertion decreases the hitting time of every node of $R$.
Hence, for a fixed budget $\budg$, a reduction from set cover must also evaluate \emph{how much} each insertion decreases the objective, to isolate the contribution of each set.

We now provide a reduction from \textsc{Independent Set} on cubic graphs, using the setting of \citet{Adriaens2023}: we consider undirected and connected graphs, a simple random walk, and uniform average over $R$, i.e., $\impDist=\uR$.
As we show below, on cubic graphs we can compute how much each link insertion decreases the objective.

\subsection{Main result}

Let $G=(V,E)$ be an undirected, connected, simple graph with $V=R\cup B$, where $R$ and $B$ are disjoint and non-empty.
Recall that a \emph{link-insertion vector} is a vector $\vx\in\mathbb{Z}_{\ge 0}^{n_R}$ specifying for each node $i\in R$ the number $x_i$ of new link insertions of the type $\{i,j\}$, with $j\in B$ not adjacent to $i$ in $G$.
Hence, $x_i\le\bm{c}_i$, where $\bm{c}_i$ is the number of nodes of $B$ not adjacent to $i$ (\Cref{probl:probPrev}).
We denote by $T_i(\PMat(\vx))$ the expected number of steps that a \emph{simple random walk} from $i\in R$ takes to reach $B$ on the graph \emph{after} the link insertions specified by $\vx$.
Furthermore, recall that the hitting times on the modified graph do not depend on the choice of the blue endpoints~\citep[Observation 1]{Adriaens2023} (see also \Cref{obs:blue-does-not-matter}).
The objective of \avgProb is therefore
\[
\fAvg(\vx)\doteq\frac{1}{n_R}\sum_{i\in R}T_i(\PMat(\vx))\enspace.
\]

The decision version of \avgProb can be stated as follows.
\begin{problem}[Decision version of \avgProb]\label{probl:np:decision}\mbox{}
\begin{compactdesc}
	\item[\normalfont\textsc{Instance}:] A graph $G$ with node set partitioned into $R$ and $B$, an integer $\budg\ge 1$ and a threshold $\theta\in \mathbb{Q}$.
	\item[\normalfont\textsc{Question}:] Does there exist a link-insertion vector $\vx$ with $\|\vx\|_1\le \budg$ such that $\fAvg(\vx)\le\theta$?
\end{compactdesc}
\end{problem}

The remaining sections prove the following result.
\begin{theorem}\label[theorem]{thm:np:hard}
\Cref{probl:np:decision} is \NP-complete.
This holds even when the input graph is in the direct-escape regime (\Cref{sec:guarantees}), i.e., when every node of $R$ has at least one neighbour in $B$.
\end{theorem}

Recall that a graph is $d$-regular if all its nodes have exactly $d$ neighbours, and it is \emph{cubic} when $d=3$.
An \emph{independent set} of a graph $H=(V(H),E(H))$ is a set $I\subseteq V(H)$ of pairwise non-adjacent nodes.
Our reduction is from \textsc{Independent Set} on cubic graphs, stated as follows.

\begin{problem}[\textsc{Independent Set} on cubic graphs]\label{probl:np:is}\mbox{}
\begin{compactdesc}
	\item[\normalfont\textsc{Instance}:] A cubic graph $H$ and an integer $k\ge 1$.
	\item[\normalfont\textsc{Question}:] Does $H$ have an independent set of size $k$?
\end{compactdesc}
\end{problem}

\Cref{probl:np:is} is \NP-complete~\citep[Theorem 1]{Fricke1998}; see also \citet[GT20, p.~194]{GareyJohnson1979}.

\begin{figure}[t]
	\centering
	\definecolor{cbR}{HTML}{D55E00}
	\definecolor{cbB}{HTML}{0072B2}
	\begin{tikzpicture}[
		line cap=round,line join=round,
		rv/.style={circle,draw=black!80,fill=cbR!22,line width=0.6pt,inner sep=0pt,minimum size=2.8mm},
		cv/.style={rv,draw=black,fill=cbR,line width=0.8pt},
		bv/.style={circle,draw=black!80,fill=cbB!22,line width=0.6pt,inner sep=0pt,minimum size=2.8mm},
		edge/.style={black,line width=0.7pt},
		ins/.style={cbR,line width=1pt,dash pattern=on 3pt off 2pt,line cap=butt},
		gadget/.style={rounded corners=3pt,fill=black!6,draw=black!50,line width=0.5pt},
		bundle/.style={black!28,line width=5pt,line cap=butt},
		lbl/.style={font=\footnotesize,inner sep=2pt}]
		\foreach \i/\a in {1/90,2/210,3/330}{
			\coordinate (u\i) at (\a:1.9);
			\coordinate (v\i) at (\a:0.75);
		}
		\coordinate (w1) at (-4.2,3.4);
		\coordinate (w2) at (-3.2,3.4);
		\coordinate (wd) at (-2.2,3.4);
		\coordinate (wM) at (-1.2,3.4);
		\coordinate (f1) at (1.4,3.4);
		\draw[gadget] (-2.45,-1.6) rectangle (2.45,2.3);
		\draw[gadget] (-4.7,3.05) rectangle (-0.7,4.0);
		\draw[bundle] (-1.6,3.05)--(-1.6,2.3);
		\node[lbl,anchor=east] at (-1.75,2.675) {all $n_RM$ edges};
		\draw[edge] (u1)--(u2)--(u3)--cycle;
		\draw[edge] (v1)--(v2)--(v3)--cycle;
		\draw[edge] (u1)--(v1) (u2)--(v2) (u3)--(v3);
		\draw[edge] (w1)--(w2)--($(wd)+(-0.3,0)$) ($(wd)+(0.3,0)$)--(wM)--(f1);
		\node[lbl] at (wd) {$\cdots$};
		\draw[ins] (u1) to[bend right=12] (f1);
		\draw[ins] (v3) to[bend right=18] (f1);
		\foreach \u in {u2,u3,v1,v2} \node[rv] at (\u) {};
		\foreach \u in {u1,v3} \node[cv] at (\u) {};
		\foreach \u in {w1,w2,wM,f1} \node[bv] at (\u) {};
		\node[lbl,anchor=east] at ($(u1)+(-0.12,0)$) {$u_1$};
		\node[lbl,anchor=north east] at ($(u2)+(-0.05,-0.05)$) {$u_2$};
		\node[lbl,anchor=north west] at ($(u3)+(0.05,-0.05)$) {$u_3$};
		\node[lbl,anchor=west] at ($(v1)+(0.12,0)$) {$v_1$};
		\node[lbl,anchor=north] at ($(v2)+(0,-0.12)$) {$v_2$};
		\node[lbl,anchor=north] at ($(v3)+(0,-0.12)$) {$v_3$};
		\node[lbl,anchor=south] at ($(w1)+(0,0.12)$) {$w_1$};
		\node[lbl,anchor=south] at ($(w2)+(0,0.12)$) {$w_2$};
		\node[lbl,anchor=south] at ($(wM)+(0,0.12)$) {$w_M$};
		\node[lbl,anchor=south] at ($(f1)+(0,0.12)$) {$w_{M+1}$};
		\node[lbl,anchor=north east] at (2.45,-1.65) {$R=V(H)$};
		\draw[decorate,decoration={brace,amplitude=4pt},line width=0.5pt] (-4.7,4.1)--(-0.7,4.1)
		node[midway,above=5pt,lbl] {$M=12n_R$ nodes};
	\end{tikzpicture}
	\caption{The instance built from a \emph{prism graph} $H$ ($n_R=6$) with $k=2$, hence $M=72$ and $D=75$.
		The set $R=V(H)$ is marked in orange, while the nodes of $B=\{w_1,\dots, w_M, w_{M+1}\}$ are marked in blue.
		The thick grey line denotes all edges between $R$ and $w_1,\dots,w_M$: every node of $R$ is adjacent to each of $w_1,\dots,w_M$.
		The node $w_{M+1}$ has no neighbour in $R$, and it is the endpoint in $B$ of every link insertion.
		The dashed edges are the link insertions of $\vx=\bm{1}_C$ for the independent set $C=\{u_1,v_3\}$ (filled) of $H$, which satisfies $\fAvg(\bm{1}_C)\le\theta$.}
	\label{fig:np:reduction}
\end{figure}

\subsubsection{The construction}

Consider an instance $(H, k)$ of \Cref{probl:np:is}, where $H$ is a cubic graph on $n_R$ nodes.
We assume $2\le k\le n_R$, since otherwise the instance is trivial: every single node is an independent set, and no independent set has more than $n_R$ nodes.

Fix $M\doteq 12n_R$, $D\doteq M+3$ and $\delta\doteq\frac{1}{D+1}$.
We construct an instance $(G, \budg, \theta)$ of \Cref{probl:np:decision} as follows:
\begin{compactitem}
	\item fix $R=V(H)$ and add the edges of $E(H)$;
	\item fix $B=\{w_1,\dots,w_{M+1}\}$, and add the edges $\{w_j, w_{j+1}\}$ for $j\in[M]$, so that the subgraph induced by $B$ is a path on $M+1$ nodes;
	\item add the $M n_R$ edges $\{i, w_j\}$ for $i\in R$ and $j\in[M]$, so that each node of $R$ is adjacent to \emph{all nodes} $w_1,\dots, w_M$;
	\item set the budget $\budg\doteq k$ and the threshold
	\[
	\theta \doteq 1+\frac3M-\frac{3}{n_RM^2}\,\big(k-k\delta-\delta^2\big)\enspace.
	\]
\end{compactitem}
\Cref{fig:np:reduction} illustrates our construction.
The construction has polynomial size: the graph has $13n_R+1$ nodes and $|E(H)|+ 12n_R^2 + 12n_R$ edges.
Finally, computing the threshold $\theta\in \mathbb{Q}$ requires a constant number of arithmetic operations.
We let $W\doteq\{w_1,\dots,w_M\}$.
By construction, every node $i\in R$ has degree $D$: it has $3$ neighbours in $R$ and $M$ neighbours in $B$, namely all the nodes of $W$.
For each $i\in R$, the node $w_{M+1}$ is the unique node of $B$ not adjacent to $i$, so the only possible link insertion from $i$ is $\{i,w_{M+1}\}$.
Hence, $\bm{c}_i=1$ for every $i\in R$, and every link-insertion vector is the indicator vector $\vx=\bm{1}_C$ of a set $C\subseteq R$.
Moreover, $\|\bm{1}_C\|_1\le\budg$ if and only if $|C|\le k$.

For $C\subseteq R$, let $G_C$ be the graph obtained from $G$ by inserting the edges $\{i,w_{M+1}\}$ for $i\in C$, and let $x_i\in\{0,1\}$ be the $i$-th entry of $\bm{1}_C$.
In the graph $G_C$, every node $i\in R$ has degree $D+x_i$, and its neighbours in $R$ are its neighbours in $H$, since every new edge has an endpoint in $B$.
Let $(X_t)_{t\ge0}$ be the simple random walk on $G_C$, and let $\tau\doteq\min\{t\ge0: X_t\in B\}$ be its hitting time to $B$.
Since every node of $R$ is adjacent to $W\subseteq B$, it holds $\tau<\infty$ with probability $1$.
For $i\in R$, we let
\[
p_i\doteq\Pr\big[X_\tau=w_{M+1}\mid X_0=i\big]\enspace,
\]
that is, the probability that the walk from $i$ reaches $B$ using an edge to $w_{M+1}$.
For a link-insertion vector $\bm{1}_C$, each $p_i$ depends on the set $C$, which will be clear from the context.

\subsubsection{Properties of the construction}

\begin{lemma}\label[lemma]{lem:np:firststep}
Let $(G,\budg,\theta)$ be the instance constructed above, and let $C\subseteq R$. The following properties hold for the link-insertion vector $\bm{1}_C$.
\begin{compactenum}[(a)]
	\item For every $i\in R$ it holds
	\[
	(D+x_i)\,p_i=x_i+\sum_{j\in\neigh{i}\cap R}p_j\enspace.
	\]
	\item For every $i\in R$ it holds $T_i(\PMat(\bm{1}_C))=1+\frac{3}{M}(1-p_i)$.
	\item For every $i\in R$ it holds $0\le p_i\le\frac1M$, and for every $i\in C$ it holds $p_i\ge\delta$.
\end{compactenum}
\end{lemma}

\begin{proof}
We first prove \emph{(a)}.
Fix $i\in R$, consider the walk with $X_0=i$, and condition on the first step $X_1$.
In the graph $G_C$, the node $i\in R$ has $D+x_i$ neighbours: the node $w_{M+1}$ if $x_i=1$, the $M$ nodes of $W$, and the three nodes of $\neigh{i}\cap R$. We thus have the following cases.
\begin{compactenum}[($i$)]
	\item If $X_1=w_{M+1}$, then $\tau=1$ and $X_\tau=w_{M+1}$.
	\item If $X_1\in W$, then $\tau=1$ and $X_\tau\neq w_{M+1}$.
	\item If $X_1=j\in\neigh{i}\cap R$, then by the Markov property $X_\tau=w_{M+1}$ with probability $p_j$.
\end{compactenum}
Each of the $D+x_i$ neighbours of $i\in R$ in $G_C$ is chosen with probability $\frac{1}{D+x_i}$, hence
\[
p_i=\frac{1}{D+x_i}\Big(x_i+\sum_{j\in\neigh{i}\cap R}p_j\Big)\enspace,
\]
which proves \emph{(a)}.

We now prove \emph{(b)}.
Fix $i\in R$, and consider the walk with $X_0=i$.
For $u\in R$, let $N_u$ be the expected number of times $t<\tau$ with $X_t=u$.
From every node of $R$ the walk moves to $W\subseteq B$ with probability at least $\frac{M}{D+1}$, hence $\E[\tau\mid X_0=i]$ is finite, and the same holds for each $N_u$, $u\in R$.
At each visit to $u\in R$, the walk moves to a node of $R$ with probability $\frac{3}{D+x_u}$, and to a node of $W$ with probability $\frac{M}{D+x_u}$.
Hence the expected number of steps from $R$ to $R$ is $\sum_{u\in R}\frac{3N_u}{D+x_u}$, which is $\frac3M$ times $\sum_{u\in R}\frac{MN_u}{D+x_u}$.
Since $W\subseteq B$, the walk moves from $R$ to $W$ at most once, thus $\sum_{u\in R}\frac{MN_u}{D+x_u}$ is the probability that $X_\tau\in W$, that is, $\Pr[X_\tau\neq w_{M+1}\mid X_0=i]=1-p_i$.
Every step of the walk goes from $R$ to $R$, except the last one, at time $\tau$, which reaches $B$.
Therefore $T_i(\PMat(\bm{1}_C))=\E[\tau\mid X_0=i]=1+\frac3M(1-p_i)$, which proves \emph{(b)}.

We finally prove \emph{(c)}.
Each $p_i$, $i\in R$, is a probability, hence $p_i\ge0$.
Let $h\in R$ be such that $p_h=\max_{i\in R}p_i$.
The node $h\in R$ has exactly three neighbours in $R$, thus by \emph{(a)} it holds
\[
(D+x_h)\,p_h=x_h+\sum_{j\in\neigh{h}\cap R}p_j\le x_h+3p_h\enspace.
\]
Therefore $(D-3)\,p_h\le(D+x_h-3)\,p_h\le x_h\le1$, where the first inequality holds since $x_h\ge0$ and $p_h\ge0$.
Since $D-3=M$, every $i\in R$ satisfies $p_i\le p_h\le\frac1M$.
Finally, every $i\in C$ has $x_i=1$, and by \emph{(a)} and $p_j\ge0$ for every $j\in R$ it holds $(D+1)\,p_i\ge1$, that is, $p_i\ge\frac{1}{D+1}=\delta$, which concludes the proof.
\end{proof}

We now express the objective through the probabilities $p_i$ of the nodes in $C$.

\begin{lemma}\label[lemma]{lem:np:formula}
Consider a link-insertion vector $\bm{1}_C$. For every $C\subseteq R$ it holds
\[
\fAvg(\bm{1}_C)=1+\frac{3}{M}-\frac{3}{n_RM^2}\Big(|C|-\sum_{i\in C}p_i\Big)\enspace.
\]
\end{lemma}

\begin{proof}
We sum the equations of \Cref{lem:np:firststep}\emph{(a)} over $i\in R$.
The left-hand side yields $\sum_{i\in R}(D+x_i)\,p_i=D\sum_{i\in R}p_i+\sum_{i\in C}p_i$.
On the right-hand side, $\sum_{i\in R}x_i=|C|$, and in $\sum_{i\in R}\sum_{j\in\neigh{i}\cap R}p_j$ each $p_j$ appears once for each of the three neighbours of $j$ in $H$, since $H$ is cubic, so this sum equals $3\sum_{j\in R}p_j$.
Hence
\[
M\sum_{i\in R}p_i=(D-3)\sum_{i\in R}p_i=|C|-\sum_{i\in C}p_i\enspace.
\]
By \Cref{lem:np:firststep}\emph{(b)} it holds
\[
\fAvg(\bm{1}_C)=\frac{1}{n_R}\sum_{i\in R}T_i(\PMat(\bm{1}_C))=1+\frac3M-\frac{3}{n_RM}\sum_{i\in R}p_i\enspace,
\]
and substituting the previous identity proves the claim.
\end{proof}

\subsubsection{Correctness of the reduction}

By \Cref{lem:np:formula} and the definition of $\theta$, and since $\frac{3}{n_RM^2}>0$, for every $C\subseteq R$ it holds
\begin{equation}\label{eq:np:iff}
\fAvg(\bm{1}_C)\le\theta\quad\text{if and only if}\quad|C|-\sum_{i\in C}p_i\ge k-k\delta-\delta^2\enspace.
\end{equation}
For $|C|=k$, the condition on the right of \Cref{eq:np:iff} is equivalent to $\sum_{i\in C}p_i\le k\delta+\delta^2$.
By \Cref{lem:np:firststep}\emph{(a)}, every $i\in C$ satisfies $p_i=\delta\big(1+\sum_{j\in\neigh{i}\cap R}p_j\big)$, hence
\[
\sum_{i\in C}p_i=\underbrace{k\delta}_{S_1}+\underbrace{\delta\sum_{i\in C}\sum_{j\in\neigh{i}\cap R}p_j}_{S_2}\enspace.
\]
The term $S_1$ accounts for the walks that use the new link as their first step, and $S_2$ for the walks that move to a node of $R$ as their first step.
Therefore $\fAvg(\bm{1}_C)\le\theta$ if and only if $S_2\le\delta^2$, and we show that $S_2<\delta^2$ when $C$ is an independent set, and $S_2\ge2\delta^2$ otherwise.

\begin{lemma}\label[lemma]{lem:np:good}
Let $C\subseteq R$ be an independent set of $H$ with $|C|=k$, and consider the link-insertion vector $\bm{1}_C$. Then $\sum_{i\in C}p_i<k\delta+\delta^2$, and therefore $\fAvg(\bm{1}_C)\le\theta$.
\end{lemma}

\begin{proof}
Let $i\in C$.
Since $C$ is an independent set, a walk from $i$ reaches $w_{M+1}$ \emph{after} its first step only if its first two steps remain within $R$.
Indeed, every $j\in\neigh{i}\cap R$ does not belong to $C$, that is, $x_j=0$.
For such $j$, by \Cref{lem:np:firststep}\emph{(a)} and \emph{(c)} it holds
\[
D\,p_j=\sum_{\ell\in\neigh{j}\cap R}p_\ell\le\frac3M\enspace,
\]
since $j$ has exactly three neighbours in $R$, each with $p_\ell\le\frac1M$.
Hence $p_j\le\frac{3}{DM}$.
Since $x_i=1$ and $\delta=\frac{1}{D+1}$, by \Cref{lem:np:firststep}\emph{(a)} it holds
\[
p_i=\delta\Big(1+\sum_{j\in\neigh{i}\cap R}p_j\Big)\le\delta\Big(1+\frac{9}{DM}\Big)\enspace.
\]
Summing over the $k$ nodes of $C$ yields $\sum_{i\in C}p_i\le k\delta+\frac{9k\delta}{DM}$, that is, $S_2\le\frac{9k\delta}{DM}$.
We have that $\frac{9k\delta}{DM}<\delta^2$ if and only if $\frac{9k(D+1)}{DM}<1$.
Since $k\le n_R=\frac{M}{12}$, we have
\[
\frac{9k(D+1)}{DM}\le\frac34\Big(1+\frac1D\Big)<1\enspace,
\]
where the last inequality holds since $D>3$.
Therefore $S_2<\delta^2$, that is, $\sum_{i\in C}p_i<k\delta+\delta^2$, and $\fAvg(\bm{1}_C)\le\theta$ by \Cref{eq:np:iff}, proving the claim.
\end{proof}

We now show that every other link-insertion vector $\bm{1}_C$ has $\fAvg(\bm{1}_C)>\theta$.

\begin{lemma}\label[lemma]{lem:np:bad}
Let $C\subseteq R$ be such that either $|C|\le k-1$, or $|C|=k$ and $C$ is not an independent set of $H$, and consider the link-insertion vector $\bm{1}_C$.
Then $\fAvg(\bm{1}_C)>\theta$.
\end{lemma}

\begin{proof}
Consider the case where $|C|\le k-1$.
By \Cref{lem:np:firststep}\emph{(c)}, for every $i\in C$ we have $p_i\ge\delta$, hence
\[
|C|-\sum_{i\in C}p_i\le|C|(1-\delta)\le(k-1)(1-\delta)=k-k\delta-(1-\delta)<k-k\delta-\delta^2\enspace,
\]
where the second inequality holds since $1-\delta>0$, and the last inequality holds since $\delta+\delta^2<1$, by the fact that $\delta\le\frac12$.
Hence $\fAvg(\bm{1}_C)>\theta$ by \Cref{eq:np:iff}.

Consider now the case where $|C|=k$ and $C$ is not an independent set, that is, $C$ contains two adjacent nodes $i$ and $j$ of $H$.
A walk from $i$ can move to $j$ and then take the edge $\{j,w_{M+1}\}$, which has probability $\delta^2$, and symmetrically for $j$.
Formally, since $p_\ell\ge0$ for every $\ell\in R$ and $p_i,p_j\ge\delta$ by \Cref{lem:np:firststep}\emph{(c)}, the terms of $S_2$ for $i$ and for $j$ are at least $\delta p_j\ge\delta^2$ and $\delta p_i\ge\delta^2$, respectively.
Hence $S_2\ge2\delta^2>\delta^2$, and $\fAvg(\bm{1}_C)>\theta$ by \Cref{eq:np:iff}, which concludes the proof.
\end{proof}

We now prove \Cref{thm:np:hard}, our main result.

\begin{proof}[Proof of \Cref{thm:np:hard}]

\emph{Membership in \NP.} A certificate is a link-insertion vector $\vx$, with $n_R$ integer entries in $[0,\budg]$.
Verifying $\|\vx\|_1\le\budg$ and $x_i\le\bm{c}_i$ for every $i\in R$ requires polynomial time.
Since the graph after the insertions is connected, the hitting times $T_i(\PMat(\vx))$, $i\in R$, are the unique solution of a linear system of $n_R$ equations with rational coefficients (\Cref{def:fundMatrix}).
Hence we can compute $\fAvg(\vx)\in\mathbb{Q}$ and compare it with $\theta$ in polynomial time.

\emph{Hardness.} Let $(H,k)$ be an instance of \Cref{probl:np:is} with $2\le k\le n_R$; otherwise the instance is trivial, and it can be mapped to a fixed yes- or no-instance of \Cref{probl:np:decision}.
We compute the instance $(G,\budg,\theta)$ in polynomial time. 
All vectors  $\bm{1}_C$ with $C\subseteq R$ and $|C|\le k$ are thus link-insertion vectors for $(G,\budg,\theta)$.
If $H$ has an independent set $C$ of size $k$, then $\fAvg(\bm{1}_C)\le\theta$ by \Cref{lem:np:good}.
Otherwise, every link-insertion vector $\bm{1}_C$ has $\fAvg(\bm{1}_C)>\theta$ by \Cref{lem:np:bad}.
Hence $(G,\budg,\theta)$ is a yes-instance if and only if $H$ has an independent set of size $k$.
Finally, every node of $R$ is adjacent to $w_1,\dots,w_M\in B$, hence $G$ is in the direct-escape regime, which concludes the proof.
\end{proof}

Note that our instance built for \avgProb has $s_{\max}(\vx)<1$ for every $\vx$.
Therefore, the problem is \NP-hard also in the regime where \ourAlg provides a constant-factor approximation (\Cref{cor:oneSided}).

We conclude with the following remark.

\begin{remark}[No hardness of approximation]\label[remark]{rem:np:noAPX}
The reduction does not show the \textsf{APX}-hardness of the problem.
In our construction all link-insertion vectors have almost the same value of $\fAvg$.
That is, let $C\subseteq R$ with $|C|\le k$.
By \Cref{lem:np:firststep}\emph{(c)} it holds $0\le p_i\le 1$, hence $0\le|C|-\sum_{i\in C}p_i\le k$.
Therefore, by \Cref{lem:np:formula}, the value $\fAvg(\bm{1}_C)$ is in the range bounded by $1+\frac3M-\frac{3k}{n_RM^2}$ and $1+\frac3M$.
Furthermore, since $M=12n_R$ and $k\le n_R$, every vector (including $\vx=\bm0$), approximates the optimum within a factor $1+\frac{1}{48n_R^2}$.
Thus our reduction does not rule out a constant-factor approximation.
Whether the AHTM problem admits a constant-factor approximation that respects the budget on general instances remains an interesting question.
\end{remark}

\fi %

\end{document}